# Subgroup-Specific Explainable Multimodal AI for Precision Diagnosis of Mild Cognitive Impairment in Alzheimer's Disease and Related Dementias

## Author Information:

Selva Kumar Maran[1], Anirudh Sowrirajan[2], Nagaraj D Halemani[2], for the Alzheimer’s Disease Neuroimaging Initiative*

**Affiliation:**

[1]Independent Researcher, Karur, Tamil Nadu, India.

[2]iBrains Centre for Precision Psychiatry, R.R. Nagar, Bengaluru, India.

*Data used in preparation of this article were obtained from the Alzheimer’s Disease Neuroimaging Initiative (ADNI) database (adni.loni.usc.edu). As such, the investigators within the ADNI contributed to the design and implementation of ADNI and/or provided data but did not participate in analysis or writing of this report. A complete listing of ADNI investigators can be found at:
http://adni.loni.usc.edu/wp-content/uploads/how_to_apply/ADNI_Acknowledgement_List.pdf

Corresponding Authors: Selva Kumar Maran (selvamaran@gmail.com) and Nagaraj D Halemani (ibrainscom@gmail.com).

# Highlights

- Multimodal data improves discrimination between mild cognitive impairment and cognitively normal individuals by providing complementary information.
- Machine learning model probability prediction values and accuracy scores strongly reflect variation in disease severity across heterogeneous population groups.
- Subgroup-based explainable AI models identify population-specific biomarkers for distinguishing mild cognitive impairment from cognitive normal status.
- Multimodal data analysis of an individual’s clinical profile reflect more precisely the physiological and pathological state of the individual.
- AI models can serve as valuable clinical assessment tools for early detection of multifactorial and heterogeneous disorders, such as Alzheimer’s disease and related dementia, enabling individualized risk stratification and management.

# Abstract

Alzheimer’s disease (AD) is a multifactorial and heterogeneous neurodegenerative disorder for which early, accurate diagnosis remains a major clinical challenge. Existing artificial intelligence (AI) studies aimed at differentiating mild cognitive impairment (MCI) individuals from those who are cognitively normal (CN), report considerable variability in diagnostic accuracy. In this study, we developed an interpretable deep learning framework that integrates multimodal data - including demographics, APOE4 genotype, structural MRI, PET imaging, CSF biomarkers, neuropsychological assessments, gene expression, and plasma proteomics from the Alzheimer’s Disease Neuroimaging Initiative (ADNI) cohort to differentiate between MCI and CN individuals. We also focused on population stratification and accuracy performance across population subgroups. Across six thousand samples, our models achieved accuracies of ~74% with clinical and imaging features, rising to 83% and 87% when combined with gene expression and proteomic data, respectively, reaching 89% when combined with cognitive assessment. Subgroup analysis revealed that prediction performance varied systematically with APOE4 status and hippocampal volume, with accuracies approaching 92% in population subgroups with congruent biomarker-risk profiles, but as low as 40% in discordant population subgroups. SHAP-based explainability highlighted medial temporal volumes, APOE4, and amyloid/tau measures as dominant predictors, and also novel biomarkers like whole brain that are subgroup specific. Multiomics integration also identified novel molecular biomarkers such as EIF2A, ENAH, apolipoproteins, and inflammatory mediators. These findings demonstrate that multimodal biomarkers and population stratification not only enhances predictive accuracy but also yields biologically meaningful, clinically actionable insights. Our study underscores the potential of explainable, multimodal AI as a precision diagnostic tool for AD related MCI, bridging the gap between predictive modelling and individualized patient care.

# Introduction

Alzheimer’s disease (AD) is the most common progressive neurodegenerative disorder, characterized by cognitive decline, memory loss, and functional impairment, for which no effective treatment currently exists. It represents a significant and growing public health challenge worldwide, imposing not only a substantial economic burden but also considerable psychological and physical strain on caregivers. As of 2023, over 55 million people worldwide live with dementia, with AD accounting for 60–70% of cases, and projections estimate this number will rise to ~150 million by 2050 due to aging populations (Alzheimer’s Disease International [ADI], 2023, WHO report 2023). Dementia ranks as the seventh leading cause of death globally and is a major contributor to disability and dependency among older adults, with AD accounting for 60-70% of cases (World Health Organization, 2025).

Alzheimer’s disease (AD) is a multifactorial and heterogeneous disorder characterized by the neuropathological hallmarks of extracellular amyloid-β (Aβ) plaques, intracellular tau neurofibrillary tangles, and widespread neurodegeneration [DeTure, M. A., & Dickson, D. W. (2019)]. The onset, progression, and clinical manifestation of the disease are shaped by a combination of risk factors, including demographic variables (age, gender, education etc.), genetic predispositions (such as the APOE-ε4 allele), and clinical as well as environmental and lifestyle factors [Livingston, G et al., 2024]. Notably, the pathological alterations in the brain accumulate slowly over many years prior to the clinical manifestation of cognitive decline. This extended preclinical phase, together with the complex pathophysiology and the absence of effective disease-modifying therapies, highlights the urgent need for early and accurate diagnosis, particularly in the pre-symptomatic or prodromal stages such as Mild Cognitive Impairment (MCI), where timely interventions may slow or modify disease progression [Dubois, B.et al., 2016].

In order to capture the diverse and heterogeneous aspects of AD, thereby enhancing diagnostic accuracy, growing emphasis has been placed on the use of multimodal biomarkers that integrate information from complementary sources, including structural and functional neuroimaging (MRI, PET scans), fluid biomarkers (CSF and blood measures of Aβ42, p-tau, and t-tau), genetic testing, and neuropsychological assessments [Marquez F et al., 2019, K.B. Walhovd et al.,2010 ]. Also the current diagnostic frameworks frequently conceptualize AD as a uniform condition, neglecting the heterogeneity of risk factor profiles and their variable influence on disease trajectory and treatment response. A precision medicine approach offers a paradigm shift by moving beyond a “one-size-fits-all” model and leveraging multimodal biomarker profiles to stratify patients according to their specific pathological mechanisms, risk factor combinations, and predicted prognosis [Uleman JF et. al., 2023, Sperling et al., 2011]. This framework enables not only more accurate diagnosis and prognostication but also lays the groundwork for targeted prevention and individualized therapeutic strategies tailored to individual biomarker profiles and risk factor combinations.

In recent years, Artificial intelligence (AI) has emerged as a powerful approach for advancing precision medicine by integrating and interpreting complex multimodal datasets. Machine learning and deep learning techniques are particularly well-suited to capture nonlinear relationships between diverse biomarkers—including neuroimaging, fluid measures, genetic profiles, and cognitive data—that are often overlooked by conventional statistical approaches. These techniques have shown great promise, with some reporting high classification accuracies in distinguishing Alzheimer’s disease (AD) and mild cognitive impairment (MCI) from cognitively normal (CN) individuals, as well as in predicting MCI-to-AD conversion [Karaman BK et al., 2022, Long X et al.,2017]. However, a critical limitation of many existing models is the limited consideration of population heterogeneity when assessing predictive performance. Patients differ substantially in genetic, metabolic, and clinical risk factors, and these differences may influence both disease progression and model accuracy. For example, APOE4 carriers are known to exhibit accelerated hippocampal atrophy [Michela et al., 2011], underscoring the importance of subgroup-specific factors in shaping disease pathways and prediction outcomes. Without accounting for such heterogeneity, AI models will be prone to performance overestimation and losing clinical relevance.

To address this gap, we developed a multimodal AI prediction model that explicitly incorporates heterogeneity in AD. Using a deep learning architecture, we integrated 52 features from the ADNI cohort—including demographics, APOE4 status, cognitive and clinical measures, depression, CSF biomarkers, MRI-derived brain volumes, and PET imaging—to classify CN and MCI individuals. In addition separately we also used gene expression profiles and proteomics data for studying the classification. Beyond simple classification, we evaluated how combinations of risk factors define distinct patient subgroups with differing disease pathways and predictive profiles. Our findings demonstrate that classification accuracy varies across subgroups—for instance, 87.8% in APOE4-negative individuals versus 92.2% in APOE4-positive individuals—reflecting differences in neuropathology, such as regional brain volume reductions. Importantly, by applying SHAP (SHapley Additive exPlanations) values [Shapley LS, 1953, Bloch, L et al.,2022], we identified subgroup-specific feature importance and revealed how combinations of risk factors cumulatively shape cognitive outcomes. This not only highlights how heterogeneity influences model performance but also provides clinically actionable insights that can guide risk stratification and early intervention.

Taken together, our methodology advances conventional ML applications by: (1) capturing heterogeneity through stratification of population into subgroups, (2) enabling precision diagnostics and identification of high-risk populations, (3) incorporating explainability to support clinical decision-making, (4) relying on data types accessible in real-world clinical settings, and (5) bridging the translational gap between AI-based prediction models and clinical practice. By embracing this precision approach, our study contributes a robust, clinically interpretable tool for early AD diagnosis and management.

# Materials and Methods

Data used in this study were obtained from the ADNI database (Petersen RC et al., 2010, https://adni.loni.usc.edu). The ADNI was launched in 2003 by the National Institute on Aging (NIA), the National Institute of Biomedical Imaging and Bioengineering (NIBIB), the Food and Drug Administration (FDA), private pharmaceutical companies and non-profit organizations as a public-private partnership. ADNI is an observational study with both cross-sectional and longitudinal follow-up components. The primary goal of ADNI has been to test whether neuroimaging, fluid and genetic biomarkers, and cognitive assessments can be combined to measure the progression of MCI and early AD. The Principal Investigator of this initiative is Michael W. Weiner, MD, VA Medical Center and University of California–San Francisco. ADNI is the result of efforts of many co-investigators from a broad range of academic institutions and private corporations, and subjects have been recruited from over 50 sites across the U.S. and Canada. The first phase of ADNI (ADNI-1) was completed in 2010 and has been followed by ADNI-GO and ADNI-2.

For up-to-date information, see www.adni-info.org.

## Multimodal Input Feature Selection

### Demographic variables

We included key demographic variables such as age, gender, education, ethnicity, and race as potential covariates in our analysis. These variables were initially considered for inclusion in our structural MRI-based models to account for population-level variability and potential cofounding effects. Our preliminary analysis revealed a notable selection bias within the ADNI cohort, particularly an overrepresentation of males in the MCI group, despite established findings in the literature indicating a higher risk of AD among females. So this imbalance likely reflects sampling bias rather than true population trends and could confound model predictions. Regarding education, we implemented a refined classification to capture the role of cognitive reserve better. While ADNI and prior studies commonly use 16 years of education (equivalent to a college degree) as the cut-off for high educational status, we defined high education as >16 years, thereby selecting individuals likely to have pursued postgraduate education (e.g., master’s or doctoral degrees). This threshold was chosen to select a subgroup of individuals with exceptionally high cognitive reserve, which is known to modulate the clinical expression of AD pathology (Table 1a).

### Depression

To account for the influence of mood disorders on cognitive status and biomarker variation, we included lifetime major depression (LMD) status as a binary covariate [Ancelin ML et al., 2019, Chung JK., 2015]. Depression status was determined using participants’ medical history records available in the ADNI-1, ADNI-GO, and ADNI-2 phases. These records were collected by trained research personnel during screening and follow-up visits through structured interviews with participants, their caregivers, or informants. We identified individuals with a history of depression by applying a keyword-based search using the term “depress” in the medical history database. To ensure specificity, we excluded entries explicitly indicating no history of depression, thereby minimizing false positives. Participants were classified as LMD-positive if they had experienced at least one major depressive episode prior to imaging acquisition or were documented as actively depressed at any time point. This approach allowed us to isolate the potential confounding effects of depression, which is known to affect both cognition and neuroimaging biomarkers, particularly in MCI populations.

### Structural MRI

Structural magnetic resonance imaging (MRI) was included as a non-invasive imaging modality to assess brain atrophy patterns associated with early AD. In this study, we utilized volume-based morphometric measurements derived from T1-weighted structural MRI scans to capture neurodegeneration-related changes in brain volumes. Specifically, we selected volumetric features from 32 anatomically defined brain regions that are known to be relevant in AD pathology (Table 1b). These features were extracted using FreeSurfer v5.0.0 image processing suite, which performs automated cortical and subcortical segmentation, surface reconstruction, and parcellation based on standard anatomical atlases. All MRI scans were acquired using standardized high-resolution T1-weighted protocols across multiple scanner platforms (General Electric, Philips, Siemens) at 1.5 or 3.0 Tesla as part of the ADNI initiative. The FreeSurfer pipeline included intensity normalization, skull stripping, Talairach transformation, tissue segmentation, and cortical parcellation, ensuring consistent and validated feature extraction. Quality-controlled regional brain volumes, made publicly available by the ADNI imaging core (led by UCSF), served as the basis for our structural MRI features. By focusing on 32 ROI-based volumetric features, we aimed to reduce dimensionality while retaining disease-relevant anatomical information. These regional volumes were subsequently incorporated into multimodal models in combination with other biomarkers and cognitive data for the classification of CN and MCI.

## Neuropsychological Assessment

To evaluate domain-specific cognitive functioning among participants, we included five composite neuropsychological assessment scores derived from the ADNI neuropsychological test battery. These tests include Executive function (ADNI-EF), extended executive function (ADNI-EF2), memory (ADNI-MEM), language (ADNI-LAN), and visuospatial functions (ADNI-VS) (Table 1c).

The four domain-specific composite scores were constructed using item response theory (IRT) methods applied to both baseline and follow-up cognitive test data extending up to 48 months. The ADNI-EF score integrates tasks that assess attention, working memory, and cognitive flexibility, including category fluency (animals and vegetables), trail-making tests (Part A and B), digital span backwards, the WAIS-R digit symbol substitution test, and components of the clock drawing test. The ADNI-MEM composite reflected episodic memory performance and was constructed from the Rey Auditory Verbal Learning Test (RAVLT), Logical Memory subtests, and recall items from the Mini-Mental State Examination (MMSE) and assessment scale-cognitive subscale (ADAS-Cog). The ADNI-LAN score encompassed a broad assessment of language ability, incorporating six MMSE language items, multiple language tasks from the ADAS-Cog, the Boston Naming test, and language measures from the Montreal Cognitive Assessment (MoCA). Visuospatial ability was quantified through the ADNI-VS composite, which included tests such as the Clock Drawing Test, the Constructional Praxis task from the ADAS-Cog, and MMSE-based design copying. EF2, an alternative measure of executive function, was derived to complement ADNI-EF, incorporating overlapping and additional executive domain tasks. These scores were included as part of the multimodal feature set, enabling a structured and quantitative representation of cognitive performance.

### Gene Expression

In our investigation, we obtained the blood gene expression profile available on the Laboratory of Neuro Imaging (LONI) website. The gene expression profiling data are derived from the blood samples of 744 ADNI participants out of the 2400 participants. We conducted a multi-step analysis to classify CN and MCI participants using the blood-based gene expression profiles. The analysis began with the complete set of 49,386 probe sets measured using the Affymetrix Human Genome U219 Array.

First, a Random forest classifier was trained using 5-times repeated stratified 5-fold cross validation to evaluate its performance in distinguishing CN from MCI. Feature importance scores derived from the model were used to identify the top 250 gene probes most relevant for classification. These selected genes were then used to train a deep learning classifier to evaluate.

In parallel, we performed differential expression analysis (DEGs) between CN and MCI samples using the limma package in R. This analysis identified 186 genes that passed the average expression threshold of 2.5 and met statistical significance criteria ($p<0.01$).

We merged the RF-selected 250 genes and the 186 DEGs identified by limma, resulting in a combined non-redundant gene feature set of 412 unique genes. This set was used to train a deep learning model with consistent architecture and training parameters.

We trained three AI models each one with different input feature configurations as follow 1) the 412 gene expression data combined with clinical and demographic biomarkers which yielded a total of 463 features across 441 participants (181 CN, 260 MCI), 2) the cognitive assessment scores combined with gene expression data and clinical and biomarkers, resulting in 467 total features for the same 441 participants and finally 3) gene expression data alone for the same 441 participants (Table 1d).

## Plasma Proteomics

We obtained plasma proteomic data from ADNI, which included 1,063 samples. For this study, we focused on the 792 samples corresponding to CN and MCI participants only, comprising 119 CN and 673 MCI samples. After filtering for participants with complete clinical, biomarker, and cognitive assessment data, we retained a final cohort of 684 participants (87 CN and 597 MCI) for the analysis (Table 1e).

Plasma samples were profiled using the Human DiscoveryMAP multiplex immunoassay platform developed by Rules-Based Medicine (RBM; Austin, TX), based on Luminex xMAP technology. This panel initially included 190 protein analytes related to cellular signaling and disease processes such as neurodegeneration, inflammation, cancer, and cardiovascular conditions. Following quality control procedures conducted by the ADNI Biomarker Consortium, 146 analytes met the required standards and were included in the cleaned cohort labeled “ADNI Plasma QC Multiplex 11Nov2010.”

We initially trained the deep learning model using all 146 proteomic features across the 792 samples (119 CN, 673 MCI). To identify the most discriminative protein analytes, we conducted differential expression analysis between CN and MCI participants. This analysis yielded 60 proteins that were statistically significantly differentially expressed ($p<0.01$). These proteins were selected as the core proteomic features for downstream classification modeling.

Further, for proteomic data also we trained three AI models each one with different input feature configurations, proteomics data alone (1) and proteomics data with clinical and sociodemographic features with (2) and without (3) cognitive assessment scores.

## Molecular biomarkers

We included the following CSF and Imaging biomarkers and considered them as molecular biomarkers. Cerebrospinal Fluid (CSF) measurements (Amyloid-Beta 1–42; Total Tau, or T-Tau; Phosphorylated Tau, or P-Tau) and Positron Emission Tomography (PET) standardized uptake value ratio (SUVR) scores (for following tracers: Fluorine-18-Fluorodeoxyglucose, or FDG; Florbetapir, or AV45). We employed single, global PET SUVR measurements instead of regional values. (Olsson A et al., 2005, Jagust WJ et al., 2010, Jagust WJ et al., 2015)

# AI model training Methodology

## Data Preprocessing

The data pre-processing stage involved several steps to ensure consistency, address missing values, and prepare the dataset for classification. Missing diagnostic labels were imputed by assigning the diagnosis from adjacent time points when labels above and below the missing entries were consistent. Numerical features were standardized to a normal distribution, and missing numerical values were imputed using the mean, while categorical variables were imputed using the mode. In addition, an alternative imputation strategy was tested in which missing values were predicted using supervised machine learning models, treating the missing variable as the target. Although this approach leveraged patterns within the available data, it did not yield a substantial improvement in classification performance.

To minimize potential data leakage and ensure unbiased evaluation, training and testing datasets were generated by partitioning participants based on unique IDs, such that no individual contributed data to both training and testing sets.

## AI Pipeline

A feed-forward deep neural network was implemented for classification. The architecture comprised two fully connected hidden layers with 64 and 32 neurons, respectively, both using the rectified linear unit (ReLU) activation function. To reduce overfitting, dropout layers were inserted after each hidden layer, randomly deactivating 50% of neurons after first hidden layer and 20% of neurons after second layer, during training. The model was trained using the Adam optimizer, an adaptive gradient-based method that adjusts learning rates dynamically, with categorical cross-entropy as the loss function. The output layer employed a softmax activation function to generate class probabilities. This configuration served as the standardized architecture across all classification experiments (Figure 1a).

For each configuration, model evaluation was performed using stratified 5-fold cross-validation, with participants divided into five non-overlapping groups. In each iteration, one group was reserved for testing while the remaining four were used for training. This process was repeated 10 times with shuffling between iterations to enhance generalizability and mitigate sampling bias. Final predictions for each sample were calculated as the mean of the 10 prediction scores. This approach enabled robust evaluation of classification performance across configurations and facilitated identification of data modalities most effective in distinguishing CN from MCI (Figure 1b: General Training Protocol).

Performance metrics like accuracy score, F1-score, precision and recall were computed separately for CN and MCI groups. To address the class imbalance, for all configurations that were trained the weights for classes were adjusted, so that the recall scores for CN and MCI were matched. Finally to provide AI explainability we performed shap analysis. The Shap analysis revealed features that were highly important for the model prediction.

## Classification Using Multimodal Neuroimaging, Clinical, Cognitive and Multiomics Data

Classification was performed under four data configurations to differentiate cognitively normal (CN) individuals from those with mild cognitive impairment (MCI).

1. **Biodata Only:** Included MRI volumetric, PET imaging, and CSF biomarkers, excluding cognitive measures.
2. **Cognitive Assessments Only:** Based solely on standardized neuropsychological test scores.
3. **Biodata with Cognitive Assessments:** Combined MRI volumetric measures, PET imaging, CSF biomarkers, APOE4 genotype, and cognitive test scores.
4. **In combination with Multiomics data:** Incorporated biodata and cognitive assessments with either gene expression data or plasma proteomics, thereby integrating genetic, transcriptomic, biological, and cognitive information. For samples that had multiomics data, separate models were also trained by using biodata alone and multiomics data alone for those samples as explained above.

## Impact of Cognitive assessments on prediction probability of diagnosis.

In order to further explore the impact of Cognitive assessments on prediction probability of diagnosis we explored different combinations of biodata and cognitive assessments. This is because cognitive assessment had strong influence on the prediction probability in comparison to biodata and within cognitive assessment, the memory part had more dominant role. Below are details of input features that were used to train different model variants.

1. **Model_ADNI_MEM**: Model trained using ADNI_MEM data which is a composite score based on memory assessment tests data as part of neuropsychological assessments.

2. **Model_ADNI_LAN**: Model trained using ADNI_LAN which is a composite score based on language assessment tests data as part of neuropsychological assessments.
3. **Model_ADNI_EF**: Model trained using ADNI_EF which is a composite score based on executive function assessment tests data as part of neuropsychological assessments.
4. **Model_cogass**: Model trained using all neuropsychological assessments i.e ADNI_MEM, ADNI_EF, ADNI_EF2, ADNI_LAN and ADNI_VIS (visuospatial assessment data)
5. **Model_biodata**: Model trained using only clinical data without neuropsychological assessment data.
6. **Model_no_biodata_no_ADNI_MEM**: Model trained using neuropsychological assessments except ADNI_MEM.
7. **Model_biodata_cogass**: Model trained using clinical data and neuropsychological assessment data.
8. **Model_biodata_no_ADNI_MEM**: Model trained using clinical data and neuropsychological assessments except ADNI_MEM.
9. **Model_biodata_ADNI_MEM**: Model trained using clinical data and ADNI_MEM score.
10. **Model_biodata_cogass_RAVLT**: Model trained using clinical data and neuropsychological assessments that includes RAVLT and excludes ADNI_MEM.
11. **Model_cogass_RAVLT**: Model trained using neuropsychological assessments that includes RAVLT and excludes ADNI_MEM.
12. **Model_RAVLT**: Model trained using only RAVLT scores.

# Results

## Classification Accuracy

We initially identified 16,321 samples, taken from 2430 individuals over multiple visits mainly comprising demographic features comprising age, gender, race, ethnicity and education, APOE4 genotype, and depression status. Out of these samples, we looked for samples that had only atleast one of the following biomarkers namely MRI regional volumes, CSF biomarkers that includes ABETA, PTAU and TAU, imaging biomarkers that includes FDG and AV45 PET scan (8270 samples). Finally having only samples that also included cognitive assessment features resulted in 7630 samples which were used for further analysis (Figure S1).

### Classification accuracy for various combinations of input modalities

With Demographics and biomarkers data alone we got an accuracy of 0.66 percent. Adding cognitive assessment to the input features increased the accuracy increased to 0.73 percent (7630 samples). We believe there could be possible misdiagnosis of around 1546 samples based on neuropsychological assessments. These samples were either classified as CN even though they have poor scores or as MCI even though they have good scores in the neuropsychological assessments. Removing these samples and retraining with new sample count (6084) improved accuracy to 0.74 in models that do not include the neuropsychological assessments (cognitive assessments). (Table 2).

## Biodata Model predictions for all samples

We divided out work into two parts. In the first part we focused our work on a detailed investigation of the diagnostic capability of the deep learning classifier trained by excluding cognitive assessments from our feature sets to distinguish between CN and MCI subjects. This is because cognitive assessment data have been used for diagnosis of individuals and hence could be heavily subjected to data leakage. We assess the model’s classification performance, feature’s separation between CN and MCI, and delve into SHAP value explanations to identify the most influential features guiding the model’s predictions. In the second part we looked at how the Models trained with and without cognitive assessments as input feature impact the prediction probability.

### Feature Analysis:

The Total number of samples (6084) with 64 clinical features were separated into 2 groups based on the diagnosis: CN (2853) (842 unique participants) and MCI (3231) (1069 unique participants). The counts of categorical features such as APOE4 status, Education status, Depression status, FDG positive, and Abeta positive were looked separately for CN and MCI as shown in the table

T-test was conducted for all the features between group-CN and group-MCI to test for significance. Most significant features are Left hippocampus, right hippocampus, left entorhinal, right amygdala, right entorhinal, ABETA, right temporal pole, right middle temporal, right inferior temporal, AV45, right fusiform, TAU, right medial orbitofrontal, right bankssts, right inferior parietal, right pallidum, right caudal middle frontal, AGE (Figure 2a).

We also looked at the volumetric differences between CN and MCI samples across different MRI regional volumes (Figure 2b). As expected there is clear reduction in regional volumes across different brain regions in MCI compared to CN and also clear gradient in terms of reduction amount with hippocampal and entorhinal regions strongly affected followed by adjacent medial temporal regions. Regionals such as precentral and paracentral are least affected.

## Model prediction Analysis:

Looking at the model prediction we found that the mean probability of CN for all true CN samples (n=2853) was around 0.64 and the mean probability of MCI for all true MCI samples (n=3231) was 0.71 (Table 3). This shows that the model is quite confident when it comes to MCI sample prediction than CN sample prediction. And the distribution pattern were also quite different with MCI probability values (for the MCI samples) were more skewed to higher values as shown in the figure (Figure 2c).

The overall accuracy is around 74.2 %. Looking at the performance metrics, 75.2% (n=2145) of CN samples were predicted correctly (True negative) and so the false positive (CN misclassified as MCI) was 24.8% (n=708). Similarly 73.4% (n=2371) of MCI samples were predicted correctly (True positive) and so the false negative (MCI misclassified as CN) was 26.6 %( n=860).

## SHAP Analysis:

To interpret the inner workings of the model, finding any correlation between the feature analysis and model’s result, SHAP values were computed. These quantify the contribution of each input feature to the model’s final prediction. The features that contribute the most for MCI prediction are left and right hippocampus, gender, right and left entorhinal, left inferior lateral ventricles, education, left middle temporal etc (Figure 2d). The features that contribute the most for CN prediction were left and right hippocampus, gender, right and left entorhinal, left inferior lateral ventricles, education, APOE4 etc. The high values features were mostly the same for both CN and MCI, with medial temporal lobe regions playing dominant role.

The shap waterfall plot shows that for CN prediction the left hippocampus alone pushes the prediction by -0.04 towards CN, and 45 other features excluding education, right hippocampus, gender, right entorhinal, APOE4 status 2.0, left entorhinal, left inferior lateral ventricle, right inferior temporal and FDG status combined has only an influence weight of -0.04.

## Effect of risk factor combination on MCI probability prediction value

We looked at how risk factors combinations impact the probability of prediction. When the samples had more (less) risk factors the prediction probability for MCI increases (decreases). Figure (Figure 3a) shows the MCI probability for different combinations of two risk factors –APOE4 (genetic) and depression (modifiable risk factor) (Figure S2). As you can see the Probability of mci is proportional to degree of different risk factor combinations present in the sample.

### Shap analysis

The Shap analysis also reflects assignment of higher values to the risk factors present in the subgroup in addition to the usual high value features related to medial temporal regions such as hippocampus, entorhinal etc. For MCI samples with depression, the depression status comes at top and not APOE4, for MCI samples with one APOE4 allele, the APOE4 comes at top and not depression status, when both are present both risk factors comes at the top, Finally, for samples where both of these risk factors are absent, the top shap features are only the usual high value features related to medial temporal regions. The waterfall plot also shows as the risk factors for MCI increases the probability of MCI increases reflected in more rightward shift of cumulative probability towards probability of one (Figure 3b, Figure 3c,).

### Feature Analysis

Furthermore we found the severity of disease determined by risk factor combinations matches the probability of the MCI and hence prediction of CN and MCI. For example MCI samples with one APOE4 allele and suffering from depression have more hippocampal volume damage compared to MCI samples of both depressed people with no APOE4 allele and non-depressed people with one apoe4 allele (Figure 3d and 3e). However we cannot rule out the possibility of distinct brain regions being selectively affected in depressive individuals which could cause cognitive impairment. Also we looked at the difference in magnitude of volumetric reduction across different MRI regional volumes for MCI samples from APOE4 individuals with one allele and MCI samples from individuals without APOE4 allele with respect to cognitively normal individuals without APOE4 allele risk factor across different MRI regional volumes (Figure 3f and 3g). As expected there is more reduction in regional volumes across different brain regions in MCI samples from APOE4 individuals with one allele compared to MCI samples from individuals without APOE4 allele.

## Analyzing prediction accuracy by grouping samples based on prominent input features.

For further analysis we were interested in subgrouping samples optimally into different accuracy groups to identify which samples were easy to identify and which ones were difficult. This would help us to identify ways to improve the accuracy for difficult to diagnose samples. In order to do this, we grouped the samples based on the APOE4 and hippocampus volume values and looked at the average prediction under each group. We selected these two features for grouping because they have strong influence on the prediction and are more orthogonal in their mutual influence whereas other input combinations were either had relatively less influence on prediction or strongly correlated with one another resulting in poor grouping of samples. We divided right hippocampus volume into four quadrants from small (Q1) to high volume (Q4). We looked only APOE4 0 and APOE4 1 samples as APOE4 2 samples are distinct and easy to predict and less in number. The samples were divided into eight groups. The average accuracy levels of each group were shown in figures and tables (See Table 4a,Table 4b, Figure 4a, Figure 4b, Figure SF 3).

There were in total 5184 samples that had both hippocampal volume values and APOE4 data with 2541 CN count and 2643 MCI count. The overall accuracy is around 75 percent. The subgroups that had best prediction accuracy were are CN samples with larger Hippocampus with no apoe4 alleles and MCI samples with smaller hippocampus and heterozygous apoe4 alleles (CN_APOE4_0_Hipp_Q3Q4, MCI_APOE4_1_Hipp_Q1Q2). These subgroups accounted for 39 percent of samples and their overall prediction accuracy is around 90 percent.

We found that subgroups that performed worst (around 40 percent accuracy) are the ones that belong to opposite spectrum of the best performing subgroups that is CN samples with smaller Hippocampus and heterozygous apoe4 allele and MCI samples with larger hippocampus and no apoe4 alleles (MCI_APOE4_0_Hipp_Q3Q4, CN_APOE4_1_Hipp_Q1Q2). These subgroups accounted for 15 percent of samples and they contributed to 36 percent of false predictions (465/1292)

In the mixed categories, hippocampal volume size dominates prediction accuracy compared to APOE4 allele. Samples that are either CN with bigger hippocampus and apoe4 1 allele or MCI with smaller hippocampus and no apoe4 alleles had accuracy are 80 percent (CN_APOE4_1_Hipp_Q3Q4, MCI_APOE4_0_Hipp_Q1Q2). And finally samples that are either CN with smaller hippocampus and no apoe4 allele or MCI with bigger hippocampus but have one apoe4 alleles have around 65 percent accuracy (CN_APOE4_0_Hipp_Q1Q2, MCI_APOE4_1_Hipp_Q3Q4).

If we exclude the samples whose diagnosis are highly odd with the risk factors/biomarkers (MCI_APOE4_0_Hipp_Q3Q4, CN_APOE4_1_Hipp_Q1Q2), the rest of the samples accounted for 85 percent of sample size and had overall accuracy of 81 percent.

## Analysis of Subgroups with intermediate prediction accuracy

We further analysed the subgroups that have intermediate prediction accuracies (60-80 percent prediction accuracy) to find ways improve prediction accuracies and identify novel biomarkers for these subgroups (see Figure 5a, Figure 5b, Figure 5c).

Subgroups such as CN_APOE4_1_Hipp_Q3Q4 and MCI_APOE4_0_Hipp_Q1Q2 have top shap values similar to subgroups that have good predictions except that values are less than those subgroups. MCI_APOE4_0_Hipp_Q1Q2 have pathology that are less severe than MCI_APOE4_1_Hipp_Q1Q2 but severe enough compared to CN individuals to be in MCI. Similarly CN_APOE4_1_Hipp_Q3Q4 have some damage but not severe enough to be MCI Their prediction accuracy is around 80 percent.

The more interesting one are the groups that have either smaller hippocampus yet CN (CN_APOE4_0_Hipp_Q1Q2) or larger hippocampus yet MCI (MCI_APOE4_1_Hipp_Q3Q4). Their prediction accuracy is around 65 percent that is 2 out of 3 samples were correctly identified. In general samples the CN_APOE4_0_Hipp_Q1Q2 belong to older age group and samples in MCI_APOE4_1_Hipp_Q3Q4 belong to younger age group. Their shap features deviate from usual shap values features such as hippocampus, entorhinal etc. as they are counterintuitive to usual factors that either contribute to the pathology or resist the pathology. Whole brain seems to be one biomarker that could play major role in these subgroup compared to rest of the subgroups where they play only minimal role.

## Analysis of Prediction results from Multiomics trained Deep learning Models

We found a prediction accuracy of 83 percent for deep learning models that had been trained using biodata combined with gene expression data which is higher than the deep learning models trained with biodata alone for the same samples (72 percent). Even the deep learning models trained with gene expression data alone also had higher accuracy of 78 percent. We also looked at the prediction accuracy for subgroups especially the ones that had low accuracy with biodata. We specifically looked at subgroups CN_APOE4_0_Hipp_Q1Q2 and MCI_APOE4_1_Hipp_Q3Q4. The subgroups also had high accuracy when compared with accuracy results from models trained with biodata alone. We found that probesets belonging to the genes EIF2A, EGR1 and ENAH had high shap values for CN_APOE4_0_Hipp_Q1Q2 and probesets belonging to the genes SUGP2, FOSB, ENAH and EGR1had high shap values for MCI_APOE4_1_Hipp_Q3Q4 (see figure 6).

Similarly in the case of models trained with proteomic data, we found a prediction accuracy of 87 percent for deep learning models that had been trained with biodata combined with proteomics data (see table) which is however only slightly higher than the deep learning models trained with biodata alone for the same samples (85 percent). Similarly subgroups CN_APOE4_0_Hipp_Q1Q2 and MCI_APOE4_1_Hipp_Q3Q4 also had high accuracy when compared with accuracy results from models trained with biodata alone. We found that analytes such as Apolipoprotein E (Apo E), Transthyretin (TTR), CD 40 antigen, Interleukin-3, Macrophage Inflammatory Protein-1 alpha, Plasminogen Activator Inhibitor 1, Apolipoprotein D, Testosterone- Total, Cortisol, C-Reactive Protein (CRP) had high shap values for CN_APOE4_0_Hipp_Q1Q2 and analytes such as Apolipoprotein D, Kidney Injury Molecule-1, Osteopontin, Fetuin-A, Alpha-1-Antichymotrypsin, Serotransferrin, Angiotensinogen, Matrix Metalloproteinase-1, Hepatocyte Growth Factor, Brain Natriuretic Peptide had high shap values for MCI_APOE4_1_Hipp_Q3Q4 (see figure 7).

## Impact of Cognitive assessments and Biological data on prediction probability of diagnosis: Results from different model variants

To further explore the impact of Cognitive assessments and biological data on prediction probability of diagnosis we explored different combinations of biodata and cognitive assessments. The results (figure 8, Table 5) show to differentiate CN and MCI, model trained with clinical data alone as input, gave 74.5 percent accuracy (Model_biodata) as mentioned before and model trained with all neuropsychological assessments without clinical data as input gave accuracy of 90.7 percent (Model_cogass). The Model trained with all neuropsychological assessments and clinical data as input did not improve the accuracy and in fact slightly reduced the accuracy to around 90.2 percent (Model_biodata_cogass) when comparing with model trained with neuropsychological assessments alone (Model_cogass).

However there could be potential data leakage as the ADNI_MEM score includes MMSE data which is used in for the diagnostic criteria for Alzheimer disease. So we looked at the performance of models without ADNI_MEM data. Models trained with neuropsychological assessments data except ADNI_MEM gave 80 percent accuracy (Model_no_biodata_no_ADNI_MEM) and Models trained with neuropsychological assessments data except ADNI_MEM but with clinical data gave 84 percent accuracy (Model_biodata_no_ADNI_MEM). Also ADNI_MEM data alone (Model_ADNI_MEM) as input provided 87.7 percent accuracy, whereas model trained with ADNI_EF data alone (Model_ADNI_EF) or ADNI_LAN data alone (Model_ADNI_LAN) gave accuracy of 76.8 percent and 75.5 percent respectively. In essence, the model trained with all 5 neuropsychological assessments as inputs only improved the score by 3 percent (compared to model trained with ADNI_MEM ) to 90.7 (Model_cogass) percent.

## Shap Analysis details for different model variants

Shap Analysis (Figure 9 A and B) reveal relative contribution of input features in model predictions. As you can see cognitive assessment plays dominant role in prediction compared to clinical data (shap_waterfall_plot_biodata_cogass_MCI, shap_waterfall_plot_biodata_cogass_CN) and within which the memory assessment dominates more both for CN and MCI prediction. Also degree of left and rightward shift reflects the overall prediction probability of MCI for CN (towards zero) and MCI (towards one) and shift is greater for models trained with cognitive assessment with or without biodata.

## Models prediction show strong bias towards input feature used for training

The prediction accuracy for subgroups show strong bias towards input feature used for training (Figure 10). For example, subgroup MCI_ADNIEF_Q1Q2_ADNI_MEM_Q3Q4 have MCI samples whose memory scores are high and executive function scores are low (Figure 10 top left). Model trained with ADNI_MEM (model_ADNI_MEM) alone have very low accuracy for this subgroup as high memory score pushes the prediction towards CN. However the model trained with cognitive assessments without ADNI_MEM (model_no_biodata_no_ADNI_MEM), the prediction accuracy is very high as low Executive function aligns with MCI prediction. The same pattern is observed for subgroup CN_ADNIEF_Q3Q4_ADNI_MEM_Q1Q2 (Figure 10 top right) which correspond to CN samples whose memory scores are low and executive function scores are high. The pattern is reversed for subgroups MCI_ADNIEF_ Q3Q4_ADNI_MEM_ Q1Q2 and CN_ADNIEF_Q1Q2_ADNI_MEM_Q3Q4 where predictions are poor for memory excluded models and high for memory included models (Figure 10 bottom left and bottom right).

The input features influence on the prediction probability for these subgroups can be more clearly observed in shap waterfall plots (Figure 11). In Figure 11 A-1 top, you can observe that for model trained with cognitive assessment data alone, in subgroup, MCI_ADNIEF_Q1Q2_ADNI_MEM_Q3Q4, the EF and other non-memory assessments pushes the prediction probability towards MCI (towards 1.0), whereas the ADNI_MEM pushes it strongly towards lower prediction probability (favouring CN) against the actual diagnosis. The inverse pattern is observed for CN_ADNIEF_Q3Q4_ADNI_MEM_Q1Q2 (Figure 11 A -1 bottom) where non-memory assessments pushes the prediction probability towards CN in line with the diagnosis but ADNI_MEM pushes it strongly towards MCI. So the overall prediction probability doesn’t change from average expected probability.

In the case of Models trained with biodata alone (Figure 11 A -2), for the samples that belong to the subgroup MCI_ADNIEF_Q1Q2_ADNI_MEM_Q3Q4, there is not much change in overall prediction probability from average expected probability but for subgroup CN_ADNIEF_Q3Q4_ADNI_MEM_Q1Q2, the input features shift the prediction probability towards CN in line with the diagnosis.

In the models trained with input features both from biodata and cognitive assessments (Figure 11 A -3), the average prediction probability is more in line with the actual diagnosis. For MCI_ADNIEF_Q1Q2_ADNI_MEM_Q3Q4 its 0.614 (Figure 11 A -3 top) which is better than 0.555 (Figure 11 A -1 top) for the same subgroup for model trained with cognitive assessment data alone. In same way, for CN_ADNIEF_Q3Q4_ADNI_MEM_Q1Q2 its 0.475 which is much better than 0.583.

Even in the extreme cases where the cognitive assessment scores are very odd with the diagnosis i.e subgroups MCI_ADNIEF_Q3Q4_ADNI_MEM_Q3Q4 (MCI diagnosis but have high memory and executive function scores) and CN_ADNIEF_Q1Q2_ADNI_MEM_Q1Q2 (CN diagnosis but have low memory and executive function scores) (Figure 11 B), the models trained with biodata alone is more in line with the actual diagnosis (Figure 11 B -3), more so for CN diagnosis (Figure 11 B -3 bottom). However the effects are masked when combined with cognitive assessments whose influence on prediction probability are very strong (Figure 11 B -2).

Finally, we also replaced ADNI_MEM with Ray Auditory Verbal Learning Tests. Models trained with clinical data and neuropsychological assessments data that excludes ADNI_MEM but includes RAVLT (Model_biodata_cogass_RAVLT) gave accuracy of 89 percent, and models trained with neuropsychological assessments data that excludes ADNI_MEM but includes RAVLT (Model_cogass_RAVLT) gave 87 percent accuracy (Table 5) and Models trained with only RAVLT (Model_cogass_RAVLT) gave 84 percent accuracy. The shap analysis shows RAVLT_immediate have the strongest influence but not as strong as ADNI_MEM but still gives an overall accuracy of close to 89 percent (Figure 12). This indicates the RAVLT_immediate score improves the accuracy without having too much influence to suppress the importance of other features and cause bias (Figure 12). These findings shows that careful combination of multiple input features to capture complementary information yet avoiding label leakage can lead to better prediction probability and without strong bias by a single input feature.

A secondary analysis compared predictions between clinical-only model (accuracy: ~74%) and a cognitive only model (accuracy: ~91%). We were especially interested in true negative samples from Cognitive model (n=2599) that were predicted as MCI (n = 489) in clinical feature only based model. The average MCI probability of these samples were p=0.68 from clinical model. Whereas the samples that were predicted as MCI in both cognitive and clinical models, the average MCI probability of these samples were p=0.85 from clinical model (unpublished observations). This could suggest that the clinical model identifies the underlying pathological changes towards MCI even in individuals who are still cognitively normal at behaviour level which is further explored below.

## Comparing predictions of Biological data models trained with and without cognitive assessment across RAVLT memory score distribution

The model predictions that involves cognitive assessments (Model_biodata_cogass_RAVLT) have higher accuracy but also have strong probability values, i.e most CNs are strongly predicted as CN (prob_cn > 0.9) and most MCIs are strongly predicted as MCI (prob_mci > 0.9). And there are only few samples with in-between probability values. This is because the assessments have strong tie to the diagnostic criteria. The predictions also align well with overall prevalence of MCI across RAVLT_immediate scores distribution (Figure 13A, left). The probability predictions based on biological data without cognitive assessment data are somewhat linear (and less accurate), but still follows the overall MCI prevalence trend across RAVLT_immediate scores distribution (Figure 13A, Right). This is also reflected in shap value patterns. For high intermediate RAVLT_immediate scores (42-50) (where there are more CN), the average shap values distribution for various features are towards CN and for low intermediate RAVLT_immediate scores (25-32) (where there are more MCI), the average shap values distribution for various features are towards MCI (Figure 13B). We were also interested to look at changes in the biological and other cognitive assessments across RAVLT_immediate score distribution. Figure 13C shows the how the average scores of some of the features changes across RAVLT_immediate score distribution.

# Discussion

## Multimodal data improves Model Prediction accuracy.

We initially evaluated several machine learning approaches, including Random Forest, XGBoost, logistic regression, and deep learning models, to compare their performance. As the overall performance did not differ substantially across these methods, we focused on the broader applicability of artificial intelligence techniques for distinguishing individuals with mild cognitive impairment (MCI) from cognitively normal participants. We selected deep learning as our primary AI method, consistent with its widespread use in recent research.

We then focused our research more on examining the impact of population heterogeneity in detail—an important yet understudied factor in this domain. Our findings show that in order to accurately distinguish between cognitively normal (CN) individuals and those with mild cognitive impairment (MCI) among heterogeneous population, it is crucial to combine multiple types of data modality rather than rely on any single source. The major modalities we considered are MRI volumetric data, Fluid and imaging biomarkers, Multiomic biomarkers and Cognitive assessment. This aligns with the complex nature of Alzheimer’s disease (AD), which involves several overlapping processes, and using multimodal data can capture different aspects of the diseases including cognitive changes, amyloid and tau pathology, hippocampal atrophy, and genetic and lifestyle risk factor influence etc. This underscores the complementary value of adding molecular-level data to imaging and clinical information

When trained alone, cognitive assessments were the most predictive single input modality. This is not surprising, since the clinical diagnosis itself is based on neuropsychological tests involving the same cognitive measures. Thus, creating a risk of circular logic and diagnostic or label leakage. To mitigate label leakage, we selected cognitive tests that were not part of the formal diagnostic criteria such as RAVLT scores. Through this careful combination of multiple input features to capture complementary information yet avoiding label leakage we improved the overall accuracy to 89 percent and also reduced strong bias towards any single input modality or feature.

Model trained using biological features alone (comprising mainly of demographic variables, MRI volumetric data, Fluid and imaging biomarkers, genotype etc.) without cognitive assessment and multi-omics data is less accurate. One major factor contributing to less accuracy seen in model trained with biological features alone could be the high noise or variability associated with biological features even after accounting for disease heterogeneity. However the predictions based on biological features alone are useful in terms assessing the extent of biological changes contributing to the cognitive declines. Models trained with gene expression or proteomics in general performed significantly better. However the low sample size and large feature sets used for training these models warrants further evaluations for robust generalizations of the predictions.

## MCI probability value reflects the degree of risk factor combinations.

Our findings show that the risk factors combinations influences the gradient in the probability of prediction. Samples that have more risk factors, for example, individuals with atleast one APOE4 allele and history of depression have higher MCI prediction probability value compared to individuals with no apoe4 allele and/or no history of depression, which is also reflected in Shap values importance and severity of disease pathology. These findings show that AI tools can be used reliably from a precision diagnosis perspectives as well as to provide an assessment of degree of pathology in individuals.

## Efficient subgrouping improves interpretability of prediction performance of AI models

We did a systematic analysis on models accuracy in predicting samples MCI probability especially focusing which groups had good accuracy and which ones had poor accuracy. By stratifying participants using hippocampal volume and APOE4 genotype, we identified four distinct prediction accuracy tiers (~90%, ~80%, ~65%, and ~40%). The reason behind selecting hippocampal volume and APOE4 genotype are because these are the two most significant factors influencing prediction probability, and are available for most samples used for training. These two factors are also relatively orthogonal (possibly influencing different overlapping yet complementary pathogenic mechanisms), leading to sufficient sample size for all four groups.

The highest prediction accuracy was achieved in subgroups where biomarkers and clinical status were aligned as expected. These were cognitively normal (CN) individuals with large hippocampal volumes and no APOE4 alleles, and MCI individuals with small hippocampal volumes who were APOE4 positive. And they also account for relatively large number of samples.

Conversely, accuracy was consistently lower for individuals with atypical biomarker patterns. This included CN individuals with small hippocampi and APOE4 alleles, or MCI patients with preserved hippocampal volume and APOE4 negative. And these samples though in less number, account for most wrong predictions. These findings suggest that the model's reliability is strongest when multiple risk factors and structural biomarkers are congruent with the diagnosis.

And finally individuals with combinations of resilient and risk factor i.e. MCI individuals with APOE4 alleles but larger hippocampi or CN individuals without APOE4 allele but smaller hippocampi have intermediate accuracy levels and also have unique shap value combinations.

Subgroups with discordant biomarker-risk profiles (e.g., MCI with small hippocampi but APOE4 negative, CN with large hippocampal volumes but APOE4 positivity etc.) may also reflect alternate or mixed pathological mechanisms (vascular contributions, resilience factors, or atypical AD variants). While Alzheimer’s disease–related MCI is associated with amyloid pathology, we also identify clinically defined MCI individuals with normal amyloid-β levels whose MCI probability prediction value is usually low and pathological severity is less severe compared to MCI individuals with abnormal amyloid-β levels (unpublished observation). Our results therefore shows the importance of considering heterogeneity in disease pathways and the risk factor and resilient factor combinations to determine pathological severity and model performance. The prediction results for the samples in these subgroups also reinforce the use of multi-modal data especially genotype, fluid and MRI volumetric biomarkers in improving prediction accuracy.

Our work aligns with similar studies. For example, M. Kikuchi et al 2022 used a model to simultaneously subtype MCI patients and predict their conversion to Alzheimer’s disease. Using multimodal features, their model identified five MCI subtypes and achieved an average F1 score of 0.721. However, their primary goal was to capture heterogeneity within a limited dataset and only on MCI subtyping. In another study, Korolev et al. 2016 used clinical, MRI, and plasma data to predict MCI-to-AD progression with approximately 80% accuracy. Their work did not subgroup MCI individuals and relied heavily on cognitive assessments, which may limit its ability to distinguish cognitively normal people from those with early MCI.

## Feature importance and novel biomarker identification

Using SHAP analysis, we gained a clearer understanding of our model's predictions. The analysis consistently showed that hippocampal and entorhinal volumes, APOE4 genotype, and amyloid/tau levels were the most important predictive features. Shap values also reflects the models ability to capture the complex non-linear interactions among various input features. For example as we discussed in previous section MCI individuals with atleast one APOE4 alleles but larger hippocampi and CN individuals without APOE4 allele but smaller hippocampi have unique set of features such as whole brain volume that have high feature importance which are not easy to identify using regular statistical methods. Shap values also reflect the risk factor and resilient factors that are unique to the individual samples for example depression status, education status, apoe4 status etc. Our multi-omics models also identified new molecular markers with diagnostic potential and possibly therapeutic targets. For example, altered expression of the EIF2A, ENAH, EGR1 & FOSB genes, and proteomic markers like apolipoproteins and inflammatory mediators served as key predictors within specific subgroups which aligns well with previous researches on the role of synaptic, metabolic, and immune pathways in AD. EIF2A integrates cellular stress and proteostasis. Chronic phosphorylation of eIF2α in AD suppresses global synaptic protein synthesis while paradoxically upregulating BACE1 driving amyloidogenesis and cognitive impairment independent of plaque load (Ohno M et al., 2014). ENAH (Mena) is an actin-regulatory protein essential for dendritic spine morphogenesis. Its dysregulation by Aβ oligomers destabilizes the actin cytoskeleton, leading to dendritic spine loss (Vidaki M et al., 2017), while EGR1 is an Immediate Early Gene (IEG) crucial for initiating the transcriptional programs required for LTP and memory consolidation (Duclot F et al., 2017). These dysregulated genes can be used as novel, actionable targets for biomarker development and therapeutic intervention in biologically defined AD subtypes beyond the traditional amyloid/tau hypothesis. All these findings shows SHAP analysis as a potential tool for Artificial Intelligence based precision medicine diagnosis.

## Importance of Biological data over cognitive assessments for Dementia

A major challenge in dementia diagnosis is its reliance on cognitive tests, despite clear evidence that biological damage occurs long before symptoms appear. In our study also we found a strong linear relationship between an individual's biological markers and their cognitive scores. For example, a person with a higher-risk cognitive score (e.g., 70th percentile) typically shows more biological damage than someone at lower risk (e.g., 90th percentile), even when predictions based on cognitive scores alone are nearly identical and both individuals are considered cognitively normal. In our selected ADNI data there were samples from individuals who were CN and later on converted to MCI. The probability of prediction for MCI for these high risk samples based on biological data is relatively higher compared to cognitive assessment based prediction (unpublished observations). However because of small size we were unable to do rigorous analysis for statistical significance. Taken together along with population heterogeneity, the work shows that our AI based models using biological datasets in combination with cognitive assessment can help to identify at-risk individuals at the pre-clinical and prodromal stages itself more precisely than using cognitive assessments alone.

## AI-based diagnostic tools and implications for precision medicine

Our study demonstrates that interpretable AI models offer significant clinical value beyond simple classification. By breaking down predictions to show the contribution of each feature, SHAP analysis makes the model's recommendations transparent and actionable for clinicians. For a complex disorder like AD, where no single biomarker is definitive, this kind of probabilistic, feature-weighted approach is more clinically useful than rigid, rule-based systems such as ATN framework (Jack CR Jr et al., 2016). Moreover, using the cut-off criteria for biomarkers has some limitations, for example apart from pathological reduction in hippocampal volume there is age associated reduction in hippocampal volumes seen even in normal individuals. Similarly CSF abeta levels impact on pathological changes can vary depending on APOE4 status etc. Hence Artificial intelligence with interpretability coupled with its ability to capture non-linear interactions across several feature dimensions enables a robust precision medicine approach—tailoring risk assessment, monitoring, and intervention to the individual’s unique biomarker profile.

# Limitations and future directions

This study required large, high-quality datasets with diverse features to capture the substantial heterogeneity associated with dementia. As such, rigorous data curation, consistent reporting, and long-term quality control were critical. Conducting a study of this scope also necessitates multi-center coordination over many years, during which advances in imaging modalities, analytic tools, and laboratory techniques must be continuously managed, alongside the high cost of extensive investigative testing. Consequently, despite careful oversight, the possibility of clerical or procedural errors cannot be fully excluded.

Several additional limitations warrant consideration. The ADNI cohort does not fully reflect the general population; it contains a higher proportion of male participants, individuals with MCI, and white participants, as well as a selection bias toward monitoring MCI individuals and those carrying APOE4 alleles. Moreover, the clinical diagnostic labels used in ADNI are based only on neuropsychological assessments which are partly subjective, leading to labeling errors which impacts model prediction. Prior studies have shown that clinical diagnoses of Alzheimer’s disease correspond to underlying neuropathology for only about 70–90% of the time (Beach et al., 2012). Studies have also shown that many CN and MCI diagnosis can be re-categorized thereby improving accuracy of disease progression [Edmonds EC et al., 2019]. The multi-omics models, though had good accuracy in prediction, the low sample size warrants further validation with large samples. Although ADNI is a longitudinal study, our work is largely cross-sectional, because of limited datasets for studying CN-to-MCI transition. ADNI’s design places greater emphasis on tracking MCI-to-AD conversion rather than CN-to-MCI transition.

In the current study, missing values were handled using simple mean imputation. While this approach is widely used and straightforward, it does not leverage potential nonlinear relationships or interactions among features. Future work should explore advanced imputation strategies, including machine learning–based methods such as Random Forest imputation, multiple imputation, or autoencoder-based approaches. These methods may better capture underlying data structure and improve model robustness, particularly in datasets with substantial missingness or heterogeneous input types. Also though ADNI dataset is large and extensive, future work should include external validation using independent datasets to further assess the robustness and generalizability of our findings. Evaluating model performance across diverse cohorts will be essential for confirming its applicability in broader clinical and research settings. Finally, including additional lifestyle, vascular, and environmental biomarkers may further improve the precision and clinical applicability of our models. Addressing these limitations will be an important focus of future research.

# Conclusion

In summary, accurate prediction of CN versus MCI requires multimodal integration of imaging, genetic, molecular, and clinical features that enable complementary information. Artificial Intelligence models trained using such multimodal data will also help to identify at-risk individuals (for MCI) more precisely than using cognitive assessments alone. Subgrouping by hippocampal volume and APOE4 genotype revealed distinct strata of prediction reliability, identifying sub-groups to be focused for improving prediction accuracy. Our Interpretable AI models not only showed improved diagnostic accuracy but also identified subgroup-specific biomarkers that may inform tailored interventions accounting for the diverse mechanisms of the disease. Together, these findings support the use of multimodal, explainable AI as a valuable precision diagnostic tool for Alzheimer’s disease, across preclinical and prodromal stages, moving beyond traditional rule-based frameworks toward individualized risk stratification and management.

# Data Availability

The data used in the study is publicly available (https://ida.loni.usc.edu) and can be requested at https://adni.loni.usc.edu

# Acknowledgement

Data collection and sharing for this project was funded by the Alzheimer's Disease Neuroimaging Initiative (ADNI) (National Institutes of Health Grant U01 AG024904) and DOD ADNI (Department of Defense award number W81XWH-12-2-0012). ADNI is funded by the National Institute on Aging, the National Institute of Biomedical Imaging and Bioengineering, and through generous contributions from the following: AbbVie, Alzheimer’s Association; Alzheimer’s Drug Discovery Foundation; Araclon Biotech; BioClinica, Inc.; Biogen; Bristol-Myers Squibb Company; CereSpir, Inc.; Cogstate; Eisai Inc.; Elan Pharmaceuticals, Inc.; Eli Lilly and Company; EuroImmun; F. Hoffmann-La Roche Ltd and its affiliated company Genentech, Inc.; Fujirebio; GE Healthcare; IXICO Ltd.; Janssen Alzheimer Immunotherapy Research & Development, LLC.; Johnson & Johnson Pharmaceutical Research & Development LLC.; Lumosity; Lundbeck; Merck & Co., Inc.; Meso Scale Diagnostics, LLC.; NeuroRx Research; Neurotrack Technologies; Novartis Pharmaceuticals Corporation; Pfizer Inc.; Piramal Imaging; Servier; Takeda Pharmaceutical Company; and Transition Therapeutics. The Canadian Institutes of Health Research is providing funds to support ADNI clinical sites in Canada. Private sector contributions are facilitated by the Foundation for the National Institutes of Health (www.fnih.org). The grantee organization is the Northern California Institute for Research and Education, and the study is coordinated by the Alzheimer’s Therapeutic Research Institute at the University of Southern California. ADNI data are disseminated by the Laboratory for Neuro Imaging at the University of Southern California.

# Author Contributions

**SKM:** *Conceptualization, Methodology, Software, Data Curation, Investigation, Formal Analysis, Visualization, Writing – Original Draft, Writing – Review & Editing, Supervision, Project Administration, Validation.* SKM contributed to the study design and project goals, clinical relevance and applicability and the biological details of the project, data preparation, data analysis and interpretation, feature selection, deep-learning model development and training, collection of results and interpretation and literature review. SKM prepared the original draft of the manuscript and figures, except for those sections contributed by other authors as specified below. SKM reviewed, edited and revised the manuscript.

**AS**: *Software, Investigation, Visualization, Writing – Original Draft, Validation.* AS contributed to data analysis, model training, and literature review, AS contributed to material and methods and related figures for original draft. AS worked primarily under the supervision of SKM, with NDH providing additional supervision on clinical and biological concepts relevant to the work.

**NDH:** *Conceptualization, Methodology, Data Curation, Formal Analysis, Writing – Original Draft, Writing – Review & Editing, Supervision, Validation*. NDH contributed to study design and project goals, clinical relevance and applicability and the biological details of the project, feature selection, data and results interpretation and the literature review. NDH wrote the introduction for the original draft, reviewed and edited the manuscript, and reviewed the figures.

# Funding

The authors and the project received no funding support.

# Competing interests

The authors have no competing interests to report.

# References

Patterson C. World Alzheimer report 2018. London: Alzheimer’s Disease International, 2018. “Dementia,” World Health Organization, accessed July 31, 2023, https://www.who.int/news-room/facts-in-pictures/detail/dementia.

World Alzheimer Report-2023 https://www.alzint.org/resource/world-alzheimer-report-2023/

WHO factsheets https://www.who.int/news-room/fact-sheets/detail/dementia

DeTure, M. A., & Dickson, D. W. (2019). The neuropathological diagnosis of Alzheimer’s disease. *Molecular Neurodegeneration, 14*(1), 32. https://doi.org/10.1186/s13024-019-0333-5

Livingston, G., Huntley, J., Liu, K. Y., Costafreda, S. G., & Selbæk, G., et al. (2024). *Dementia prevention, intervention, and care: 2024 report of the Lancet Standing Commission*. The Lancet. Advance online publication. https://doi.org/10.1016/S0140-6736(24)01296

Dubois, B., Hampel, H., Feldman, H. H., Scheltens, P., Aisen, P., et al. (2016). Preclinical Alzheimer’s disease: Definition, natural history, and diagnostic criteria. Alzheimer’s *&* Dementia, 12(3), 292–323. https://doi.org/10.1016/j.jalz.2016.02.002

Marquez F, Yassa MA. Neuroimaging Biomarkers for Alzheimer’s Disease. Molecular Neurodegeneration. 2019;14:21. https://doi.org/10.1186/s13024-019-0325-5

K.B. Walhovd, A.M. Fjell, J. Brewer, L.K. McEvoy, C. Fennema-Notestine, D.J. Hagler, R.G. Jennings, D. Karow, A.M. Dale, the Alzheimer's Disease Neuroimaging Initiative Combining MR Imaging, Positron-Emission Tomography, and CSF Biomarkers in the Diagnosis and Prognosis of Alzheimer Disease American Journal of Neuroradiology Feb 2010, 31 (2) 347-354; DOI: 10.3174/ajnr.A1809 https://www.ajnr.org/content/31/2/347

Uleman JF, Melis RJF, Ntanasi E, Scarmeas N, Hoekstra AG, Quax R, Rikkert MGMO; Alzheimer's Disease Neuroimaging Initiative. Simulating the multicausality of Alzheimer's disease with system dynamics. Alzheimers Dement. 2023 Jun;19(6):2633-2654. doi: 10.1002/alz.12923.

Michela Pievani, Samantha Galluzzi, Paul M. Thompson, Paul E. Rasser, Matteo Bonetti, Giovanni B. Frisoni, APOE4 is associated with greater atrophy of the hippocampal formation in Alzheimer's disease, NeuroImage, Volume 55, Issue 3, 2011, Pages 909-919, ISSN 1053-8119, https://doi.org/10.1016/j.neuroimage.2010.12.081

Sperling RA, Aisen PS, Beckett LA, Bennett DA, Craft S, Fagan AM, Iwatsubo T, Jack CR Jr, Kaye J, Montine TJ, Park DC, Reiman EM, Rowe CC, Siemers E, Stern Y, Yaffe K, Carrillo MC, Thies B, Morrison-Bogorad M, Wagster MV, Phelps CH. Toward defining the preclinical stages of Alzheimer's disease: recommendations from the National Institute on Aging-Alzheimer's Association workgroups on diagnostic guidelines for Alzheimer's disease. Alzheimers Dement. 2011 May;7(3):280-92. doi: 10.1016/j.jalz.2011.03.003.

Karaman BK, Mormino EC, Sabuncu MR; Alzheimer’s Disease Neuroimaging Initiative. Machine learning based multi-modal prediction of future decline toward Alzheimer's disease:

An empirical study. PLoS One. 2022 Nov 16;17(11):e0277322. doi: 10.1371/journal.pone.0277322. PMID: 36383528; PMCID: PMC9668188.

Long X, Chen L, Jiang C, Zhang L; Alzheimer’s Disease Neuroimaging Initiative. Prediction and classification of Alzheimer disease based on quantification of MRI deformation. PLoS One. 2017 Mar 6;12(3):e0173372. doi: 10.1371/journal.pone.0173372. PMID: 28264071; PMCID: PMC5338815.

Bloch, L., Friedrich, C.M. & for the Alzheimer’s Disease Neuroimaging Initiative. Machine Learning Workflow to Explain Black-Box Models for Early Alzheimer’s Disease Classification Evaluated for Multiple Datasets. SN COMPUT. SCI. 3, 509 (2022). https://doi.org/10.1007/s42979-022-01371-y

Shapley LS. A value for n-person games. In: Kuhn HW, Tucker AW (eds) Contributions to the Theory of Games (AM-28) 1953;2:307–18. Princeton University Press, Princeton, New Jersey, US . https:// doi. org/ 10. 1515/ 97814 00881 970- 018.

Petersen RC, Aisen PS, Beckett LA, Donohue MC, Gamst AC, Harvey DJ, Jack CR, Jagust WJ, Shaw LM, Toga AW, Trojanowski JQ, Weiner MW. Alzheimer’s Disease Neuroimaging Initiative (ADNI). Neurology. 2010;74(3):201–9. https:// doi. org/ 10.1212/ WNL. 0b013 e3181 cb3e25.

Ancelin ML, Carrière I, Artero S, Maller J, Meslin C, Ritchie K, Ryan J, Chaudieu I. Lifetime major depression and grey-matter volume. J Psychiatry Neurosci. 2019 Jan 1;44(1):45-53. doi: 10.1503/jpn.180026. PMID: 30565905; PMCID: PMC6306287.

Chung JK, Plitman E, Nakajima S, Chow TW, Chakravarty MM, Caravaggio F, Gerretsen P, Brown EE, Iwata Y, Mulsant BH, Graff-Guerrero A. Lifetime History of Depression Predicts Increased Amyloid-β Accumulation in Patients with Mild Cognitive Impairment. J Alzheimers Dis. 2016;49(4):1189-90. doi: 10.3233/JAD-159007. Erratum for: J Alzheimers Dis. 2015;45(3):907-19. doi: 10.3233/JAD-142931. PMID: 26756327.

Edmonds EC, McDonald CR, Marshall A, Thomas KR, Eppig J, Weigand AJ, Delano-Wood L, Galasko DR, Salmon DP, Bondi MW; Alzheimer's Disease Neuroimaging Initiative. Early versus late MCI: Improved MCI staging using a neuropsychological approach. Alzheimers Dement. 2019 May;15(5):699-708. doi: 10.1016/j.jalz.2018.12.009.

Kikuchi M, Kobayashi K, Itoh S, Kasuga K, Miyashita A, Ikeuchi T, Yumoto E, Kosaka Y, Fushimi Y, Takeda T, Manabe S, Hattori S; Alzheimer's Disease Neuroimaging Initiative; Nakaya A, Kamijo K, Matsumura Y. Identification of mild cognitive impairment subtypes predicting conversion to Alzheimer's disease using multimodal data. Comput Struct Biotechnol J. 2022 Aug 22;20:5296-5308. doi: 10.1016/j.csbj.2022.08.007

Korolev IO, Symonds LL, Bozoki AC; Alzheimer's Disease Neuroimaging Initiative. Predicting Progression from Mild Cognitive Impairment to Alzheimer's Dementia Using Clinical, MRI, and Plasma Biomarkers via Probabilistic Pattern Classification. PLoS One. 2016 Feb 22;11(2):e0138866. doi: 10.1371/journal.pone.0138866.

Jack CR Jr, Bennett DA, Blennow K, Carrillo MC, Feldman HH, Frisoni GB, Hampel H, Jagust WJ, Johnson KA, Knopman DS, Petersen RC, Scheltens P, Sperling RA, Dubois B.

A/T/N: An unbiased descriptive classification scheme for Alzheimer disease biomarkers. Neurology. 2016 Aug 2;87(5):539-47. doi: 10.1212/WNL.0000000000002923.

Olsson A, Vanderstichele H, Andreasen N, De Meyer G, Wallin A, Holmberg B, et al. Simultaneous measurement of beta-amyloid(1-42), total tau, and phosphorylated tau (Thr181) in cerebrospinal fluid by the xMAP technology. Clinical Chemistry. 2005;51:336–345. pmid:15563479

Jagust WJ, Landau SM, Koeppe RA, Reiman EM, Chen K, Mathis CA, et al. The Alzheimer’s Disease Neuroimaging Initiative 2 PET Core: 2015. Alzheimer’s & Dementia. 2015;11:757–771.

Jagust WJ, Bandy D, Chen K, Foster NL, Landau SM, Mathis CA, et al. The Alzheimer’s Disease Neuroimaging Initiative positron emission tomography core. Alzheimer’s & Dementia. 2010;6:221–229.

Beach TG, Monsell SE, Phillips LE, Kukull W. Accuracy of the clinical diagnosis of Alzheimer disease at National Institute on Aging Alzheimer Disease Centers, 2005-2010. J Neuropathol Exp Neurol. 2012 Apr;71(4):266-73. doi: 10.1097/NEN.0b013e31824b211b.

Ohno M. Roles of eIF2α kinases in the pathogenesis of Alzheimer's disease. Front Mol Neurosci. 2014 Apr 16;7:22.

Vidaki M, Drees F, Saxena T, Lanslots E, Taliaferro MJ, Tatarakis A, Burge CB, Wang ET, Gertler FB. A Requirement for Mena, an Actin Regulator, in Local mRNA Translation in Developing Neurons. Neuron. 2017 Aug 2;95(3):608-622.e5.

Duclot F, Kabbaj M. The Role of Early Growth Response 1 (EGR1) in Brain Plasticity and Neuropsychiatric Disorders. Front Behav Neurosci. 2017 Mar 6;11:35.

# Figures and Table Captions:

Figure 2a (top). Differences in left hippocampal volume by cognitive status**.**
(Right panel) Distribution of left hippocampal volumes by cognitive status, shown as histograms with kernel density estimation. Participants with normal cognition (CN, green) show a rightward shift toward higher hippocampal volumes compared to those with mild cognitive impairment (MCI, red).
(Left panel) Mean left hippocampal volume with standard deviation error bars stratified by cognitive status. The red asterisk (*) indicates a statistically significant difference between CN and MCI ($p <= 0.01$; CN: $n = 2853$, MCI: $n = 3231$).

Figure 2a (bottom). Differences in CSF APOE4 level by cognitive status**.**
(Right panel) Distribution of **CSF APOE4 levels** by cognitive status, shown as histograms with kernel density estimation. Participants with normal cognition (CN, green) show a rightward shift toward higher **CSF APOE4 level** compared to those with mild cognitive impairment (MCI, red).
(Left panel) Mean **CSF APOE4 level** with standard deviation error bars stratified by cognitive status. The red asterisk (*) indicates a statistically significant difference between CN and MCI ($p <= 0.01$; CN: $n = ?$, MCI: $n = ?$).

Figure 2b. Percentage reduction in regional brain volumes in MCI compared to CN.
The bar plot shows percentage differences in brain volumes between individuals with mild cognitive impairment (MCI) and cognitively normal (CN) participants, across multiple brain regions. The largest reductions were observed in the right entorhinal cortex (−13.2%), right hippocampus (−11.7%), left hippocampus (−10.4%), and left entorhinal cortex (−7.4%). Other temporal and limbic regions showed moderate reductions, while some regions (e.g., left supramarginal, right caudate, and right lingual cortex) exhibited minimal or no reduction. Categories are color-coded to distinguish the most affected, moderately affected (typical vs. specialized), least affected (specialized), and outlier regions.

**Table 3**: Mean_Prob_CN_CN: Mean probability of CN for CN samples, Mean_Prob_MCI_MCI: Mean probability of MCI for MCI samples, TNR: True Negative rate, Proportion of actual negatives that are correctly classified as negative (TN / (TN+FP)), FPR: False Positive rate, Proportion of actual negatives incorrectly classified as positive (1- TNR), TPR: True Positive rate, Proportion of actual positives correctly classified as positive (TP / (TP+FN)) and FNR: False Negative rate, proportion of actual positives incorrectly classified as negative (1- TPR).

Figure 2c. Probability distributions of model classification for CN and MCI samples**.**
(Left panel) Histogram of predicted probabilities for cognitively normal (CN) participants being correctly classified as CN. The distribution is skewed toward higher probability values, indicating strong model confidence in CN classification.
(Right panel) Histogram of predicted probabilities for mild cognitive impairment (MCI) participants being correctly classified as MCI. The distribution shows a sharp peak near probability = 1.0, reflecting very high model certainty in identifying MCI cases.
Overall, the model demonstrates stronger decisiveness for MCI classification compared to CN, as indicated by the more concentrated rightward shift in the MCI probability distribution.

<u>Figure 2d (Top). Top 10 SHAP feature importance for CN and MCI predictions</u>**.**
(Left panel) Mean SHAP values for cognitively normal (CN) participants, expressed in terms of predicted probability of MCI. Negative SHAP values indicate protective contributions, with larger hippocampal volumes (left and right) exerting the strongest effect in reducing MCI probability and thereby supporting CN classification. Additional contributors included gender, entorhinal and ventricular measures, APOE4 status, education, and FDG uptake.
(Right panel) Mean SHAP values for mild cognitive impairment (MCI) participants, expressed in terms of predicted probability of MCI. Positive SHAP values reflect risk-related contributions, with left hippocampal volume emerging as the most influential feature, followed by right hippocampal volume, right entorhinal cortex, ventricular measures, education, and APOE4 status.
Taken together, the results demonstrate a symmetrical pattern: hippocampal volumes are the most influential features in both CN and MCI classifications, but act in opposite directions—protective (negative SHAP) for CN and risk-enhancing (positive SHAP) for MCI.

<u>Figure 2d (Bottom) SHAP waterfall plot of feature contributions: CN prediction</u> **(**Left panel**).** The plot illustrates the most influential features contributing to the model’s classification of cognitively normal (CN) participants, expressed in terms of predicted probability of mild cognitive impairment (MCI). Larger hippocampal volumes (left and right) were the strongest protective contributors, reducing the predicted probability of MCI and thereby supporting CN classification. Additional contributors included demographic features (e.g., gender, education), entorhinal and inferior temporal regions, and FDG uptake. The cumulative influence of less impactful variables is represented by “45 other features.” The overall leftward shift of SHAP values indicates the overall cumulative likelihood of MCI classification.
**MCI predictions (Right** panel**).** The plot ranks the most influential features driving the model’s predictive performance. Left hippocampal volume contributed the strongest positive effect, followed by right hippocampal volume and right entorhinal cortex. Additional contributors included demographic and clinical features (e.g., gender, education, APOE4 status) as well as ventricular and temporal lobe measures. The combined effect of less influential predictors is represented by the category “45 other features”. The overall rightward shift of the SHAP values indicates an overall cumulative effect of the predictors for MCI classification.

<u>Figure 3a. Probability of MCI in samples stratified by APOE4 status and depression</u>**.** The bar plot shows average predicted probabilities of MCI for MCI participants, stratified by presence of the APOE4 allele and depression status. The highest predicted probabilities were observed in APOE4 carriers with depression, followed by APOE4 carriers without depression. Non-carriers with depression showed intermediate probabilities, while non-carriers without depression had the lowest predicted probabilities. These findings suggest additive effects of APOE4 and depression on model-predicted likelihood of MCI.

<u>Figure 3b. Top SHAP feature importance for MCI prediction stratified by APOE4 and depression status</u>**.** (Top left) For APOE4 non-carriers without depression (APOE4_0_nodep_MCI), left hippocampal volume was the strongest contributor, followed by gender, right hippocampal volume, and entorhinal and ventricular measures.
(Top right) For APOE4 non-carriers with depression (APOE4_0_dep_MCI), psychiatric condition was the dominant feature, with additional contributions from hippocampal, ventricular, and temporal regions.

(Bottom left) For APOE4 carriers without depression (APOE4_1_nodep_MCI), APOE4 status and left hippocampal volume were the most influential, alongside gender, right hippocampal volume, and entorhinal measures.
(Bottom right) For APOE4 carriers with depression (APOE4_1_dep_MCI), psychiatric condition and APOE4 status exerted the strongest influence, followed by hippocampal volumes, entorhinal cortex, tau and amyloid biomarkers, and age.

Figure 3c. SHAP summary plots showing feature contributions to MCI prediction stratified by APOE4 and depression status**.** (Top left) For APOE4 non-carriers without depression (APOE4_0_nodep_MCI), the strongest contributors included left hippocampal volume, APOE4 status, and psychiatric condition, with cumulative effects of less influential features grouped under “46 other features.”
(Top right) For APOE4 carriers without depression (APOE4_1_nodep_MCI), key contributors were APOE4 status, hippocampal volumes, gender, and psychiatric condition, reflecting genetic and structural influences.
(Bottom left) For APOE4 non-carriers with depression (APOE4_0_dep_MCI), psychiatric condition was the dominant contributor, followed by left hippocampal volume, ventricular and entorhinal measures, with overall SHAP values indicating a stronger effect of depression on MCI probability.
(Bottom right) For APOE4 carriers with depression (APOE4_1_dep_MCI), psychiatric condition and APOE4 status exerted the strongest influences, alongside hippocampal volume, education, and whole brain volume, with a pronounced rightward shift reflecting the highest cumulative probability of MCI classification across subgroups.
Taken together with Figure 2b, which highlights **relative mean importance within each subgroup**, Figure 2c shows their the **directional contributions of these features to model output**. These complementary views underscore how the presence or absence of genetic (APOE4) and clinical (depression, psychiatric condition) risk factors reshapes the feature landscape underlying MCI prediction.

Figure 3d. Distribution of hippocampal volume across APOE4, depression, and cognitive diagnosis**.**
Histograms with kernel density estimation illustrate hippocampal volume distributions stratified by APOE4 status, depression, and diagnosis. (Left panel) Comparison of APOE4 non-carriers without depression: CN samples (green) vs. APOE4 carriers without depression, MCI samples (blue). CN samples show a rightward shift toward larger hippocampal volumes, whereas MCI participants exhibit smaller volumes despite the shared absence of depression. (Middle panel) Comparison of APOE4 carriers without depression: CN samples (green) vs. APOE4 carriers with depression, MCI samples (red). MCI participants demonstrate a stronger leftward shift, reflecting greater hippocampal volume reduction relative to CN, and a clearer reduction compared to MCI in the left panel. (Right panel) Comparison of APOE4 carriers without depression: CN participants (green) vs. MCI participants with (red) and without depression (blue). While both MCI groups carry APOE4, those with depression show a more pronounced leftward shift, suggesting additive effects of genetic and psychiatric risk factors on hippocampal atrophy.

Figure 3e. Mean hippocampal volume stratified by APOE4, depression, and diagnosis**.** (Left panel) Bar plots with **standard deviation of the mean (SEM) error bars** show mean

hippocampal volumes for APOE4 non-carriers without depression (0_0_nodepress_CN), APOE4 carriers without depression and diagnosed with MCI (1_0_nodepress_MCI), and APOE4 carriers with depression and MCI (1_0_depress_MCI). Volumes were highest in the CN group, lower in APOE4 carriers with MCI but no depression, and lowest in APOE4 carriers with MCI and depression. The asterisk (*) above the second bar indicates a significant reduction compared with the CN group. (Right Panel) Bar plots with **standard error of the mean (SEM) error bars** show mean hippocampal volumes for APOE4 non-carriers without depression (0_0_nodepress_CN), APOE4 carriers without depression and diagnosed with MCI (1_0_nodepress_MCI), and APOE4 carriers with depression and MCI (1_0_depress_MCI). Volumes were highest in the CN group, lower in APOE4 carriers with MCI but no depression, and lowest in APOE4 carriers with MCI and depression. The asterisk (*) above the second bar indicates a significant reduction compared with the CN group, while the circle (○) above the third bar indicates a further significant reduction compared with the second group.

**Table 4a**. Subgroup counts. Sample_ndist: Proportion of specific subgroup with respect to total samples, TR: True rate, Proportion of correction prediction (both True positive and True Negative) with respect to total samples in that subgroup.

**Table 4b**. Subgroup counts_cumsum. Cumulative sum for values in Table 2a.

Figure 4a. Mean accuracy levels of subgroups ordered from highest to lowest performance**.**
Bar plots show mean classification accuracy across subgroups defined by diagnosis, APOE4 status, and hippocampal quartiles, arranged in descending order. The highest accuracies were observed in *MCI_APOE4_1_Hipp_Q1Q2* and *CN_APOE4_0_Hipp_Q3Q4* (≥85%), reflecting alignment between diagnosis and expected risk profiles. The lowest accuracies (<60%) occurred in *MCI_APOE4_0_Hipp_Q3Q4* and *CN_APOE4_1_Hipp_Q1Q2*, where diagnosis was at odds with risk factors. Subgroups with intermediate performance, such as *CN_APOE4_1_Hipp_Q3Q4* and *MCI_APOE4_0_Hipp_Q1Q2*, represented mixed risk profiles (e.g., protective hippocampal volume combined with genetic risk, or small hippocampi in the absence of APOE4), resulting in moderate accuracy levels.

Figure 4b. Cumulative distribution of sample size and accuracy across subgroups defined by diagnosis, APOE4 status, and hippocampal quartiles**.**
The plot shows cumulative accuracy (x-axis) versus cumulative sample distribution (y-axis) as subgroups are added sequentially in the order of high to low accuracy. 85 percent of samples accounted for an accuracy level of 81 percent. The highest accuracies were observed in *MCI_APOE4_1_Hipp_Q1Q2* (92 %) and *CN_APOE4_0_Hipp_Q3Q4* (88%), which together covered around 40 percent of the sample with 89.64 % accuracy level. By contrast, the lowest accuracies were seen in *MCI_APOE4_0_Hipp_Q3Q4* (43 %) and *CN_APOE4_1_Hipp_Q1Q2* (38 %), both of which accounted for only relatively small sample sizes. These lower accuracies reflect cases where the diagnosis was at odds with expected risk profiles (e.g., MCI in the absence of APOE4 and with large hippocampi, or CN despite having APOE4 allele and small hippocampi).

Figure 5a. SHAP feature importance profiles for subgroups with intermediate classification accuracy, stratified by APOE4 status, hippocampal volume quartiles, and diagnosis
Top left: **APOE4 non-carriers with low hippocampal volumes (Q1–Q2) in the CN group.**

Top right: **APOE4 non-carriers with low hippocampal volumes (Q1–Q2) in the MCI group.**
Bottom left: **APOE4 carriers with higher hippocampal volumes (Q3–Q4) in the CN group.**
Bottom right: **APOE4 carriers with higher hippocampal volumes (Q3–Q4) in the MCI group.**

Note, the **top left subgroup** shows individuals classified as cognitively normal despite smaller hippocampal volumes, while the **bottom right subgroup** shows individuals with MCI despite relatively preserved hippocampal volumes. In both cases, top predictive features are atypical (e.g., gender, age, whole brain volume, ABETA, FDG), suggesting that these subgroups require **novel or unique biomarker patterns** beyond traditional hippocampal-driven features to explain their diagnostic alignment.

Figure 5b. SHAP waterfall plots for subgroups stratified by APOE4 status, hippocampal volume quartiles, and diagnosis**.**
Top left: **APOE4 non-carriers with low hippocampal volumes (Q1–Q2) in the CN group.**
Bottom left: **APOE4 non-carriers with low hippocampal volumes (Q1–Q2) in the MCI group.**
Top right: **APOE4 carriers with higher hippocampal volumes (Q3–Q4) in the CN group.**
Bottom right: **APOE4 carriers with higher hippocampal volumes (Q3–Q4) in the MCI group.**

The plots illustrate how **different combinations of risk factors** influence classification. In the **top left subgroup**, CN status is maintained despite smaller hippocampal volumes, with demographic factors (gender, age, education) and whole brain measures offsetting hippocampal risk. In the **bottom left subgroup**, low hippocampal volumes strongly shift predictions toward MCI, showing alignment between structural atrophy and diagnosis. In contrast, the **top right subgroup** demonstrates CN status despite APOE4 carriage, with ventricular and entorhinal measures exerting protective contributions. Finally, the **bottom right subgroup** combines APOE4 carriage with preserved hippocampal volume, yet still shifts strongly toward MCI due to additive effects of APOE4, age, and whole brain measures.

Together, these subgroup-specific patterns highlight that MCI risk is shaped not by a single biomarker, but by the **interaction of genetic, structural, and demographic factors**.

Figure 5c. SHAP-based subgroup-specific importance of whole brain volume**.**
Bar plot shows mean SHAP values for whole brain volume across subgroups stratified by APOE4 status, hippocampal volume quartiles, and diagnosis. Whole brain volume emerges as a key predictor in **“odd” subgroups** where diagnosis and hippocampal volume do not align as expected (e.g., CN with low hippocampal volume, MCI with higher hippocampal volume). In contrast, typical subgroups (where diagnosis aligns with hippocampal atrophy) show minimal contribution of whole brain volume. These results complement the earlier **waterfall plots**, where whole brain volume was among the atypical top features in such subgroups, reinforcing its role as an additional biomarker required for accurate classification in non-typical cases.

Figure 13: Importance of Biological data over cognitive assessments for Dementia. Figure 13A: Model probability predictions alignment with true MCI prevalence for different Ravlt_immediate score ranges. Green trace corresponds to true MCI prevalence and blue trace corresponds to average values of Model probability predictions for MCI. Figure 13B: Shap

Waterfall plots for models trained with biological data alone and samples that are within high intermediate (42 to 50) and low intermediate RAVLT_immediate_scores (25 to 32). Figure 13C: Biological and Executive Function score averages with respect to different Ravlt_immediate Score ranges. Left Side: Blue trace corresponds to average values of normalized ADNI_EF scores, Green trace corresponds to average of normalized ABETA values. Right Side: Green trace corresponds to average of Left hippocampus absolute values and Green trace corresponds to average of Left Entorhinal absolute values.

# Methods Figure and Tables

## Table 1a: Input Category and Feature

| | Category | Feature | Count |
| --- | --- | --- | --- |
| 1 | Demography | Age | 6078 |
| 2 | Demography | Gender | 6084 |
| 3 | Demography | Ethnicity | 6084 |
| 4 | Demography | Race | 6084 |
| 5 | Demography | Marital Status | 6084 |
| 6 | Demography | Educational status | 6084 |
| 7 | Clinical | Depression History | 6084 |
| 8 | Genotype | APOE4 | 5973 |
| 9 | Imaging Biomarker | FDG | 2203 |
| 10 | Imaging Biomarker | AV45 | 2035 |
| 11 | CSF Biomarker | ABETA | 1467 |
| 12 | CSF Biomarker | TAU | 1467 |
| 13 | CSF Biomarker | PTAU | 1466 |

## Table 1b: sMRI Input Features

| No. | MRI Brain Regional Volumes | Count |
| --- | --- | --- |
| 1 | RightEntorhinal | 5653 |
| 2 | RightTemporalPole | 5592 |
| 3 | RightParahippocampal | 5653 |
| 4 | RightInferiorTemporal | 5592 |
| 5 | RightMiddleTemporal | 5592 |
| 6 | RightFusiform | 5592 |
| 7 | RightInferiorParietal | 5588 |
| 8 | RightIsthmusCingulate | 5653 |
| 9 | RightBankssts | 5653 |
| 10 | RightPrecuneus | 5653 |
| 11 | RightHippocampus | 5656 |
| 12 | RightAmygdala | 5653 |
| 13 | RightAccumbensArea | 5653 |
| 14 | RightMedialOrbitofrontal | 5635 |
| 15 | RightPallidum | 5652 |
| 16 | RightCaudalMiddleFrontal | 5635 |
| 17 | RightPutamen | 5652 |
| 18 | RightRostralAnteriorCingulate | 5653 |
| 19 | RightParacentral | 5588 |
| 20 | RightPrecentral | 5635 |
| 21 | RightLingual | 5532 |
| 22 | LeftEntorhinal | 5653 |
| 23 | LeftHippocampus | 5656 |
| 24 | LeftFusiform | 5592 |
| 25 | LeftMiddleTemporal | 5592 |
| 26 | LeftParacentral | 5588 |
| 27 | RightInferiorLateralVentricle | 5651 |
| 28 | LeftInferiorLateralVentricle | 5651 |
| 29 | RightLateralVentricle | 5651 |
| 30 | LeftLateralVentricle | 5651 |
| 31 | WholeBrain | 5475 |
| 32 | Icv | 5656 |

**Table 1c: Cognitive Input Features**

| Neuropsychological /Cognitive Assessment | Title | Count |
| --- | --- | --- |
| Memory | ADNI-MEM | 6084 |
| Executive Function | ADNI-EF 1 | 6084 |
| Executive Function | ADNI-EF 2 | 6084 |
| Language | ADNI-LAN | 6084 |
| Visuospatial Function | ADNI-VS | 6084 |
| Immediate Recall | RAVLT Immediate Recall | 6064 |
| Learning | RAVLT Learning | 6064 |
| Forgetting | RAVLT Forgetting | 6064 |

## Table 1d: Gene Expression Data

| Feature Set | Samples | CN | MCI | Total Features Count |
| --- | --- | --- | --- | --- |
| RF_top_250 | 628 | 246 | 382 | 250 |
| Limma_deg_186 | 628 | 246 | 382 | 186 |
| Gene_select_412 | 628 | 246 | 382 | 412 |
| Gene_select_412 + Biodata | 441 | 181 | 260 | 463 |
| Gene_select_412 + Biodata + CogAss | 441 | 181 | 260 | 467 |

## Table 1e: Proteomics Data

| Feature Set | Samples | CN | MCI | Total Features Count |
| --- | --- | --- | --- | --- |
| All_proteomics | 792 | 119 | 673 | 146 |
| DEP_Proteomics | 792 | 119 | 673 | 60 |
| DEP_Proteomics + biodata | 684 | 87 | 597 | 105 |
| DEP_proteomics + biodata + CogAss | 684 | 87 | 597 | 110 |

## Figure 1a: Deep Neural Network Model Architecture:

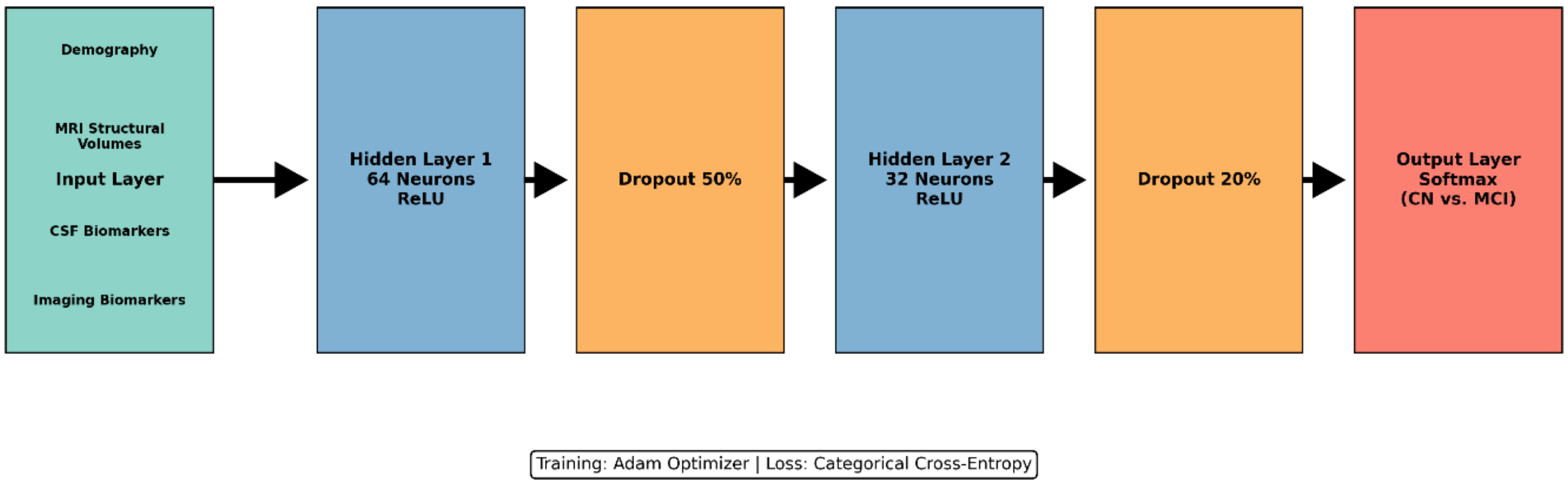

## Figure 1b: General Training Protocol

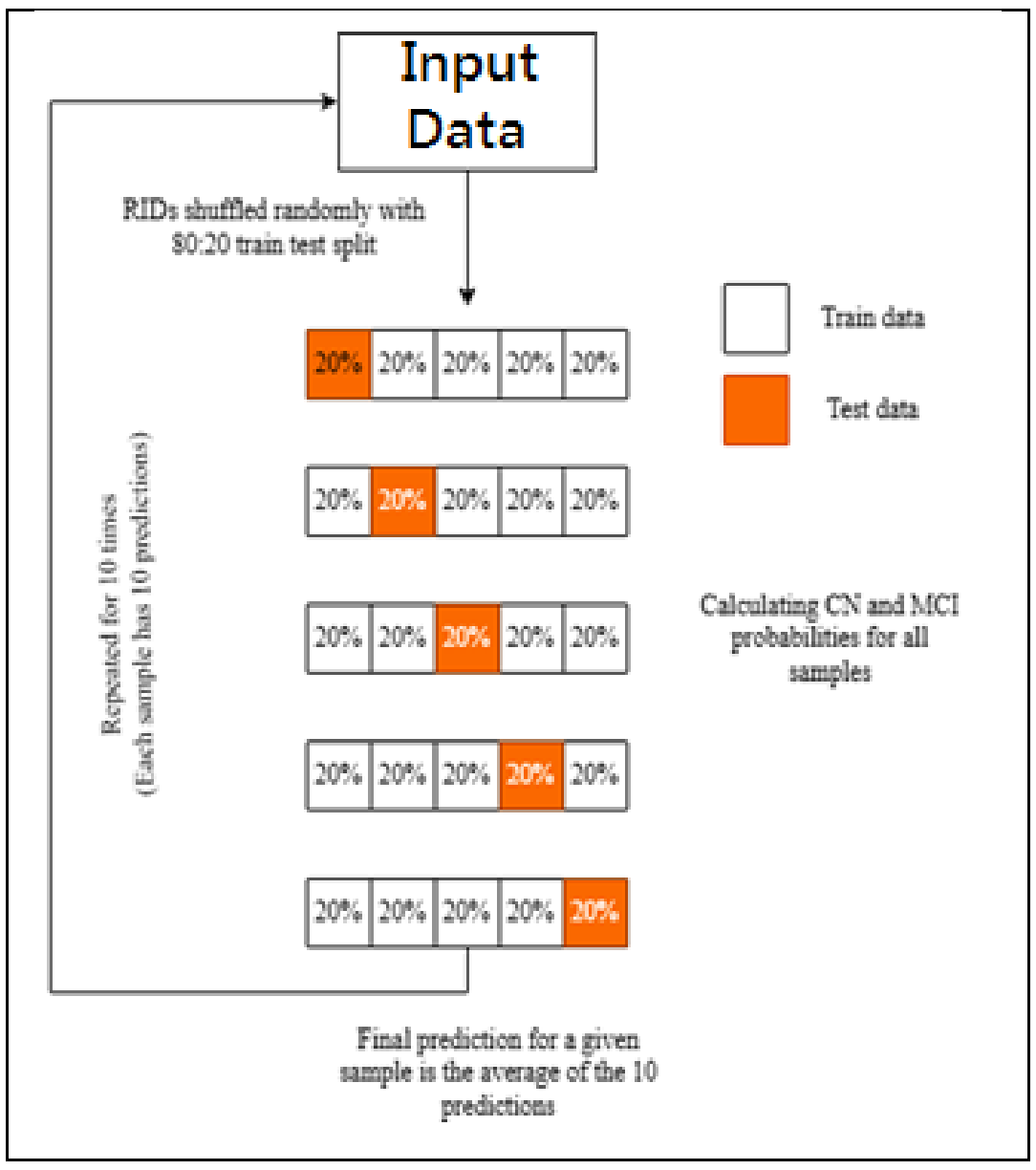

Input Data
RIDs shuffled randomly with 80:20 train test split
20% 20% 20% 20% 20%
20% 20% 20% 20% 20%
20% 20% 20% 20% 20%
20% 20% 20% 20% 20%
20% 20% 20% 20% 20%
Repeated for 10 times (Each sample has 10 predictions)
Train data
Test data
Calculating CN and MCI probabilities for all samples
Final prediction for a given sample is the average of the 10 predictions

# Results Figures

## Figures: Biodata Model predictions for all samples

**Table 2: Classification Accuracy for with (Top) and without (Bottom) misclassified samples**

| Samples with Misclassified Diagnosis | Total_samples | CN | MCI | Total_features | Accuracy |
| --- | --- | --- | --- | --- | --- |
| Clinical_features | 8270 | 3661 | 4609 | 45 | 0.663 |
| Clinical_CogAssess_features | 7630 | 3430 | 4200 | 50 | 0.73 |

| Samples without Misclassified Diagnosis | Total_samples | CN | MCI | Total_features | Accuracy |
| --- | --- | --- | --- | --- | --- |
| Clinical_features_only | 6084 | 2853 | 3231 | 45 | 0.74 |
| Clinical_with_CogAssess_features | 6084 | 2853 | 3231 | 50 | 0.91 |
| CogAssess_features_only | 6084 | 2853 | 3231 | 5 | 0.9 |
| Clinical_CogAssess (ADNI_MEM Excluded, RAVLT Included) | 6084 | 2853 | 3231 | 52 | 0.89 |

Figure 2a

Figure 2a top. Differences in left hippocampal volume by cognitive status

Figure 2a bottom. Differences in CSF APOE4 level by cognitive status

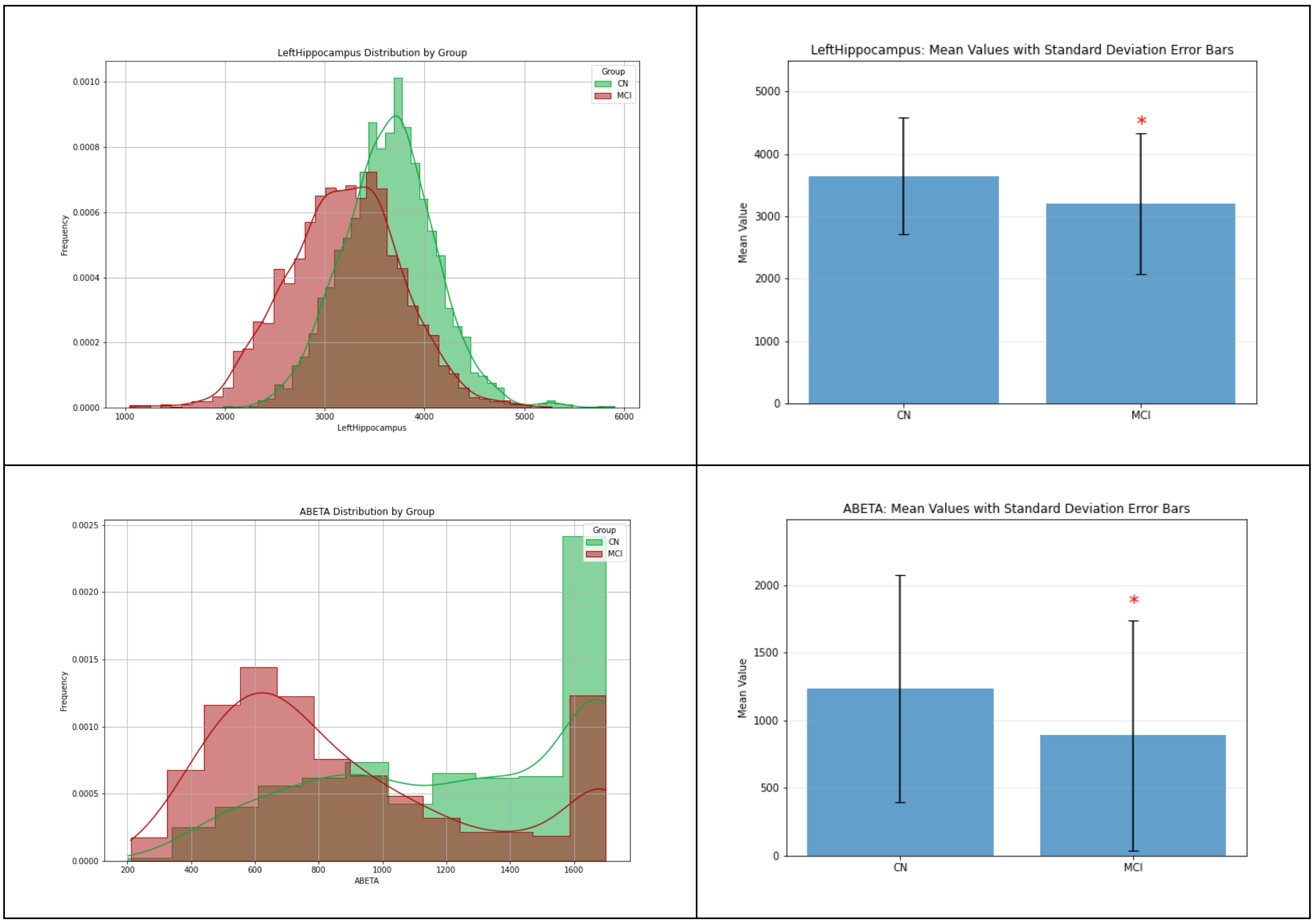

Figure 2b

# Figure 2b. Percentage reduction in regional brain volumes in MCI compared to CN

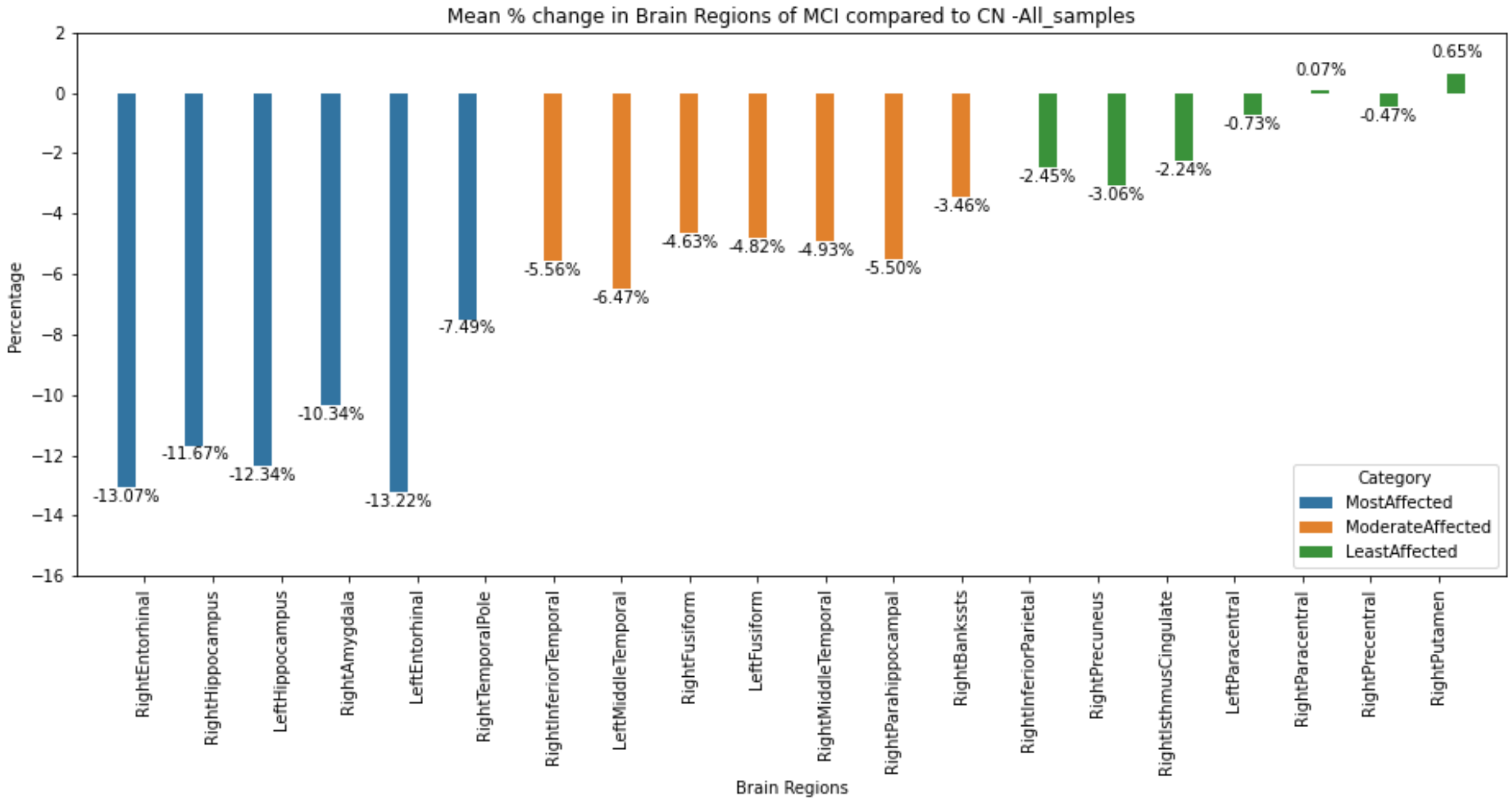

Table 3:

**Table 3: Result Analysis**

| | |
| --- | --- |
| samples | 6084 |
| CN_true_count | 2853 |
| MCI_true_count | 3231 |
| Mean_Prob_CN_CN | 0.636774512 |
| Mean_Prob_MCI_MCI | 0.711077048 |
| TNR | 0.751840168 |
| FPR | 0.248159832 |
| FNR | 0.266171464 |
| TPR | 0.733828536 |
| Overall accuracy score | 0.742274819 |

Figure 2c

# Figure 2c. Probability distributions of model classification for CN and MCI samples

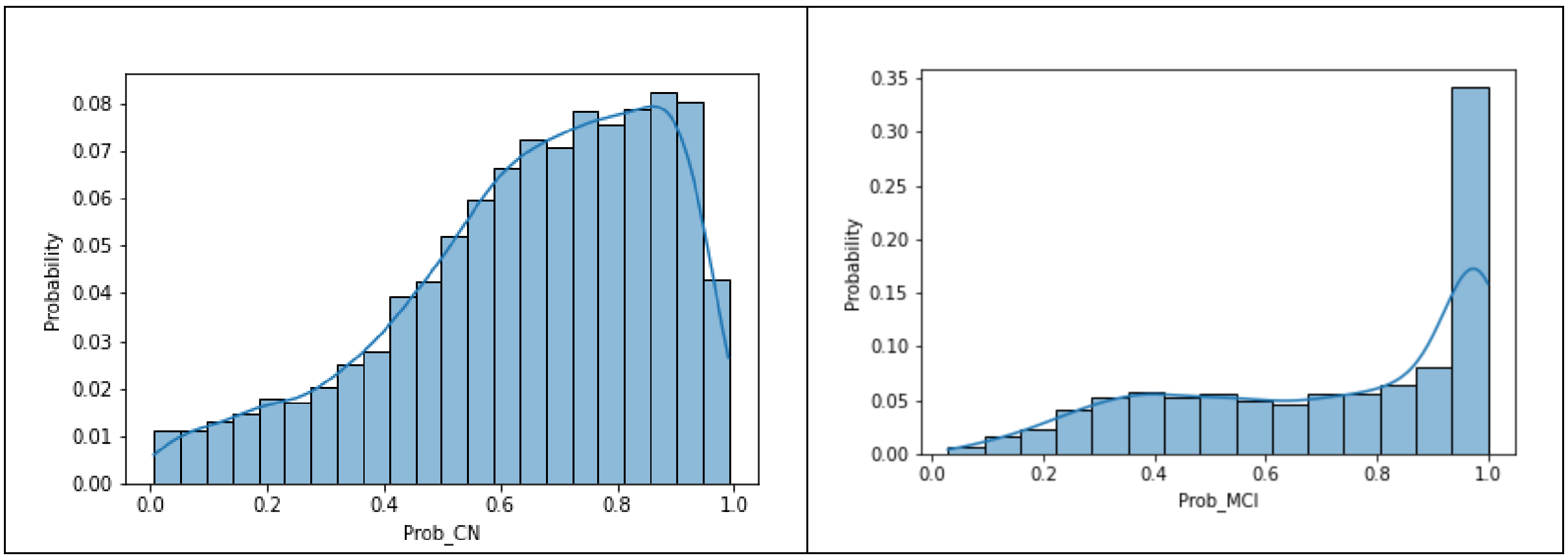

Figure 2d

Figure 2d (Top). Top 10 SHAP feature importance for CN and MCI predictions

Figure 2d (Bottom) SHAP waterfall plot of feature contributions**:**

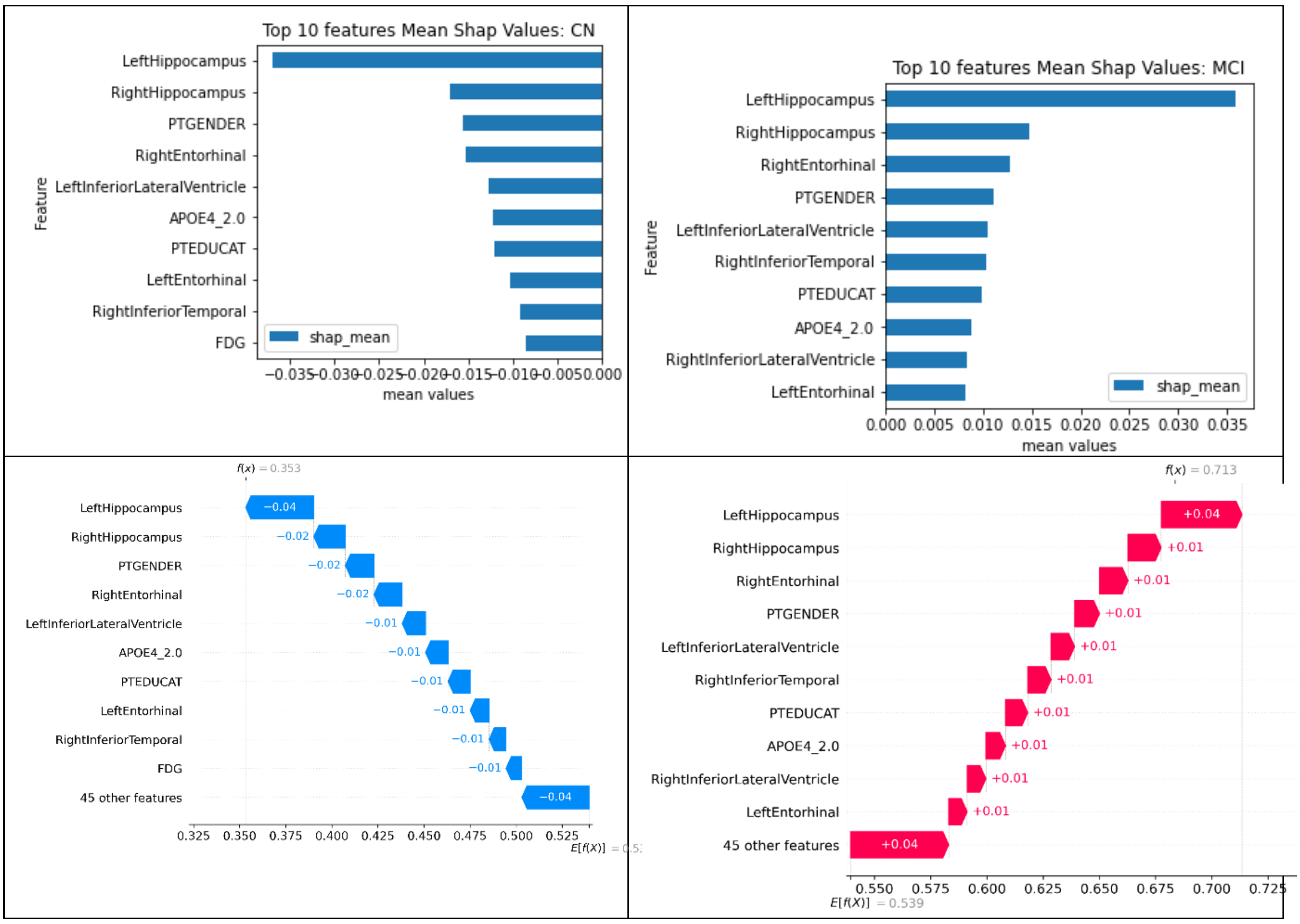

## Figures: Effect of risk factor combination on MCI probability prediction value

Figure 3a

Figure 3a. Probability of MCI classification among MCI participants stratified by APOE4 status and depression

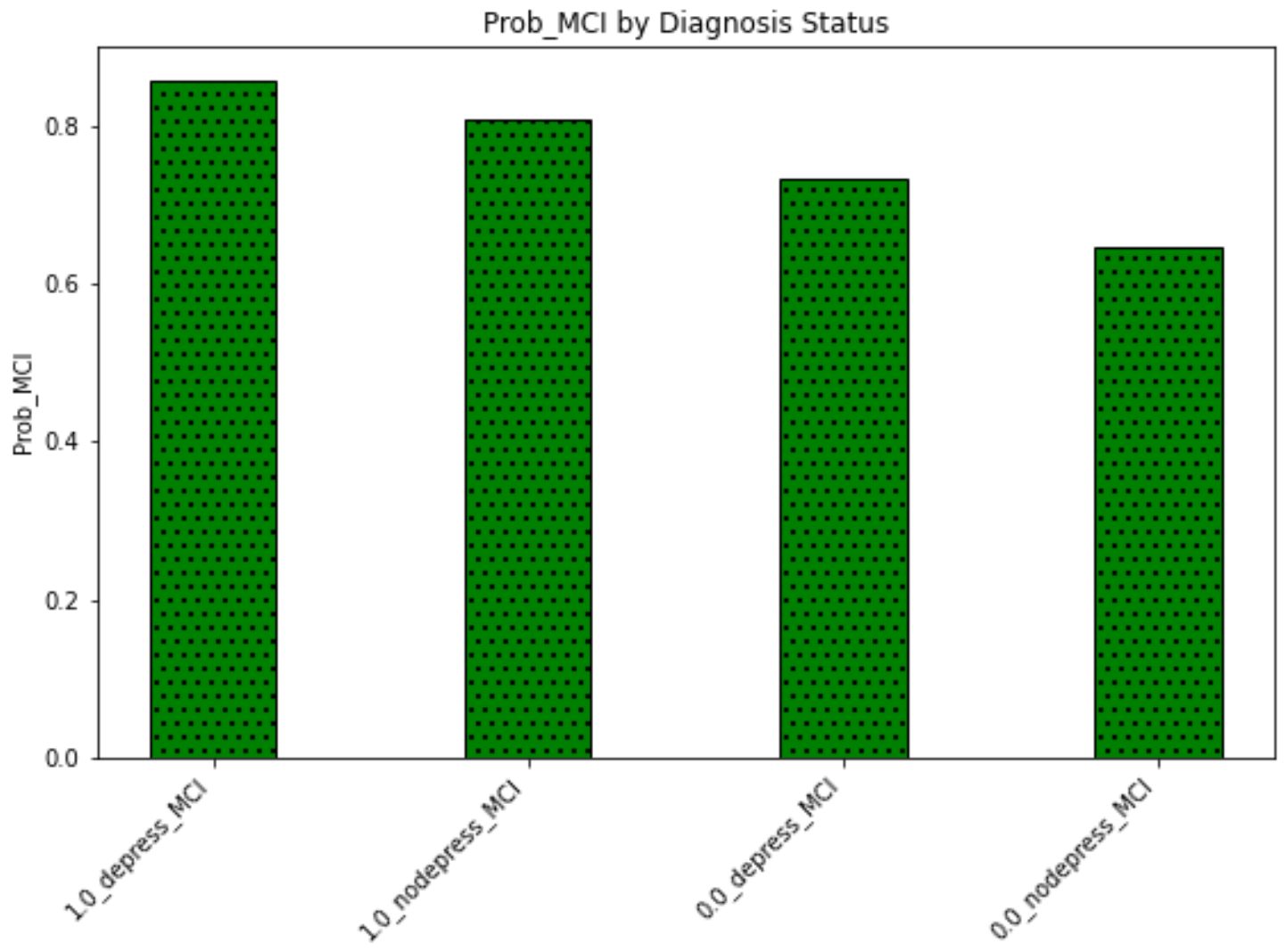

Figure 3b

Figure 3b. Top SHAP feature importance for MCI prediction stratified by APOE4 and depression status

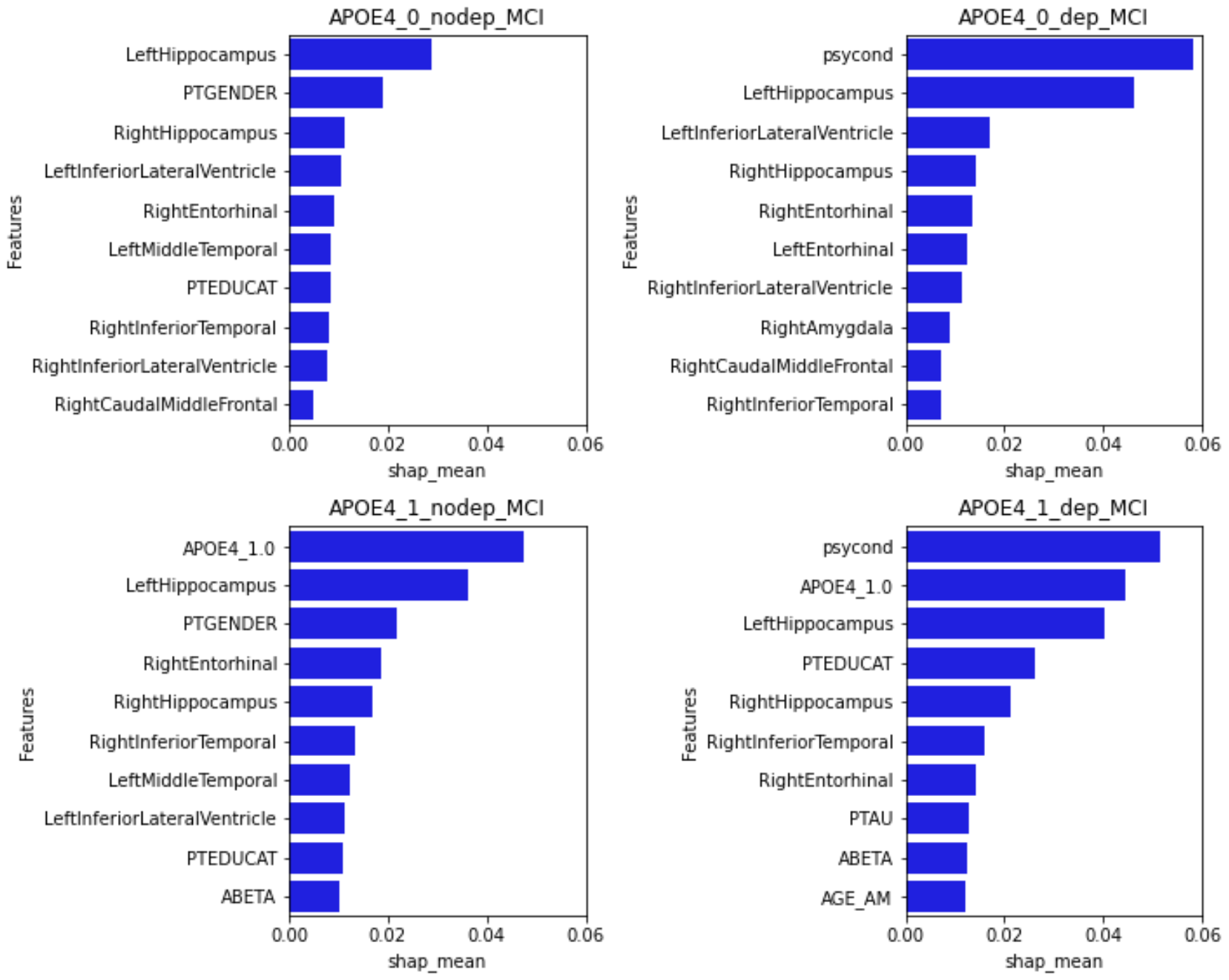

Figure 3c

Figure 3c. SHAP summary plots showing feature contributions to MCI prediction stratified by APOE4 and depression status

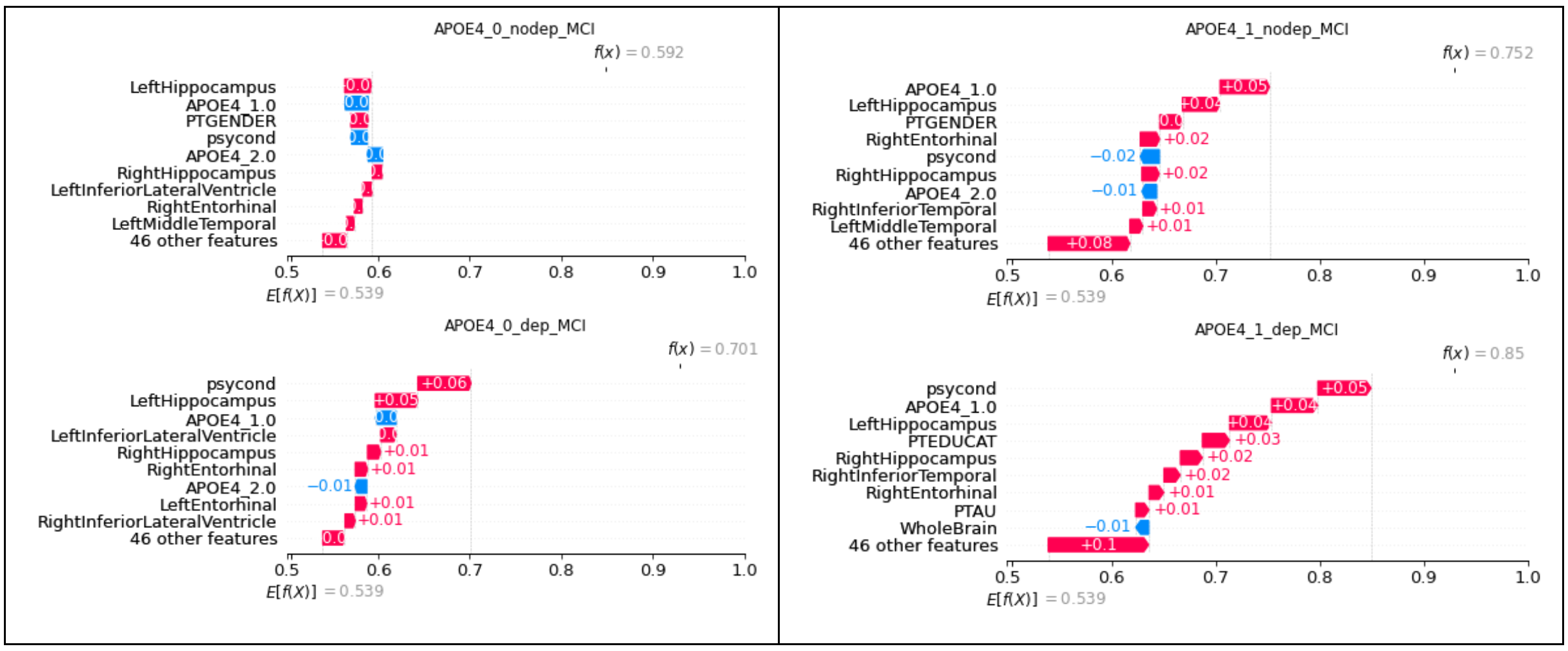

## Figure 3d and 3e

Figure 3d. Distribution of hippocampal volume across APOE4, depression, and cognitive diagnosis

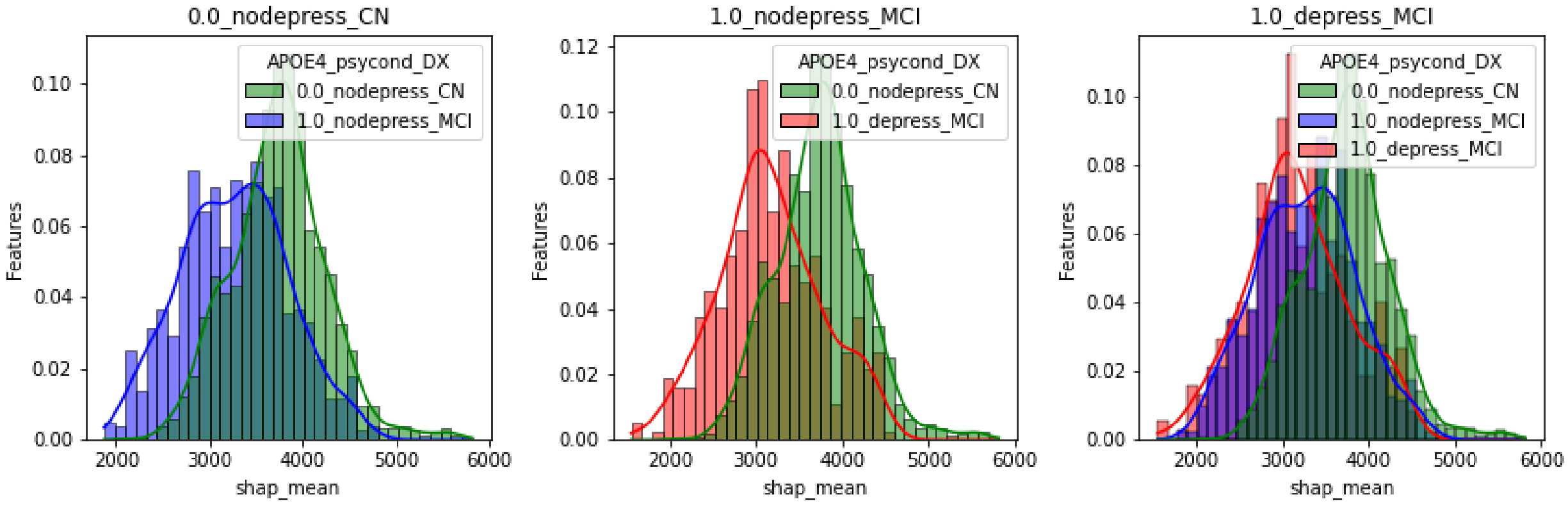

Figure 3e. Mean hippocampal volume stratified by APOE4, depression, and diagnosis

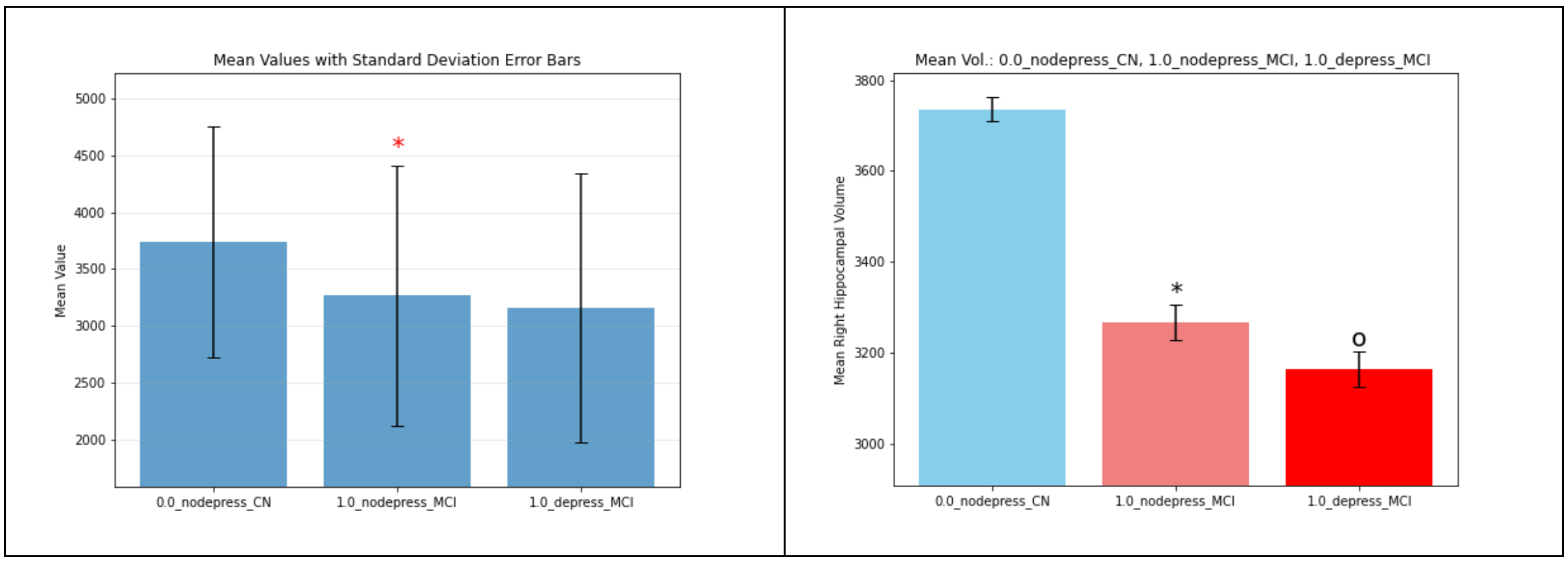

## Figure 3f and 3g

Figure 3f. Percentage reduction in regional brain volumes in APOE4_0_MCI compared to APOE4_0_CN

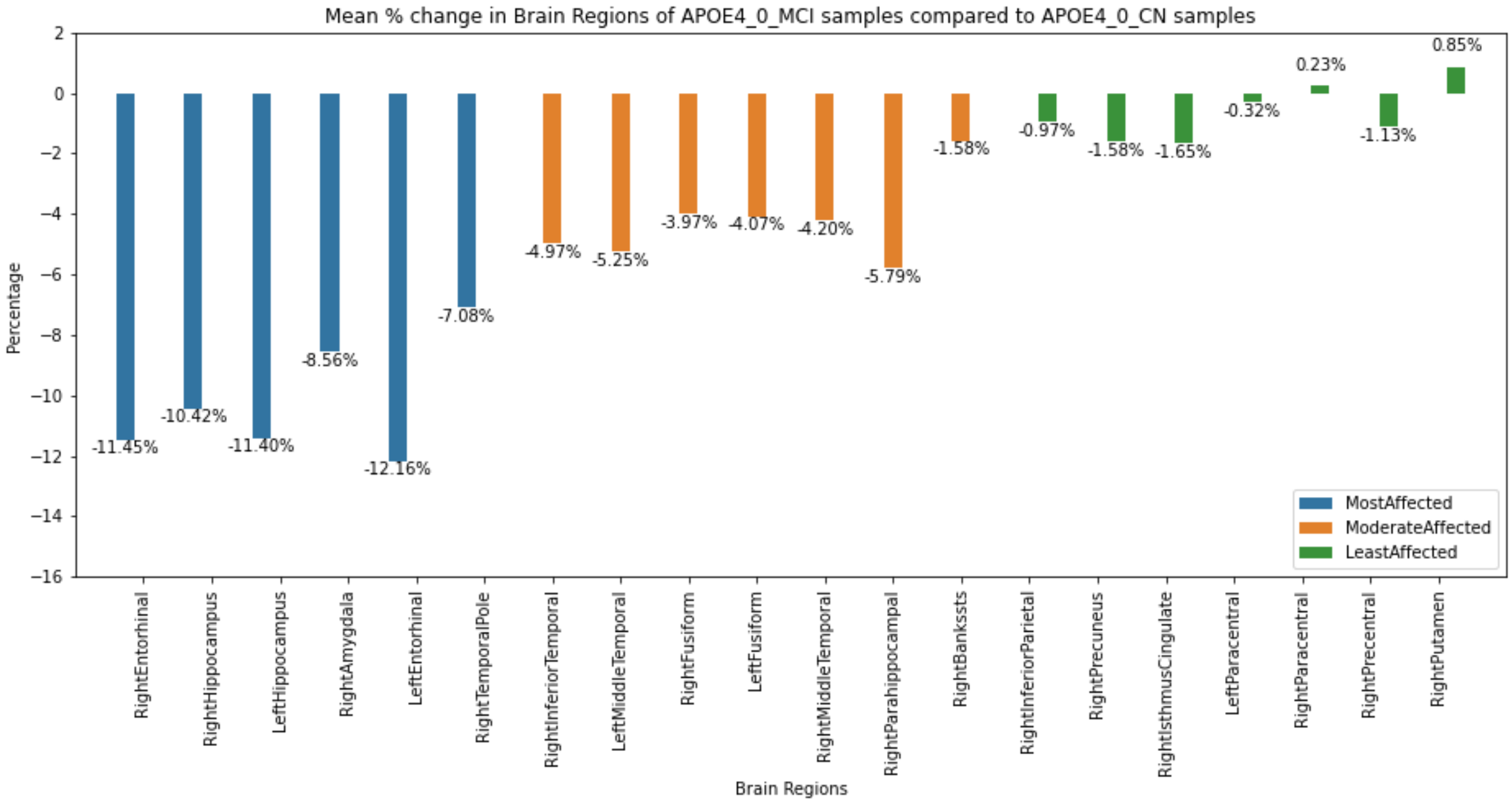

Figure 3g. Percentage reduction in regional brain volumes in APOE4_1_MCI compared to APOE4_0_CN

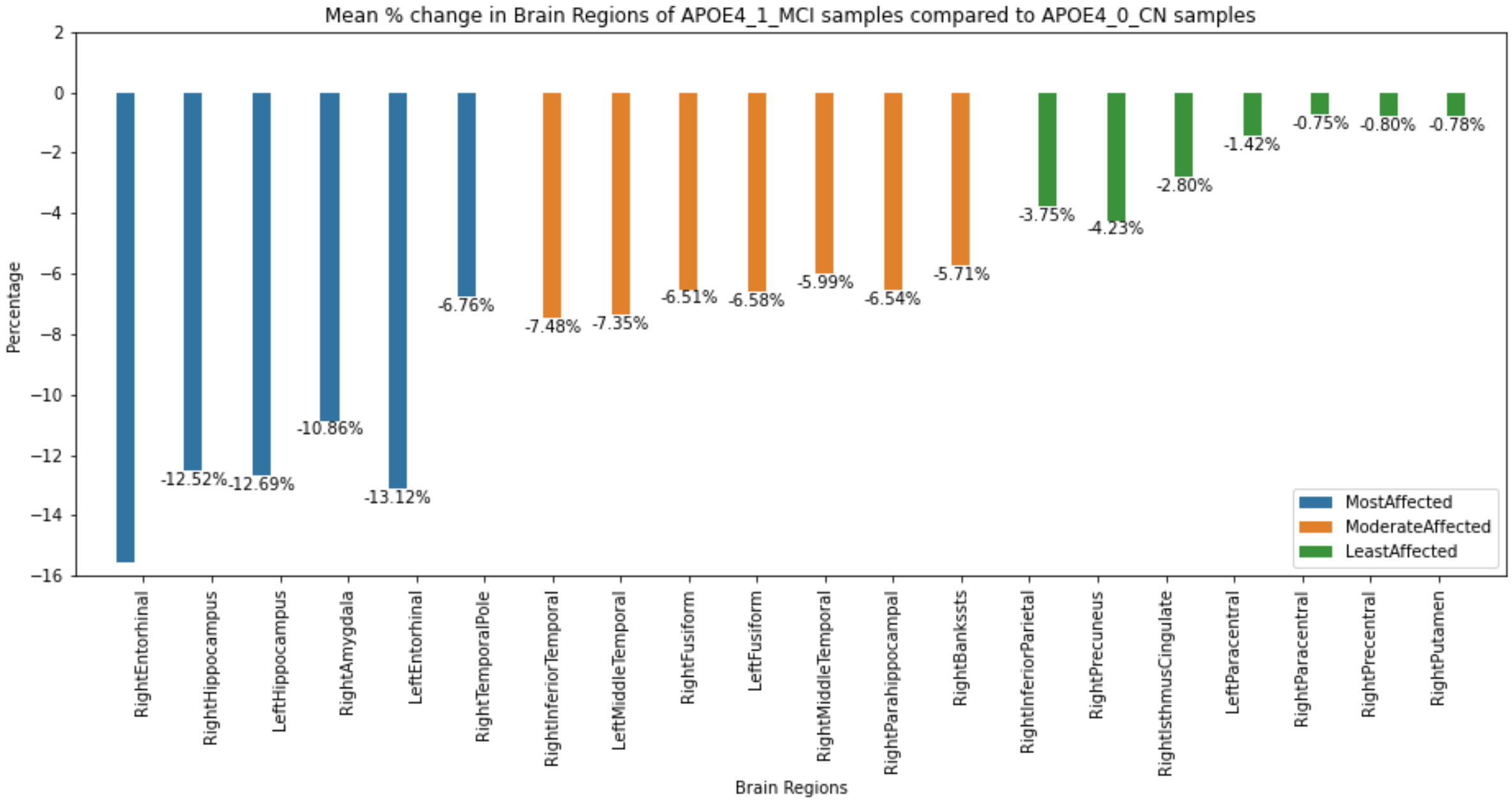

# Figures: Analyzing prediction accuracy by grouping samples based on prominent input feature values.

## Table 4a

**Table 4a: Subgroup Counts and Accuracy**

| index | subgroup | Sample | T (TP + TN) | Sample_ndist | T_ndist |
| --- | --- | --- | --- | --- | --- |
| 0 | MCI_APOE4_1_Hipp_Q1Q2 | 797 | 733 | 15.37 | 0.92 |
| 1 | CN_APOE4_0_Hipp_Q3Q4 | 1230 | 1084 | 23.73 | 0.88 |
| 2 | CN_APOE4_1_Hipp_Q3Q4 | 462 | 371 | 8.91 | 0.8 |
| 3 | MCI_APOE4_0_Hipp_Q1Q2 | 904 | 724 | 17.44 | 0.8 |
| 4 | MCI_APOE4_1_Hipp_Q3Q4 | 369 | 243 | 7.12 | 0.66 |
| 5 | CN_APOE4_0_Hipp_Q1Q2 | 625 | 405 | 12.06 | 0.65 |
| 6 | MCI_APOE4_0_Hipp_Q3Q4 | 573 | 248 | 11.05 | 0.43 |
| 7 | CN_APOE4_1_Hipp_Q1Q2 | 224 | 84 | 4.32 | 0.38 |

## Table 4b

Table 4b: Subgroup Cumulative count and cumulative Accuracy

| index | subgroup | Sample_cumsum | T_cumsum | Sample_ndist_cumsum | Accuracy_cumsum |
| --- | --- | --- | --- | --- | --- |
| 0 | MCI_APOE4_1_Hipp_Q1Q2 | 797 | 733 | 15.37 | 91.97 |
| 1 | CN_APOE4_0_Hipp_Q3Q4 | 2027 | 1817 | 39.1 | 89.64 |
| 2 | CN_APOE4_1_Hipp_Q3Q4 | 2489 | 2188 | 48.01 | 87.91 |
| 3 | MCI_APOE4_0_Hipp_Q1Q2 | 3393 | 2912 | 65.45 | 85.82 |
| 4 | MCI_APOE4_1_Hipp_Q3Q4 | 3762 | 3155 | 72.57 | 83.86 |
| 5 | CN_APOE4_0_Hipp_Q1Q2 | 4387 | 3560 | 84.63 | 81.15 |
| 6 | MCI_APOE4_0_Hipp_Q3Q4 | 4960 | 3808 | 95.68 | 76.77 |
| 7 | CN_APOE4_1_Hipp_Q1Q2 | 5184 | 3892 | 100 | 75.08 |

## Figure 4a

Figure 4a. Mean accuracy levels of subgroups ordered from highest to lowest performance

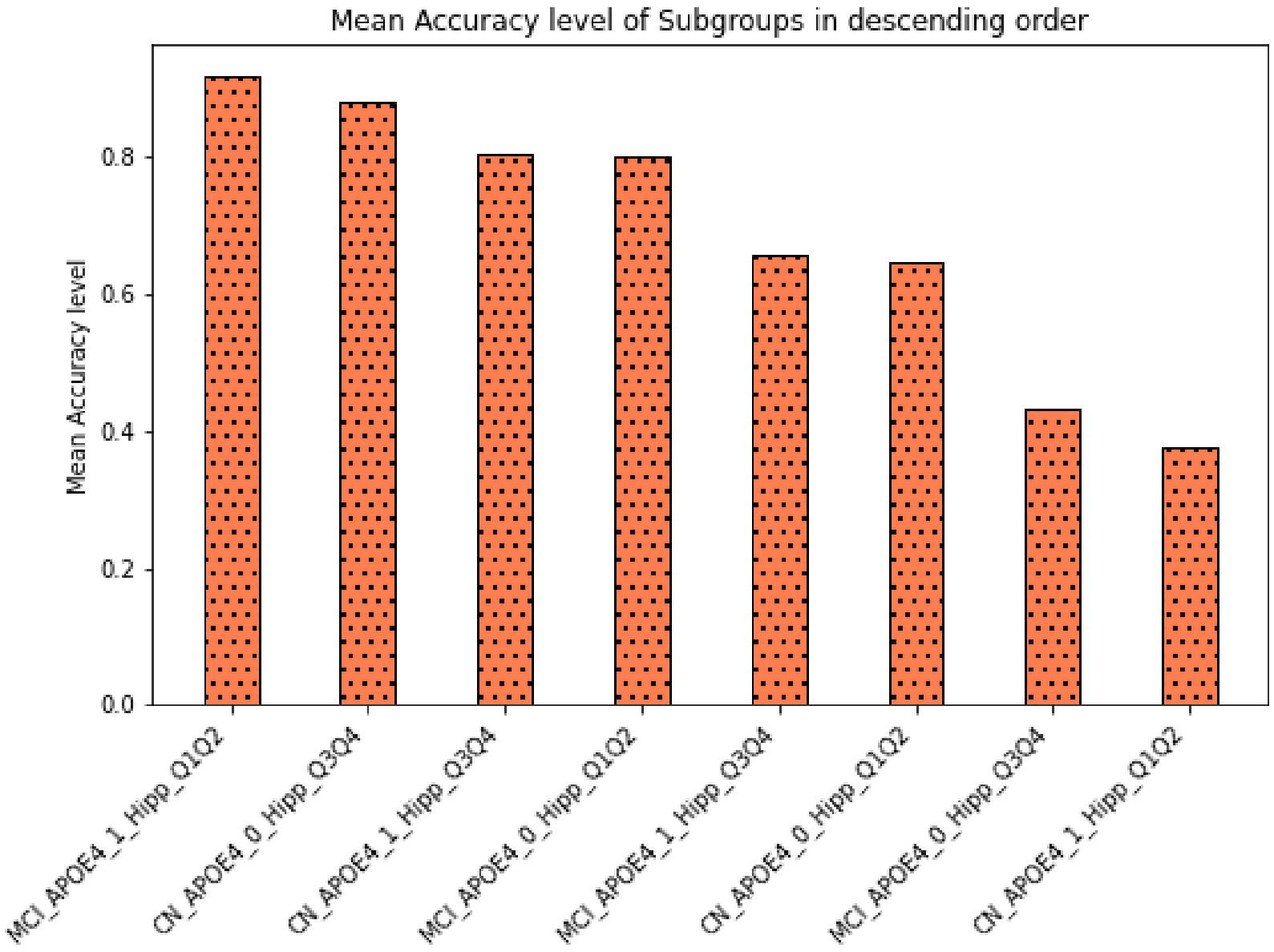

**Figure 4b**

Figure 4b. Cumulative distribution of sample size and accuracy across subgroups defined by diagnosis, APOE4 status, and hippocampal quartiles

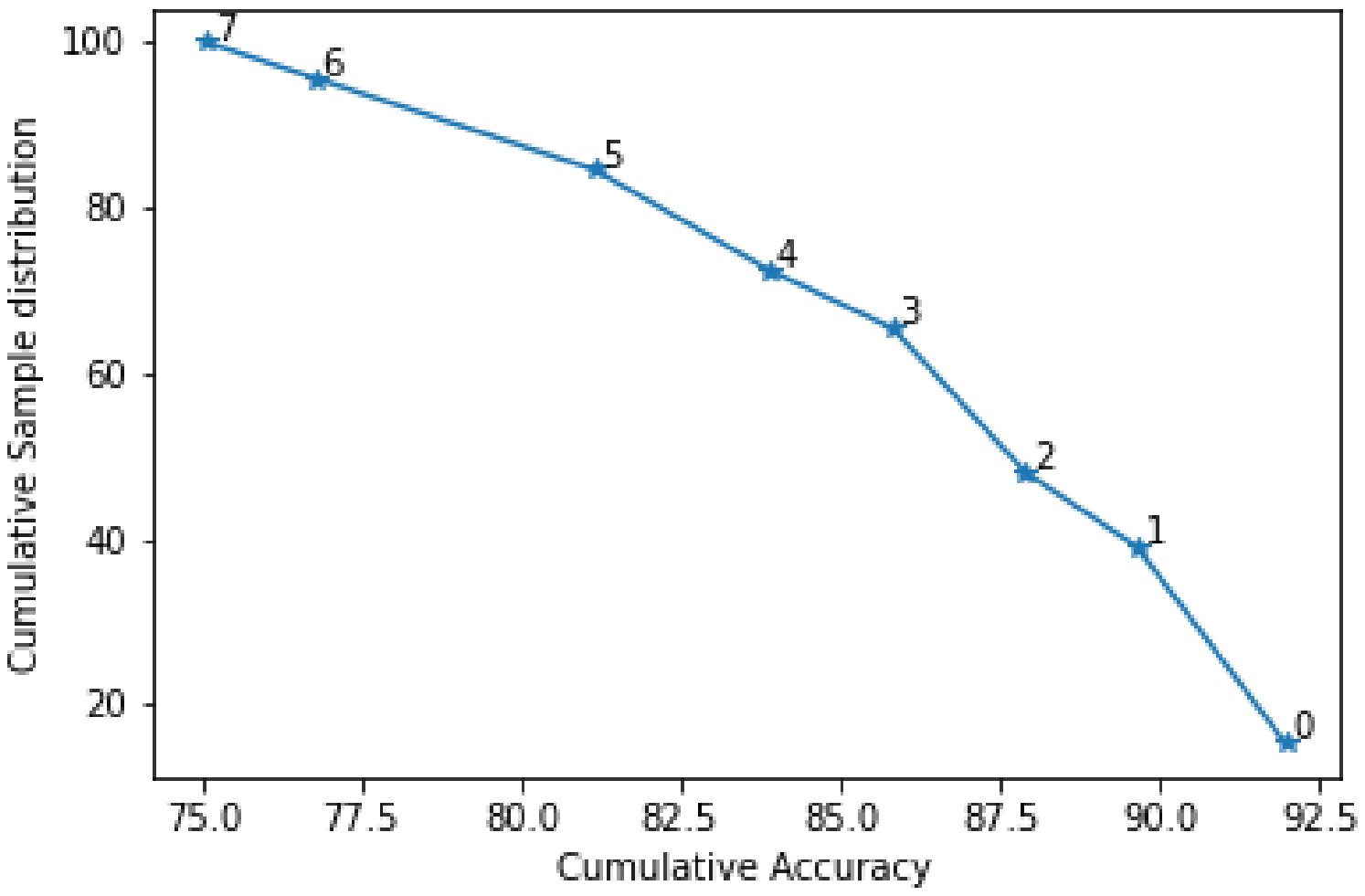

# Figures: Analysis of Subgroups with intermediate prediction accuracy

## Figure 5a

Figure 5a. SHAP feature importance profiles for subgroups with intermediate classification accuracy, stratified by APOE4 status, hippocampal volume quartiles, and diagnosis

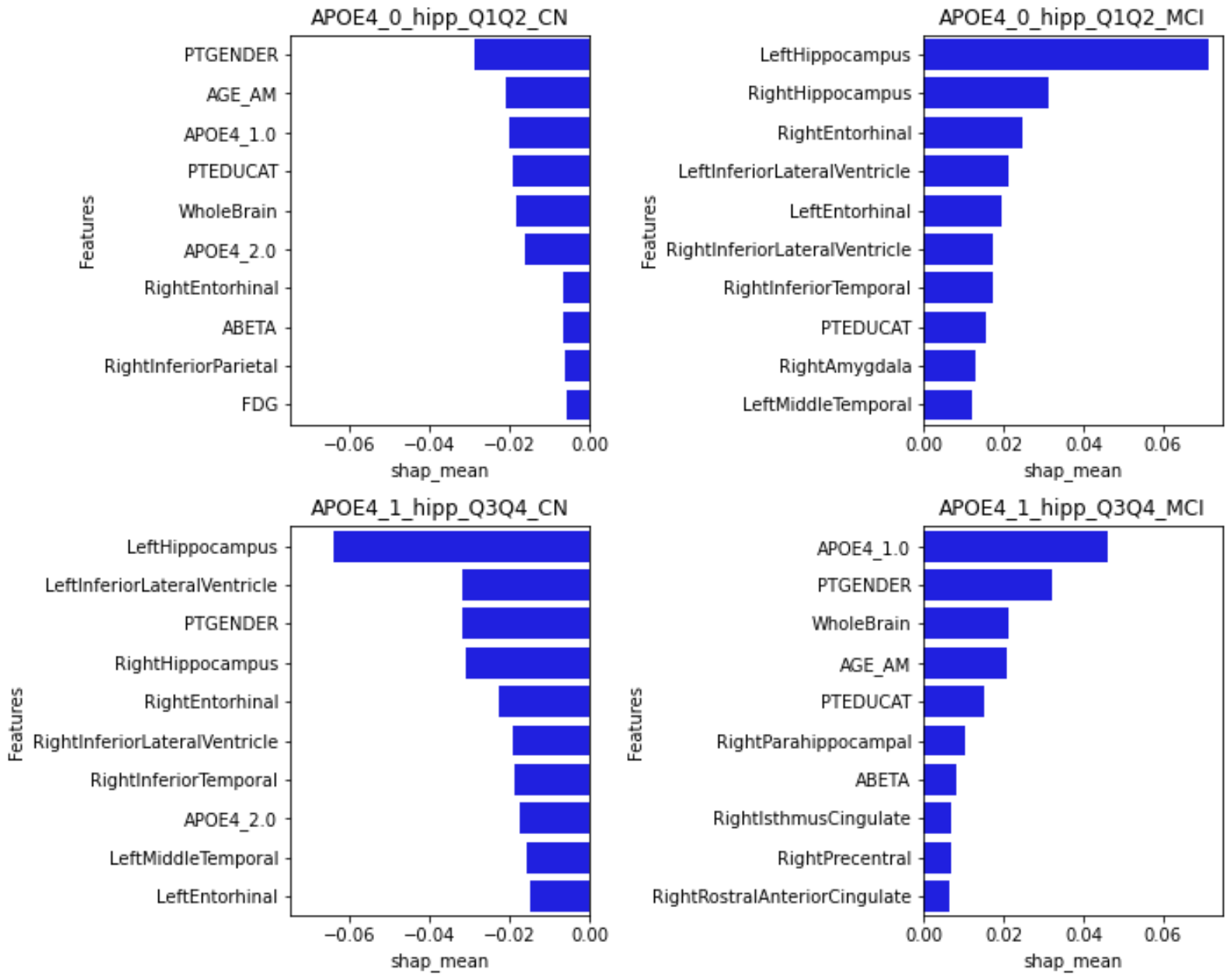

## Figure 5b

**Figure 5b. SHAP waterfall plots for subgroups stratified by APOE4 status, hippocampal volume quartiles, and diagnosis**

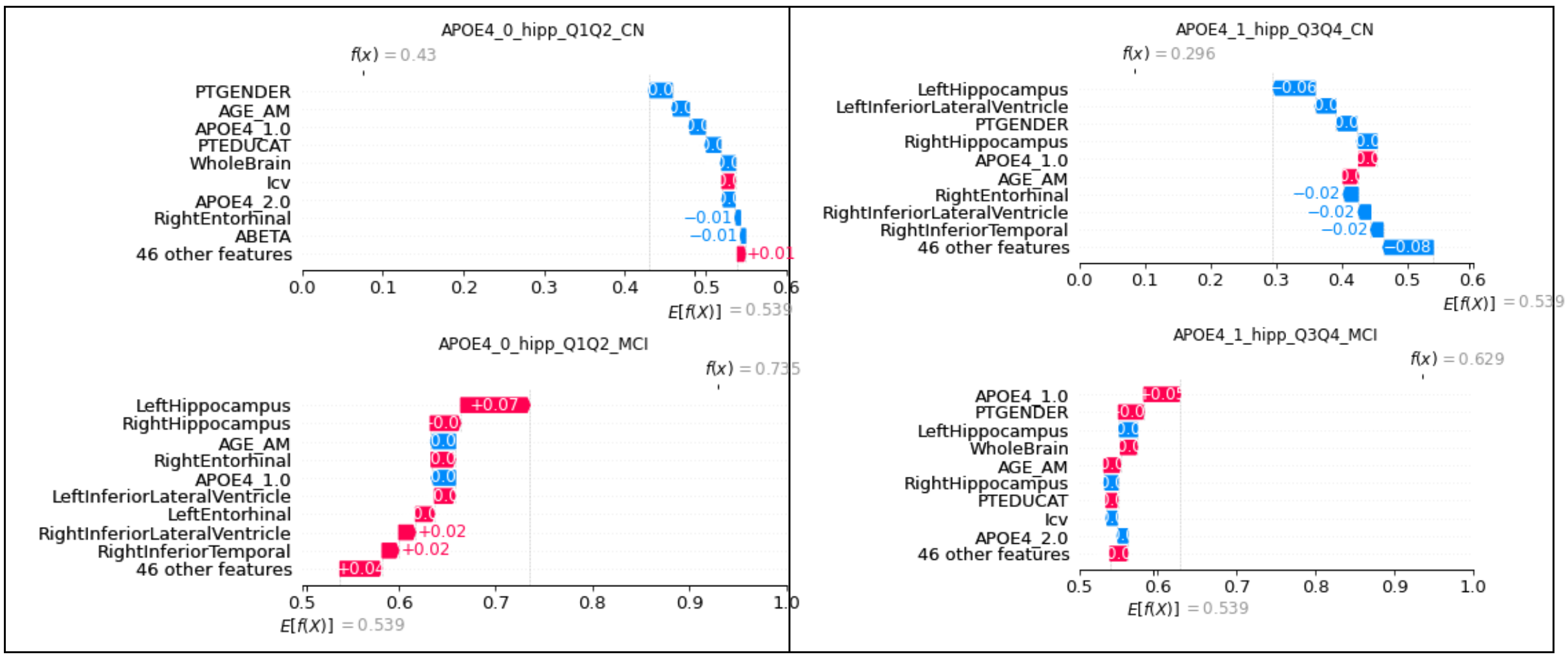

## Figure 5c

Figure 5c. SHAP-based subgroup-specific importance of whole brain volume

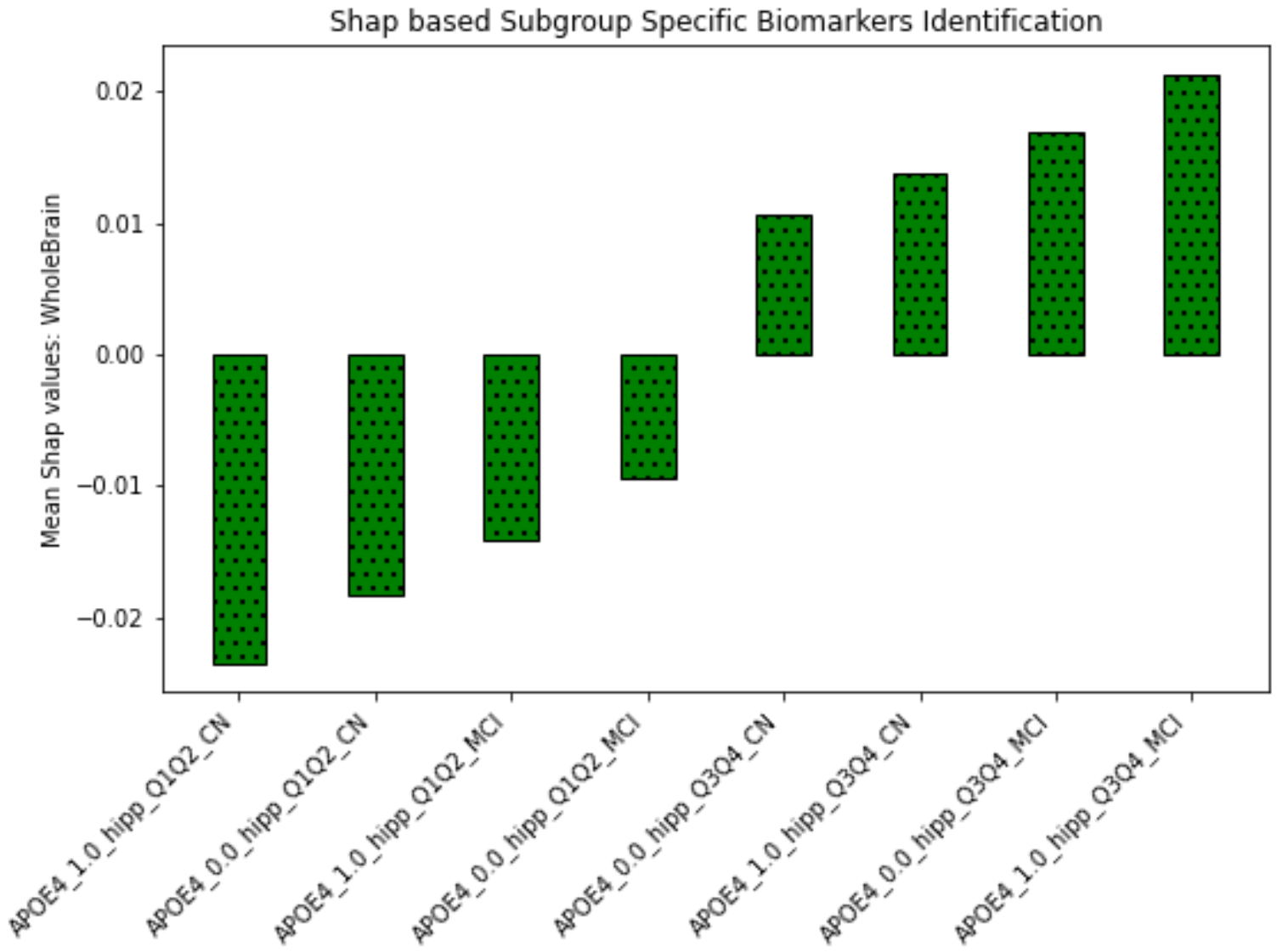

# Figures 6: Gene Expression Data:

**Shap_Top10_Feature_plot**: Shap values for all samples (Top) and Shap values only for odd group samples (APOE4_0_hipp_Q1Q2_CN and APOE4_1_hipp_Q3Q4_MCI) (Bottom). The results are based on models trained separately with following input features. 1) Biodata only 2) Gene Expression data only and 3) Biodata with Gene Expression data (Also note models were trained with, only samples that had Gene Expression data with the biodata, Refer Table)

1) Biodata only

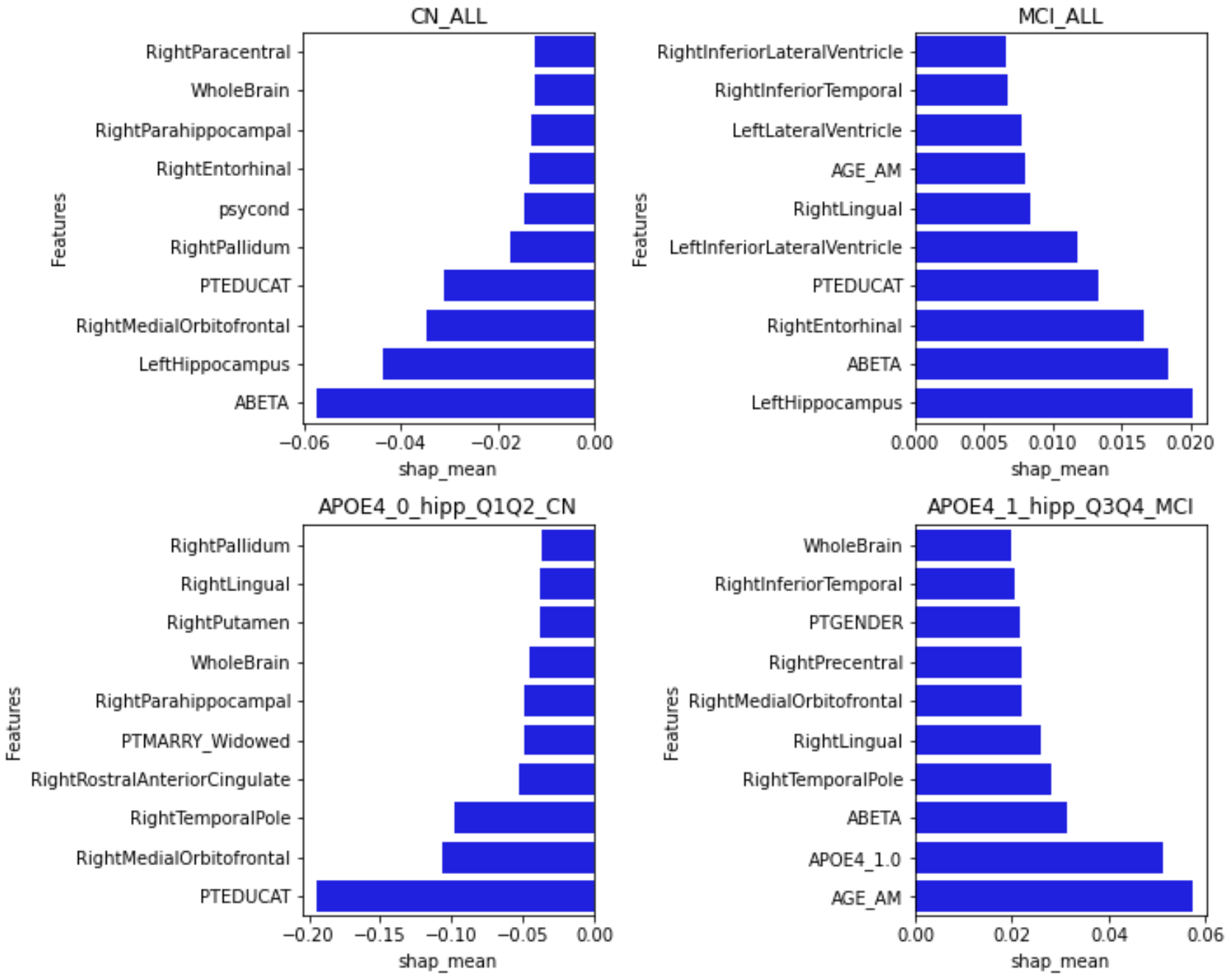

2) Gene Expression data only

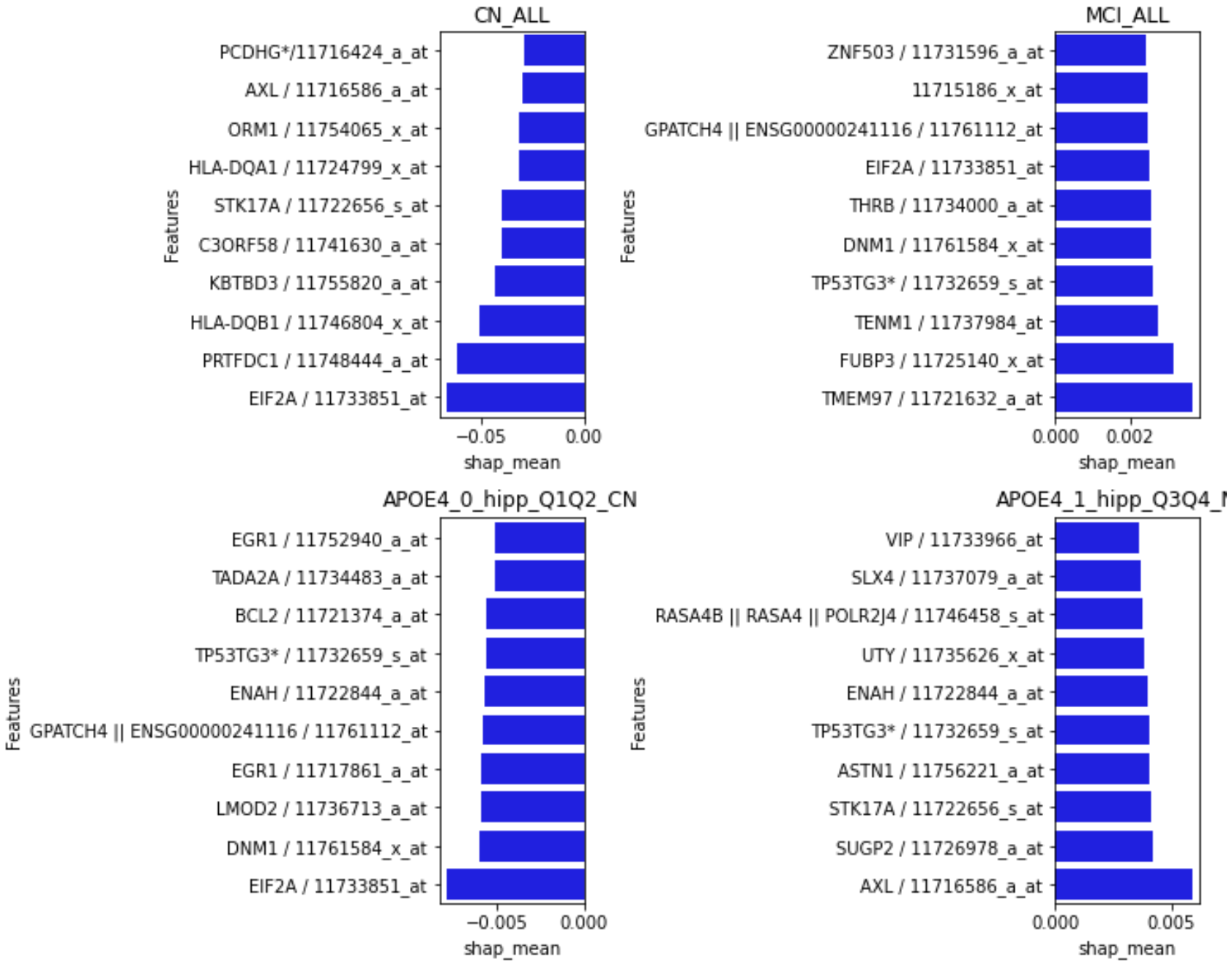

3) Biodata with Gene Expression data

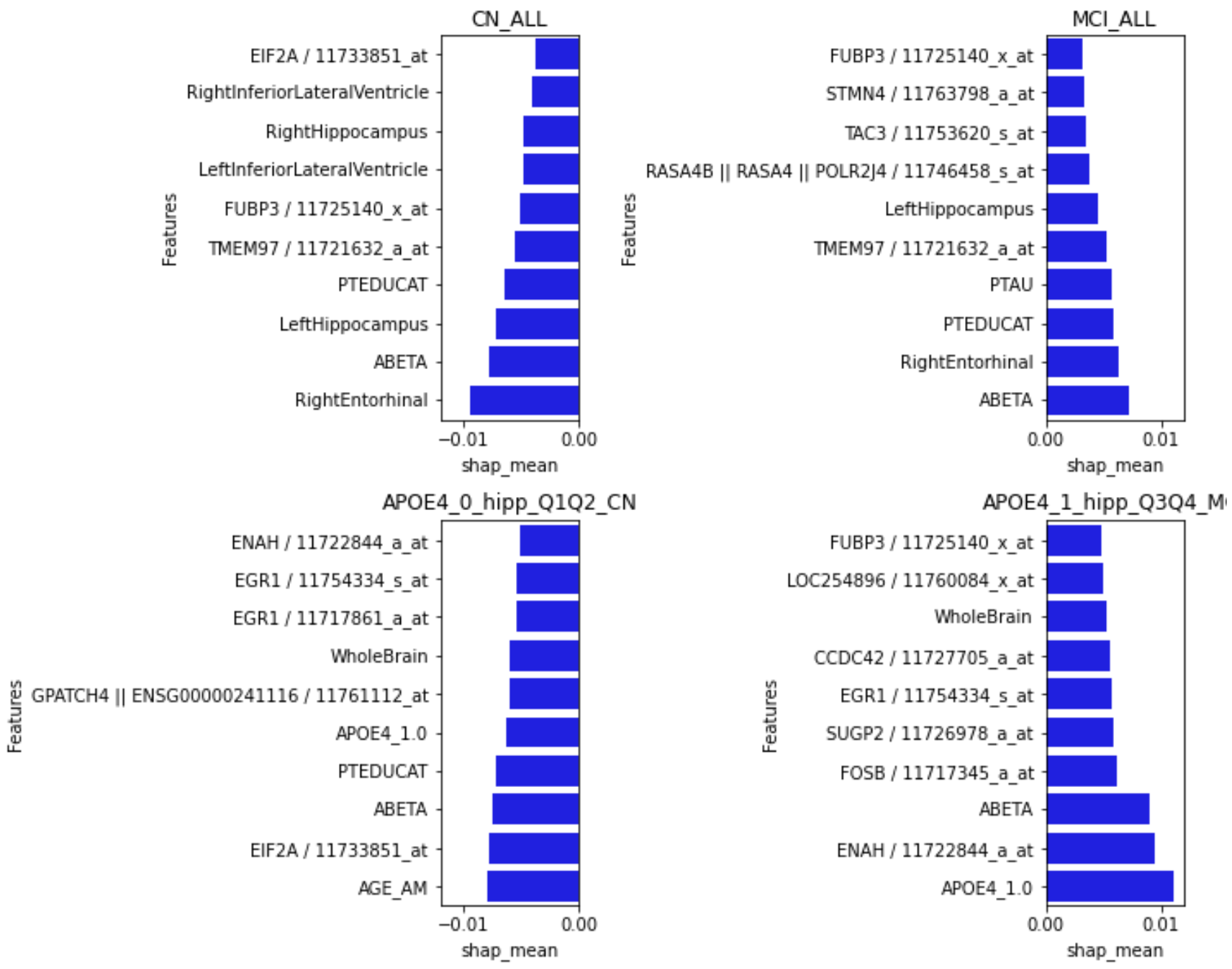

## Shap Waterfall Plot

1A: Biodata only: All samples

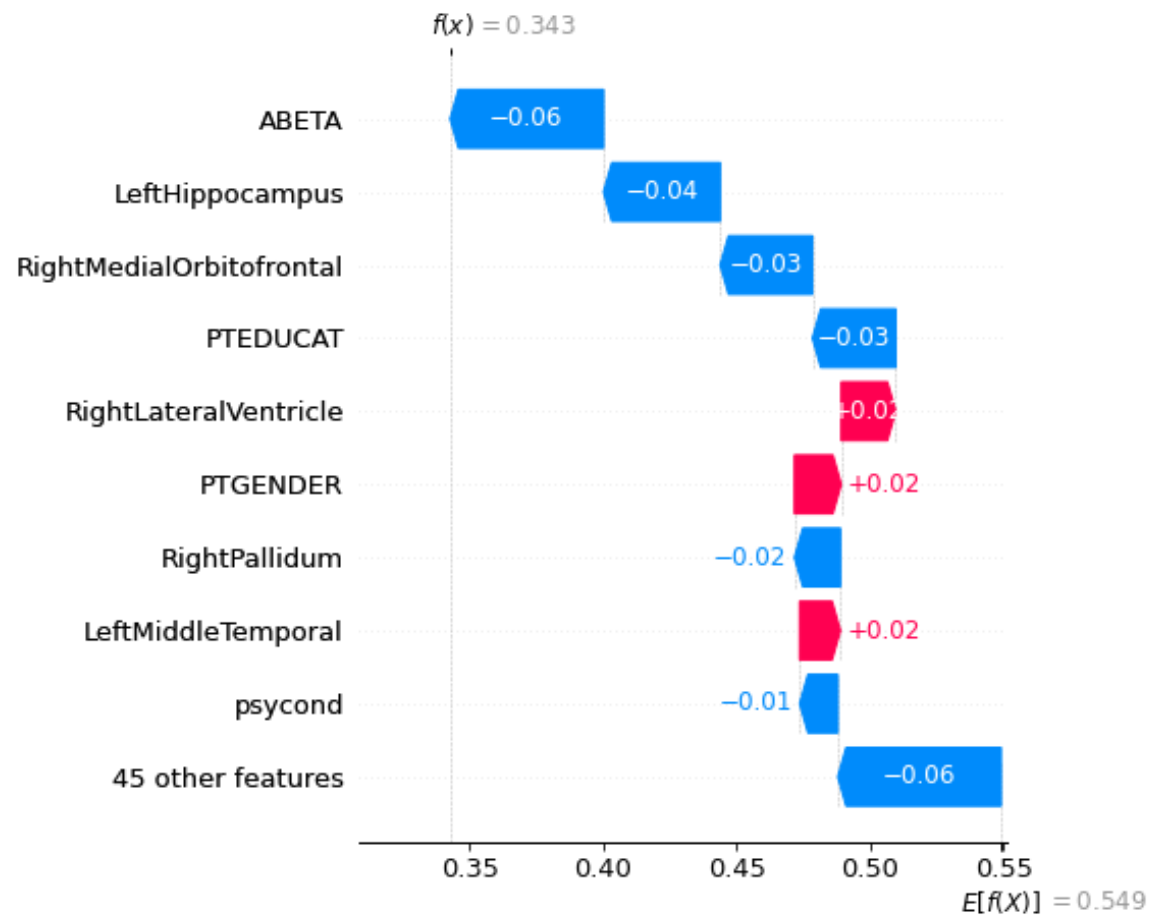

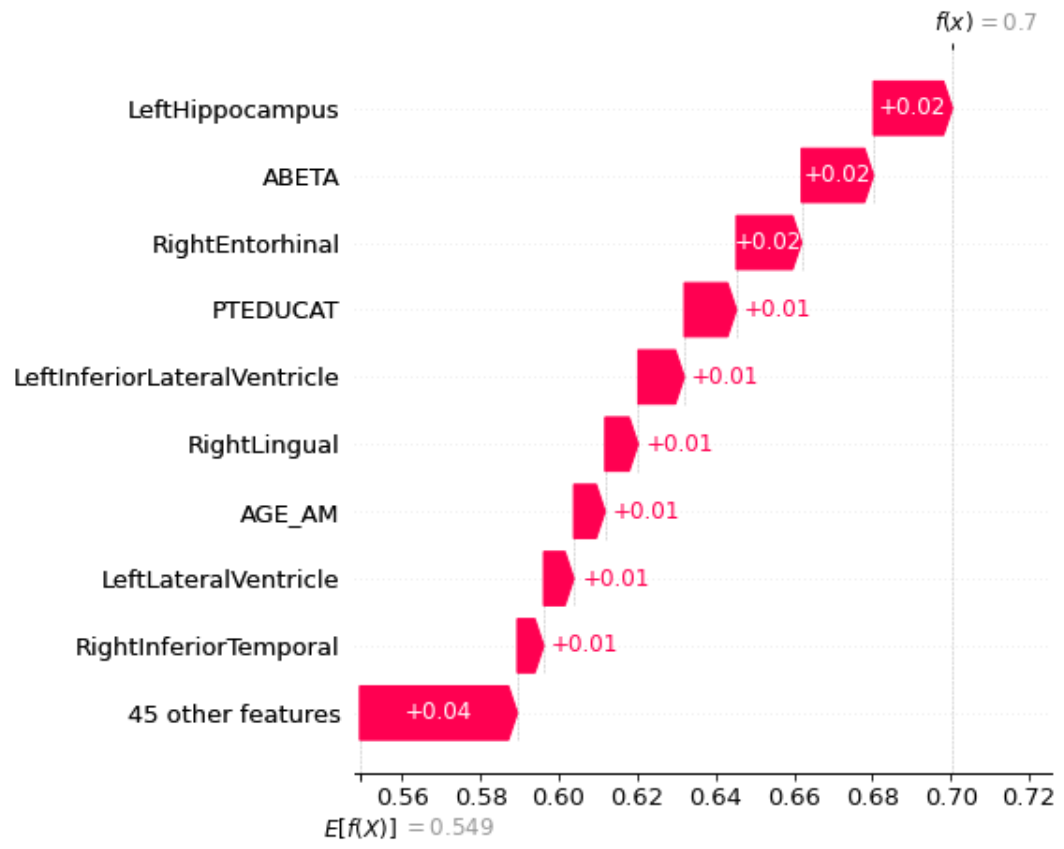

1B: Biodata only: odd group samples (APOE4_0_hipp_Q1Q2_CN and APOE4_1_hipp_Q3Q4_MCI)

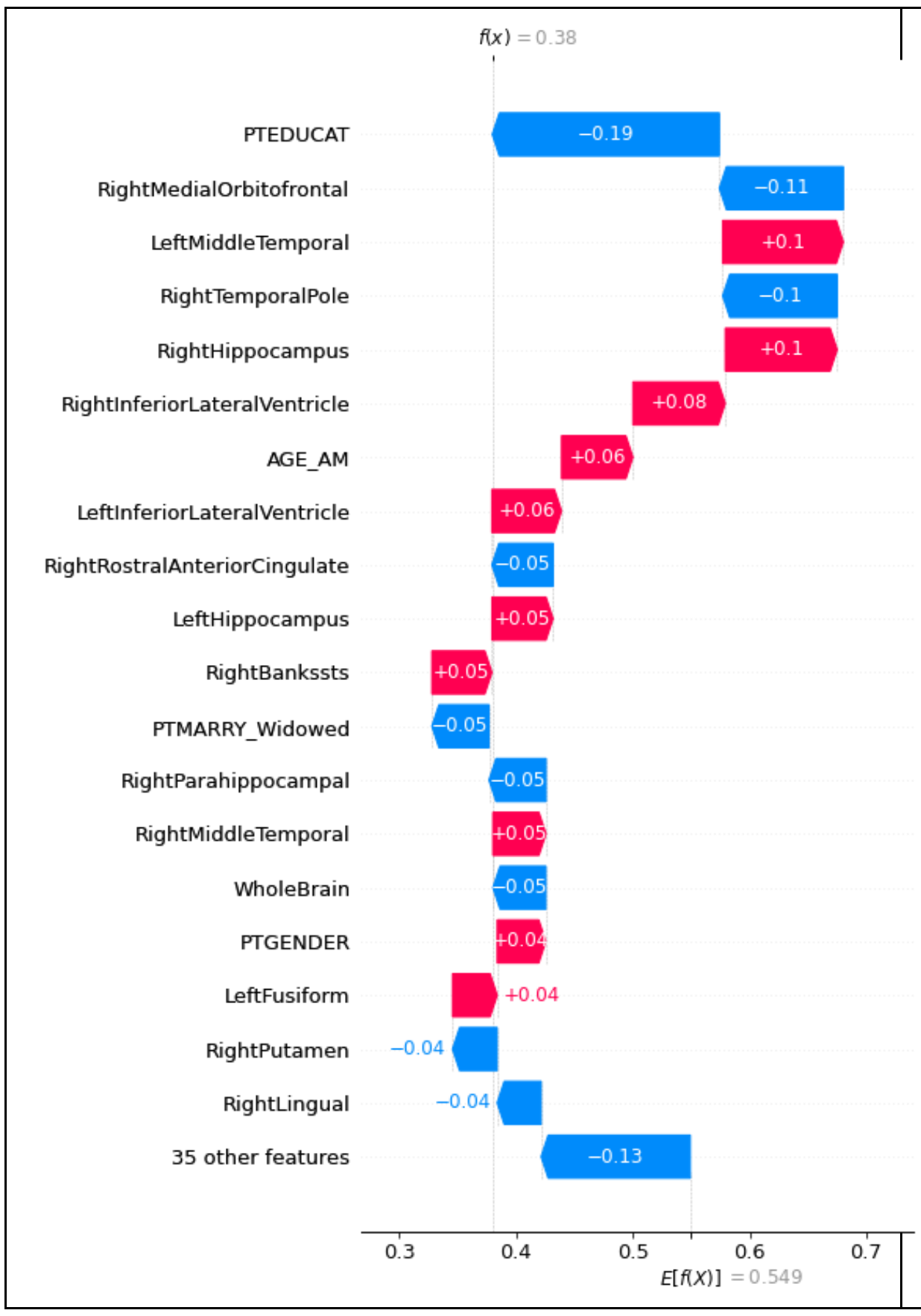

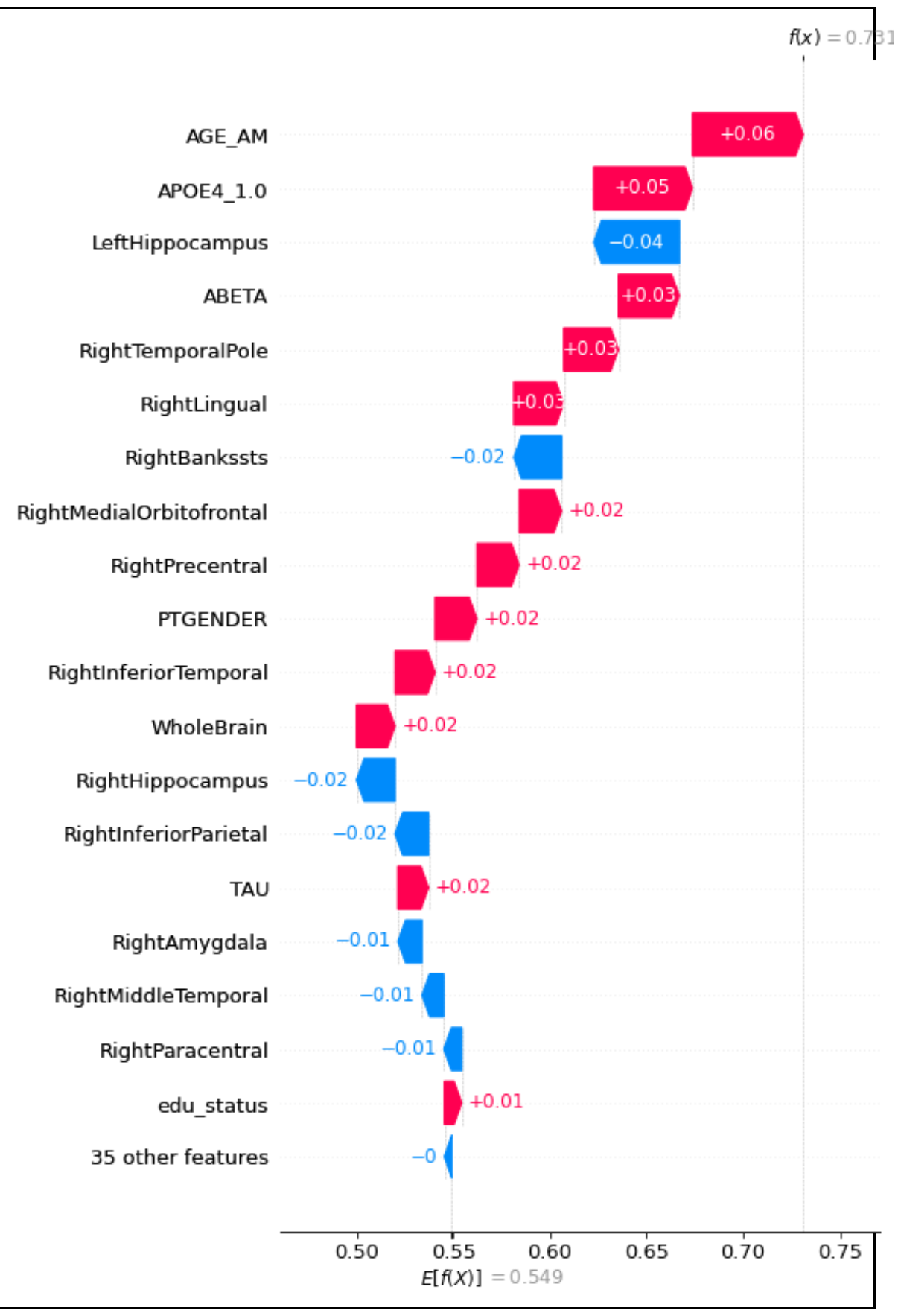

## 2A: Gene Expression data only: All samples

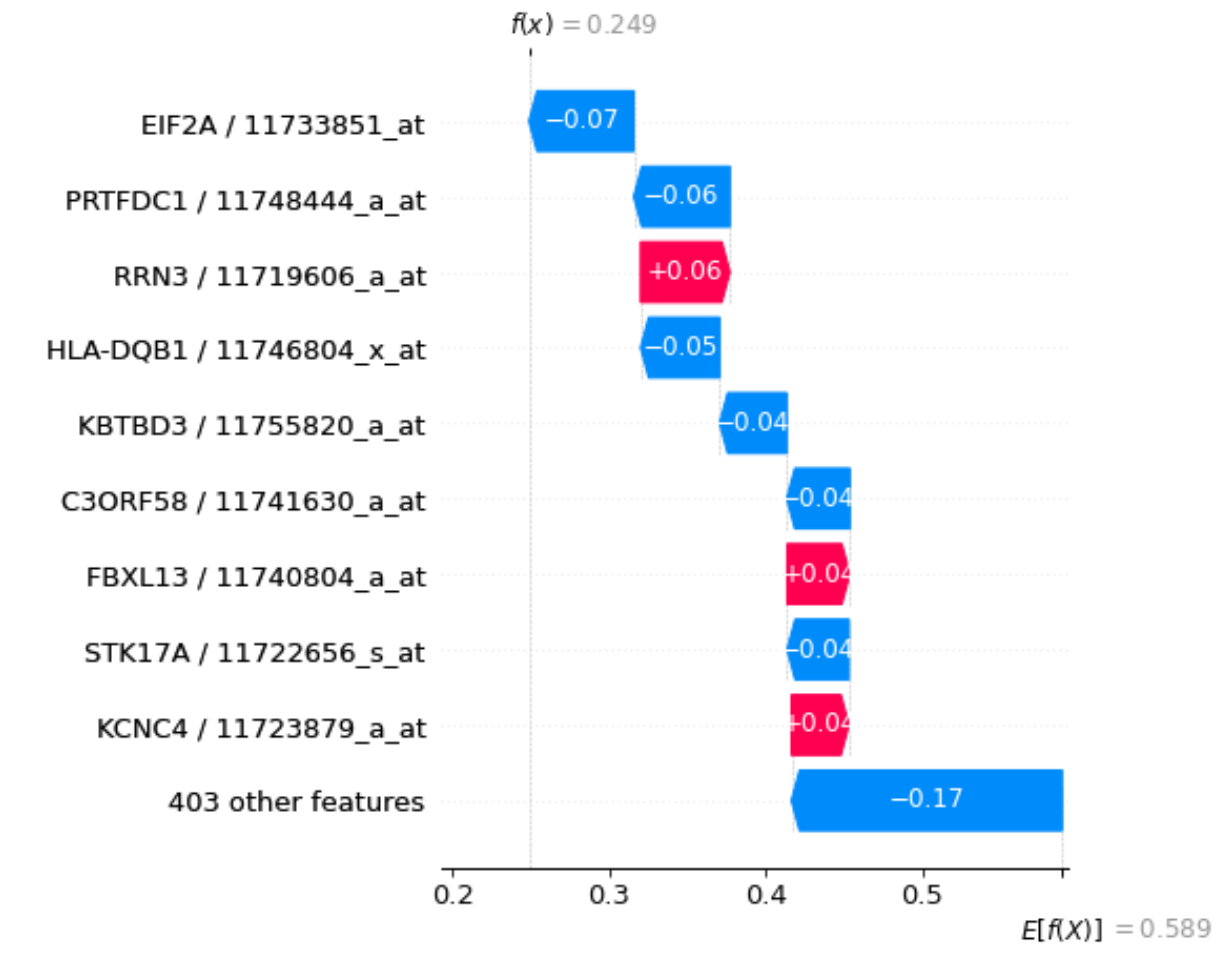

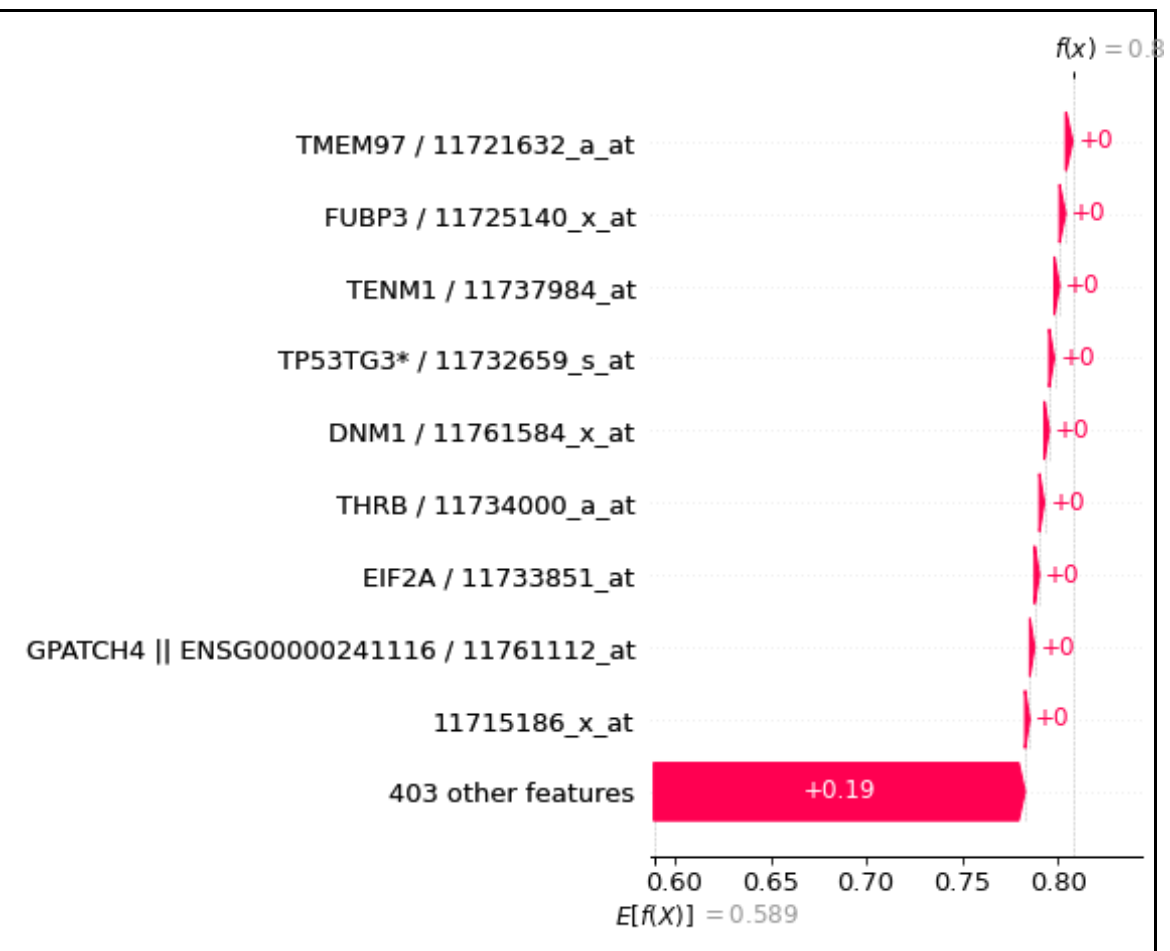

## 2B: Gene Expression data only: APOE4_0_hipp_Q1Q2_CN and APOE4_1_hipp_Q3Q4_MCI

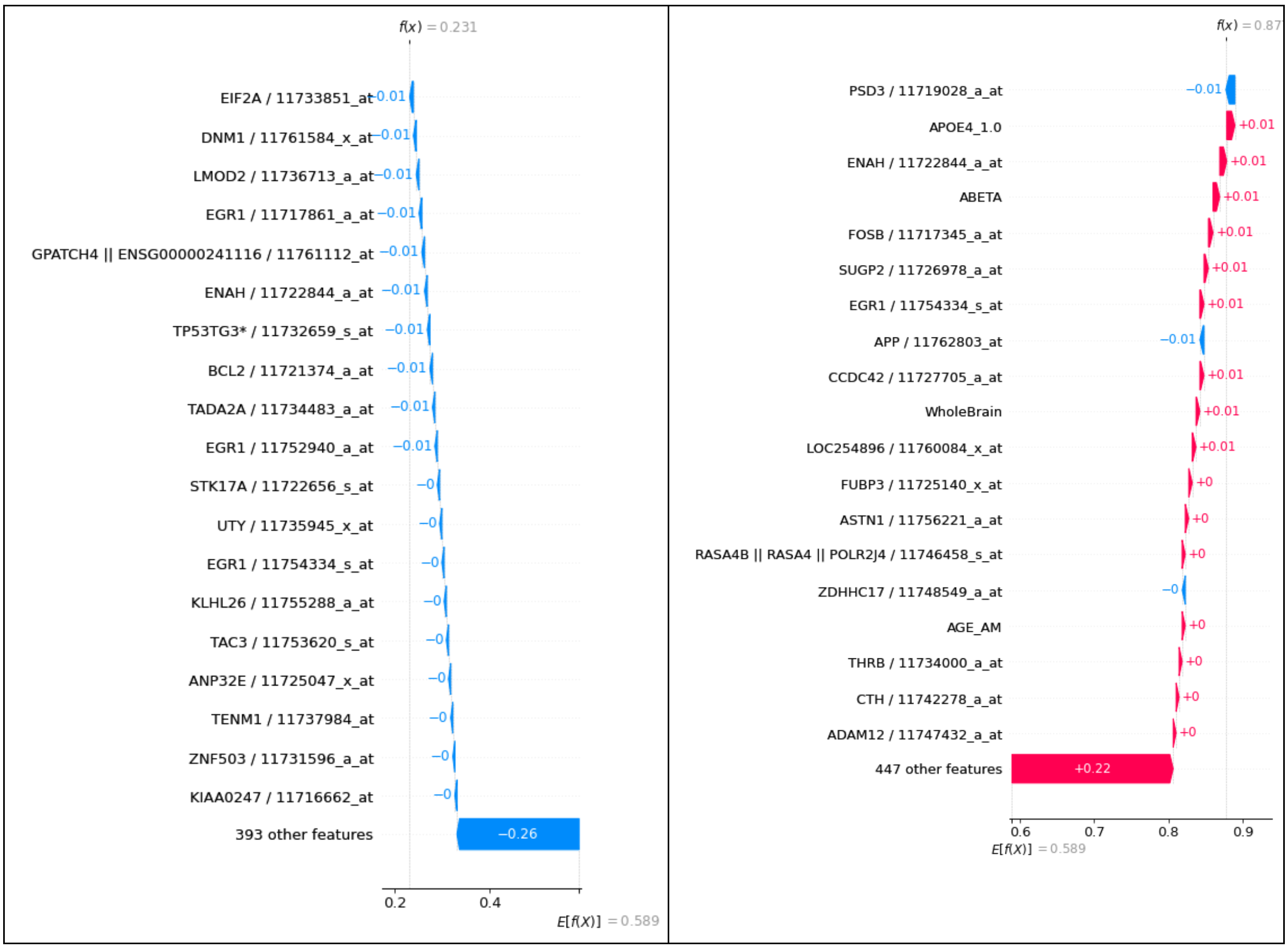

3A: Biodata and Gene Expression data: All samples

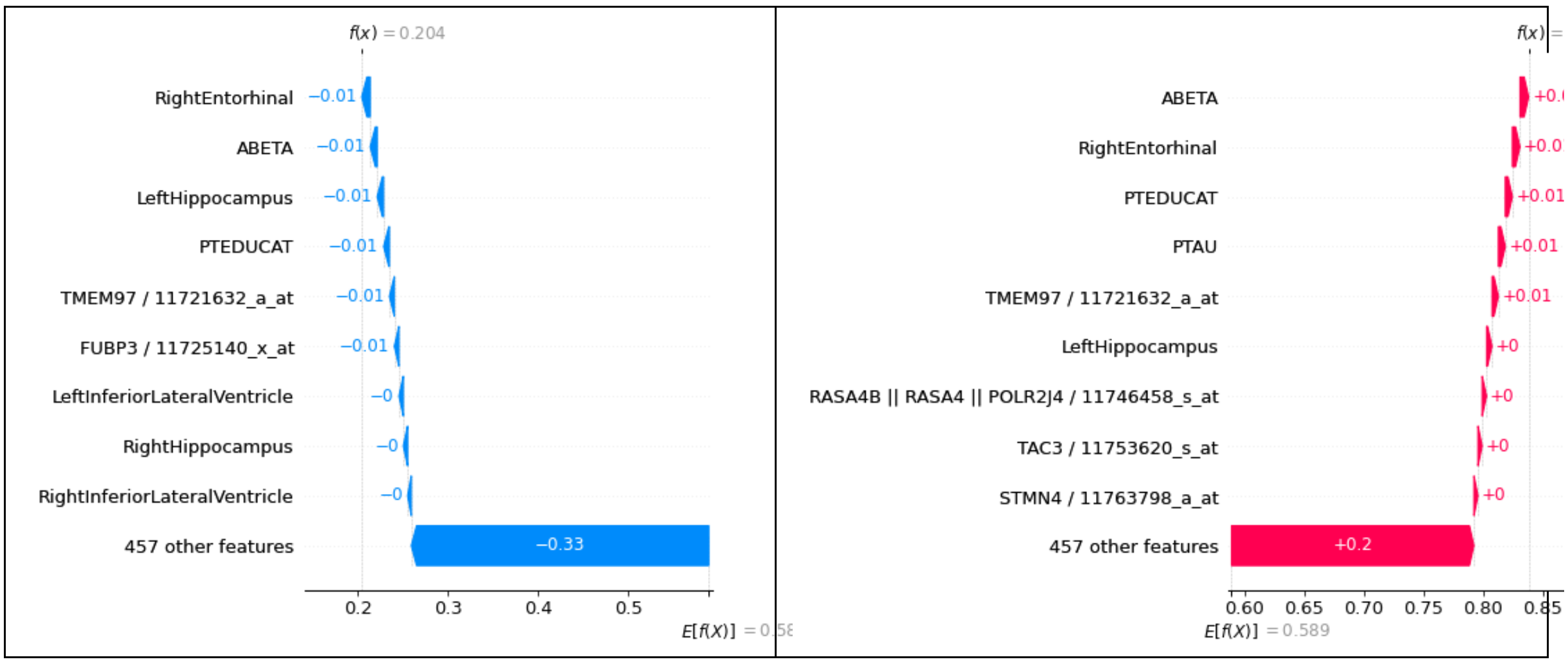

3B: Biodata and Gene Expression data: APOE4_0_hipp_Q1Q2_CN and APOE4_1_hipp_Q3Q4_MCI

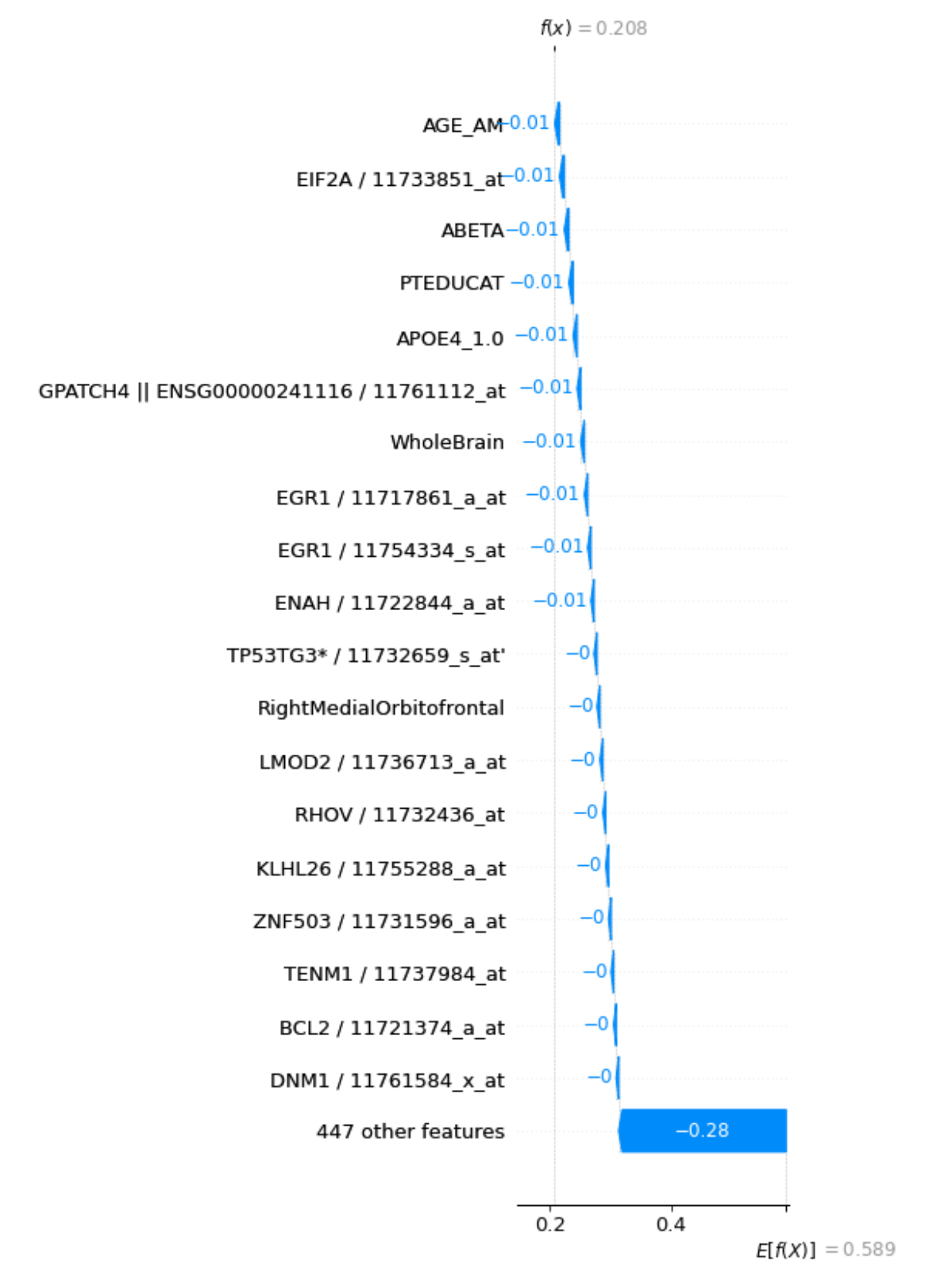

f(x) = 0.208
AGE_AM −0.01
EIF2A / 11733851_at −0.01
ABETA −0.01
PTEDUCAT −0.01
APOE4_1.0 −0.01
GPATCH4 || ENSG00000241116 / 11761112_at −0.01
WholeBrain −0.01
EGR1 / 11717861_a_at −0.01
EGR1 / 11754334_s_at −0.01
ENAH / 11722844_a_at −0.01
TP53TG3* / 11732659_s_at' −0
RightMedialOrbitofrontal −0
LMOD2 / 11736713_a_at −0
RHOV / 11732436_at −0
KLHL26 / 11755288_a_at −0
ZNF503 / 11731596_a_at −0
TENM1 / 11737984_at −0
BCL2 / 11721374_a_at −0
DNM1 / 11761584_x_at −0
447 other features −0.28
0.2 0.4
E[f(X)] = 0.589

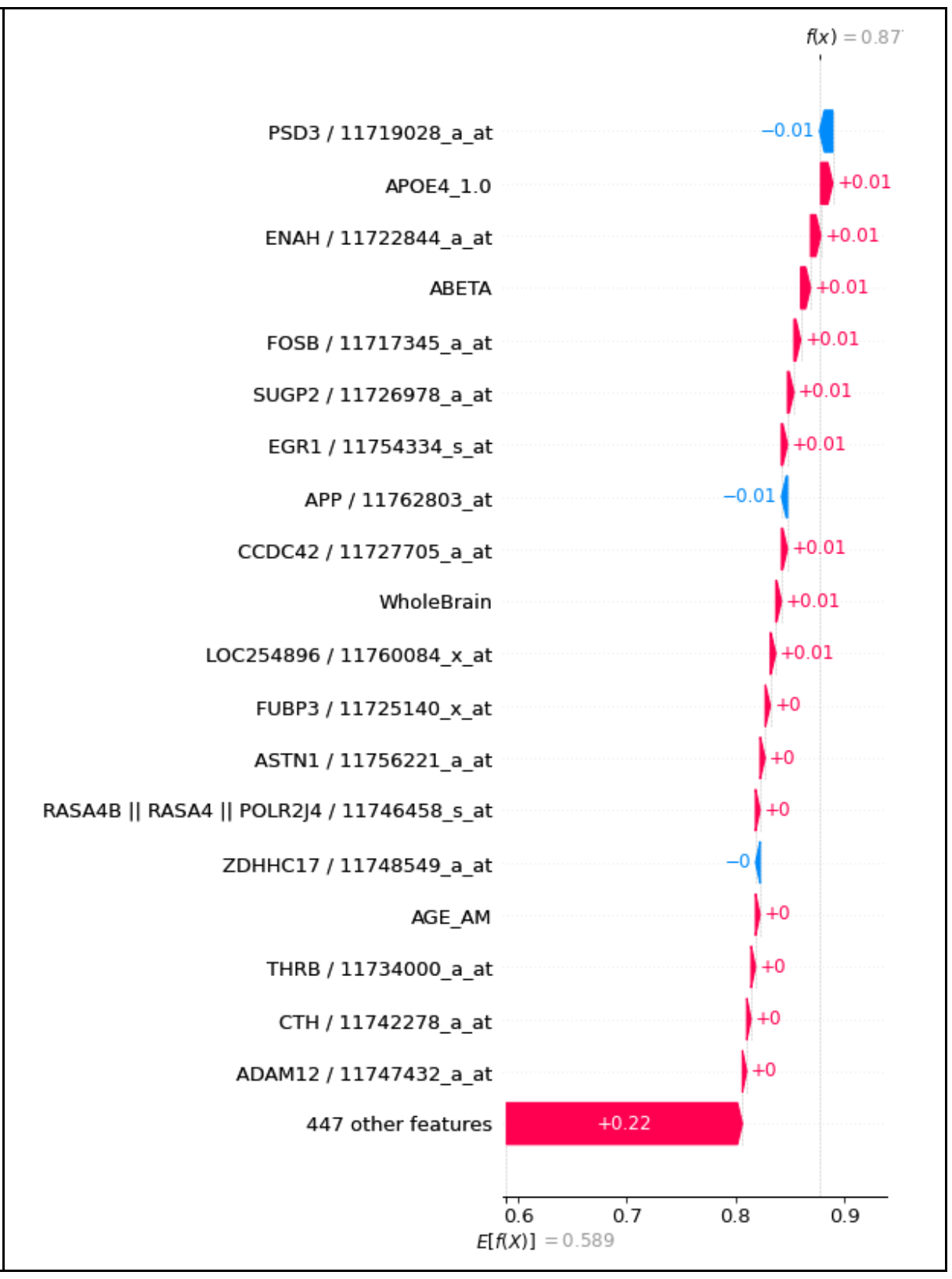

f(x) = 0.87
PSD3 / 11719028_a_at −0.01
APOE4_1.0 +0.01
ENAH / 11722844_a_at +0.01
ABETA +0.01
FOSB / 11717345_a_at +0.01
SUGP2 / 11726978_a_at +0.01
EGR1 / 11754334_s_at +0.01
APP / 11762803_at −0.01
CCDC42 / 11727705_a_at +0.01
WholeBrain +0.01
LOC254896 / 11760084_x_at +0.01
FUBP3 / 11725140_x_at +0
ASTN1 / 11756221_a_at +0
RASA4B || RASA4 || POLR2J4 / 11746458_s_at +0
ZDHHC17 / 11748549_a_at −0
AGE_AM +0
THRB / 11734000_a_at +0
CTH / 11742278_a_at +0
ADAM12 / 11747432_a_at +0
447 other features +0.22
0.6 0.7 0.8 0.9
E[f(X)] = 0.589

# Figures 7: Proteomics:

**Shap_Top10_Feature_plot**: Shap values for all samples (Top) and Shap values only for odd group samples (APOE4_0_hipp_Q1Q2_CN and APOE4_1_hipp_Q3Q4_MCI) (Bottom). The results are based on models trained separately with following input features. 1: Biodata only 2: Proteomics data only and 3: Biodata with Proteomics data (Also note models were trained with, only samples that had Proteomics data with the biodata, Refer Table)

1: Biodata only

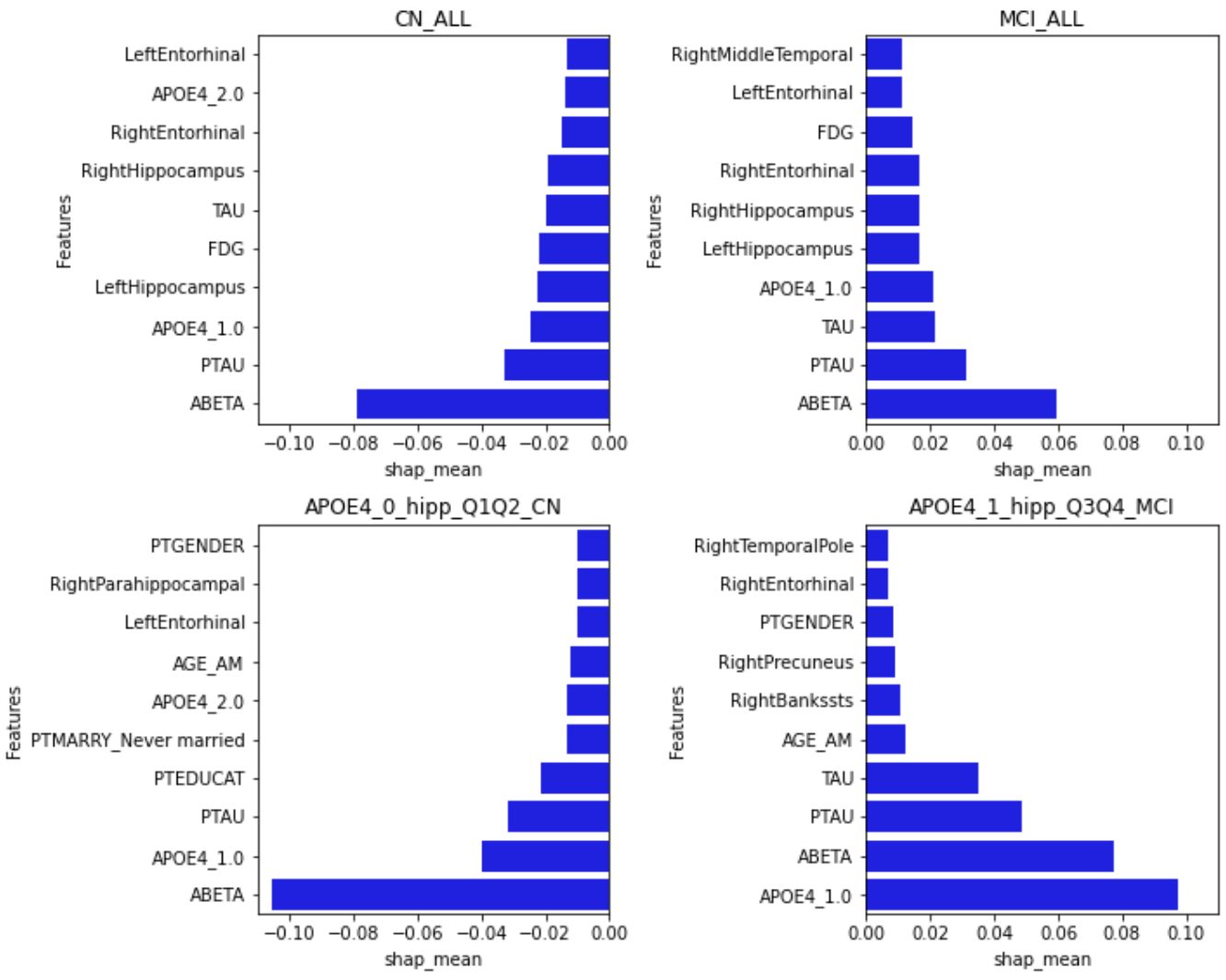

2: Proteomics data only

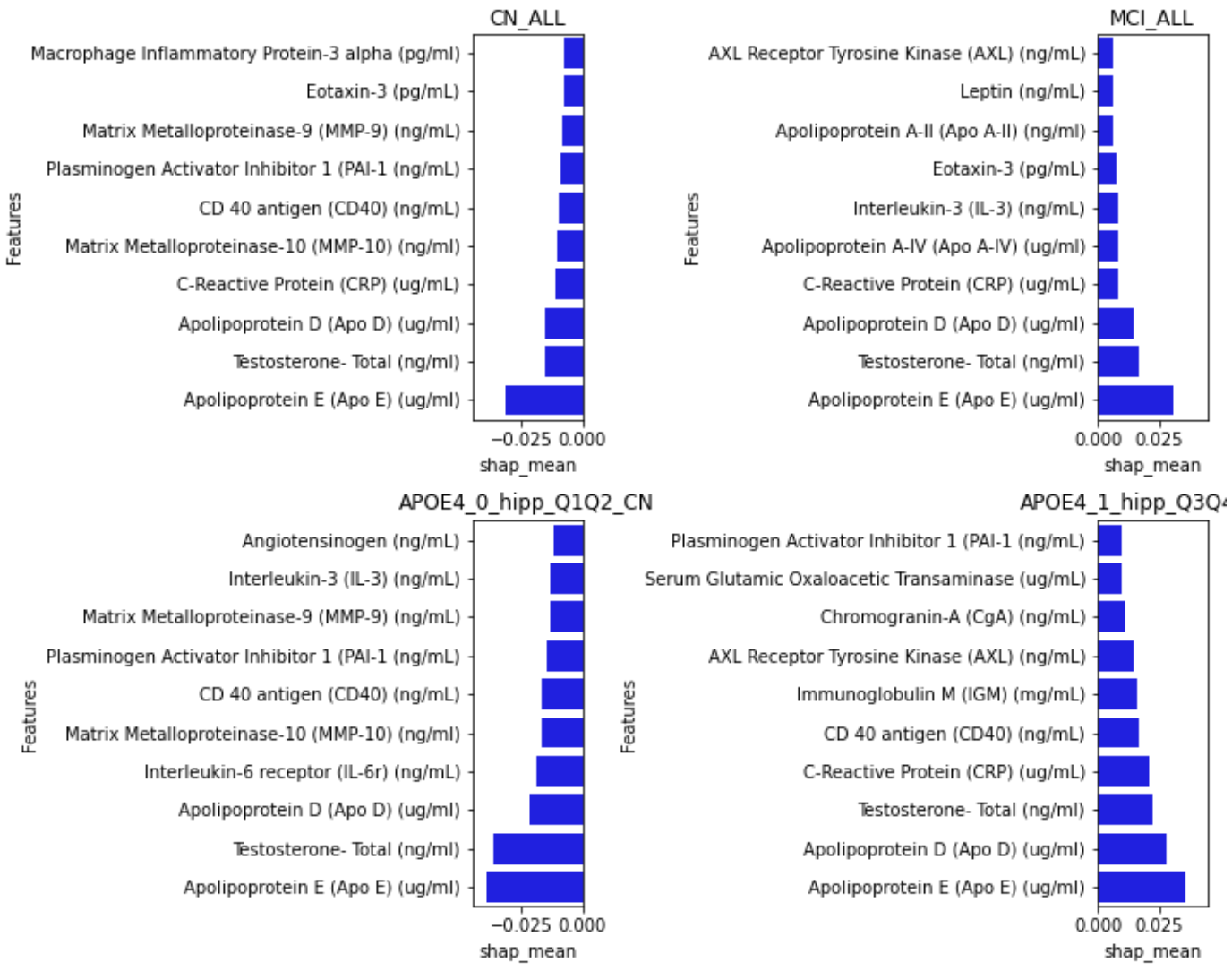

3: Biodata with Proteomics data

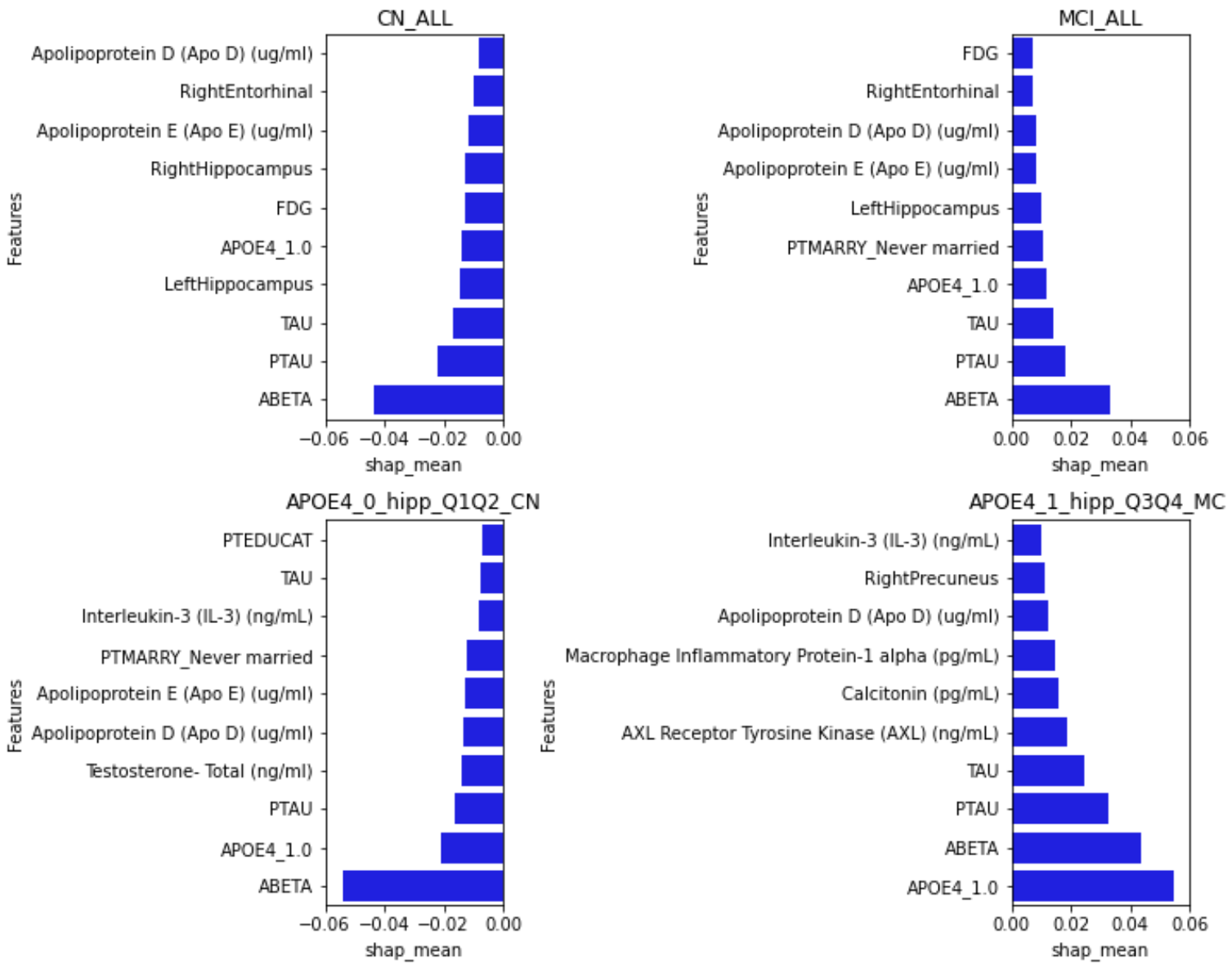

## Shap Waterfall Plot

1A: Biodata only: All samples

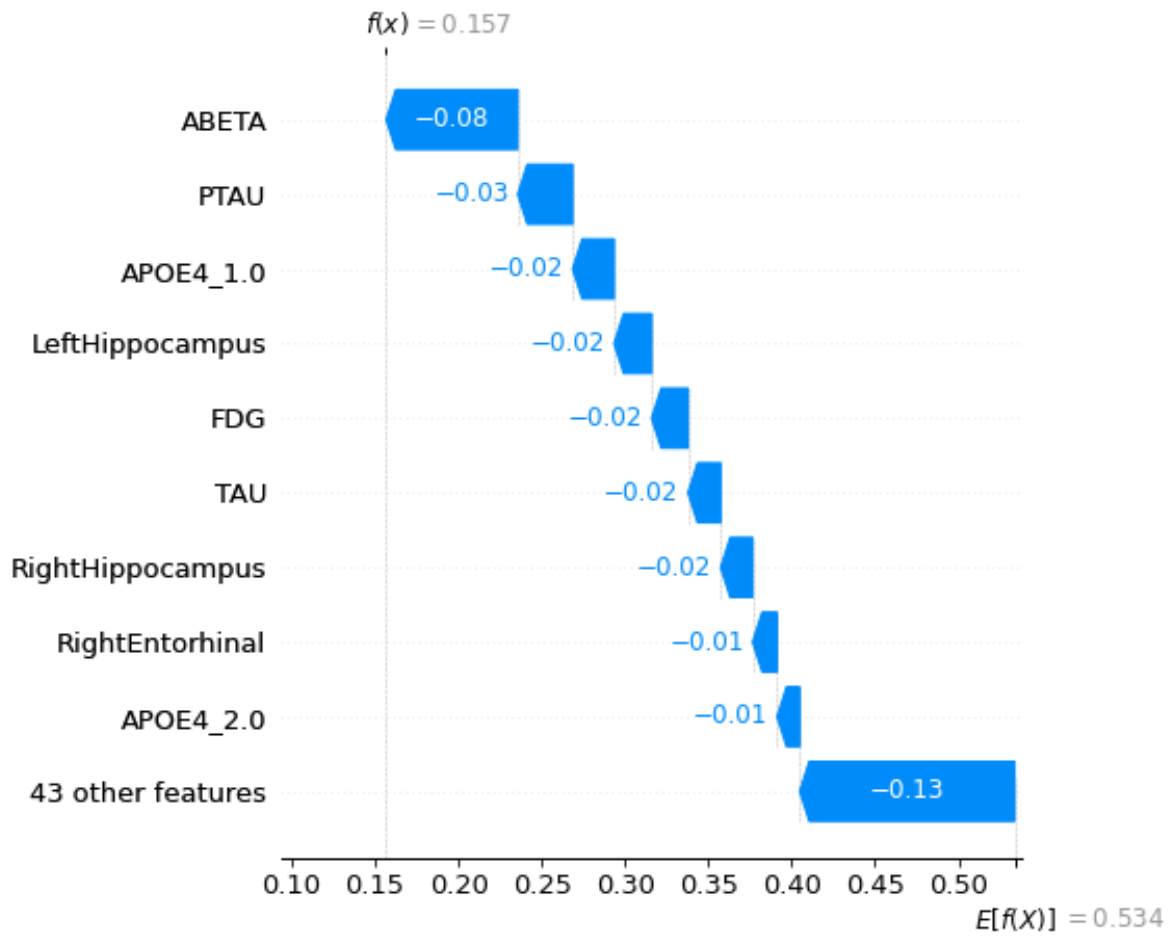

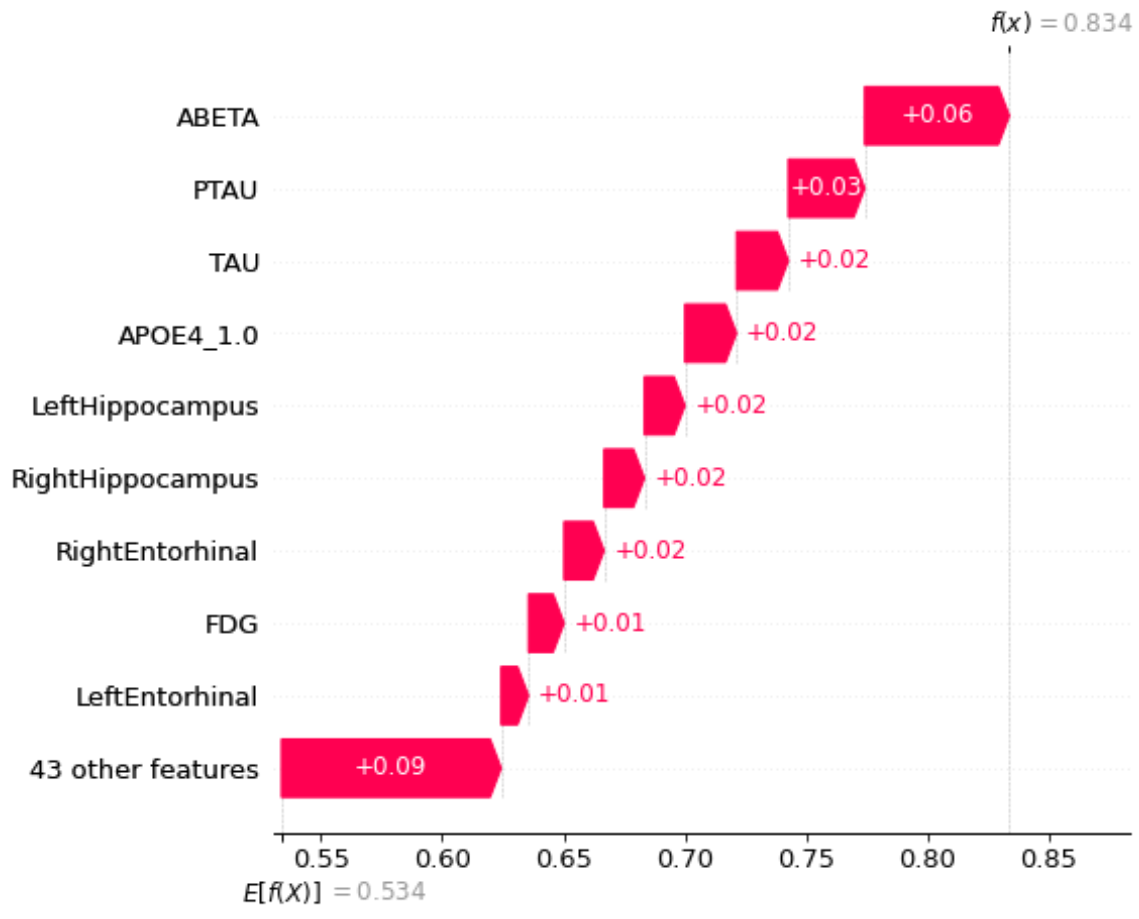

1B: Biodata only: odd group samples (APOE4_0_hipp_Q1Q2_CN and APOE4_1_hipp_Q3Q4_MCI)

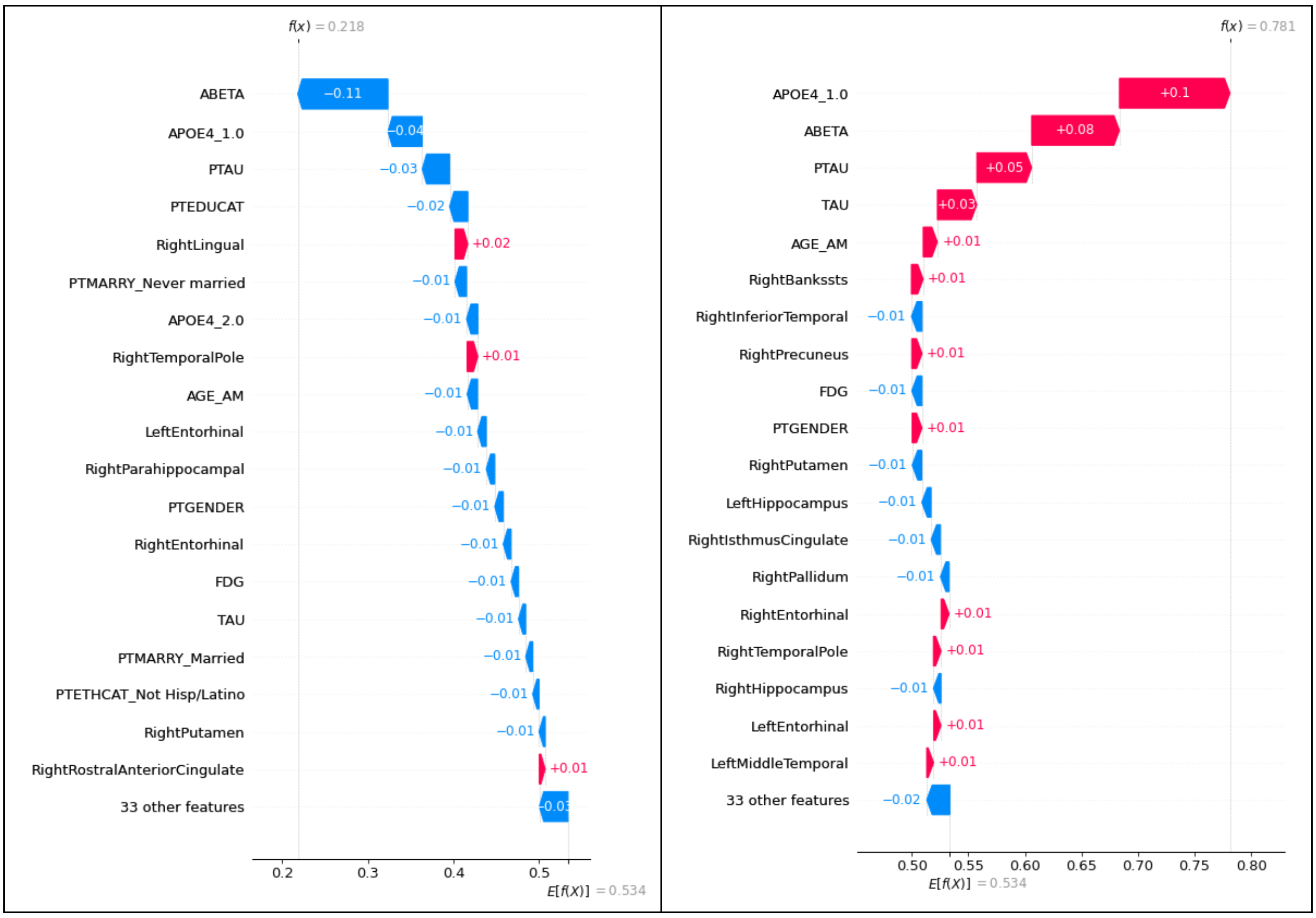

2A: Proteomics data only: All samples

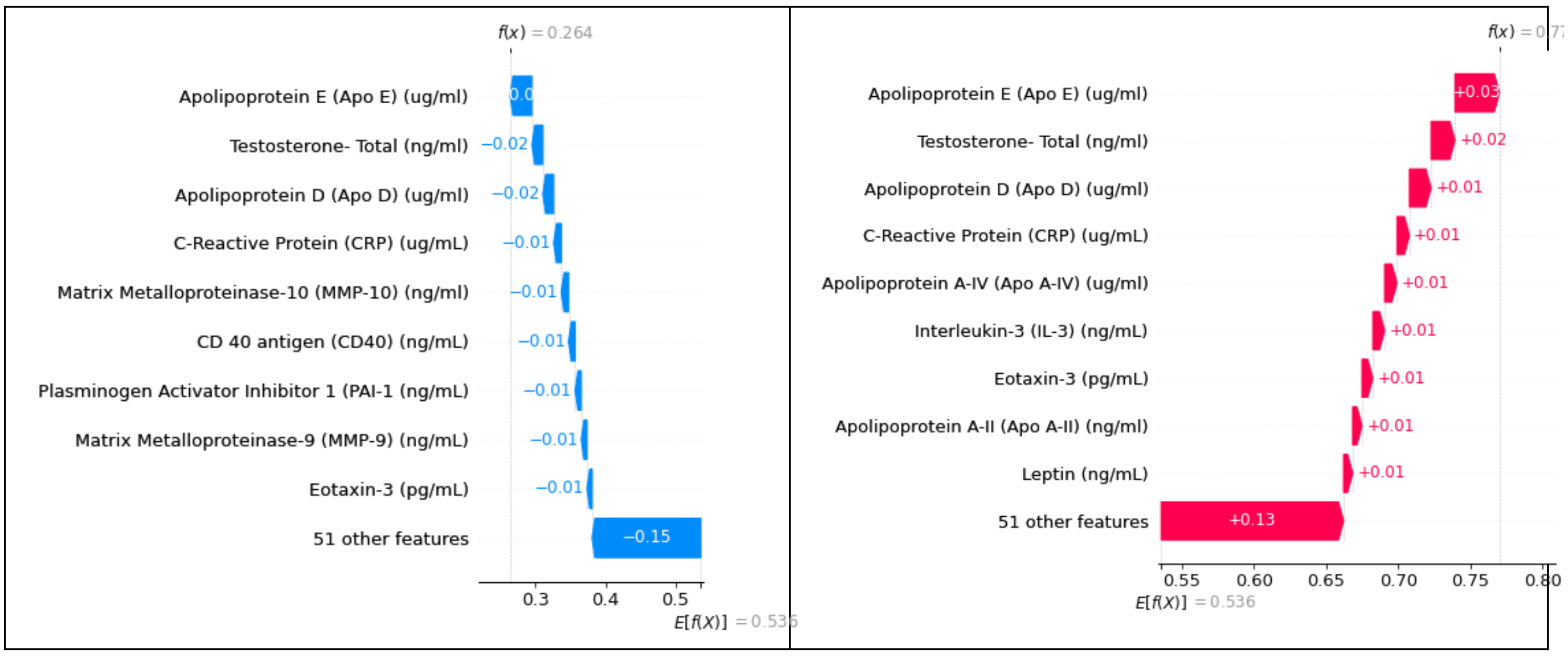

2B: Proteomics data only: APOE4_0_hipp_Q1Q2_CN and APOE4_1_hipp_Q3Q4_MCI

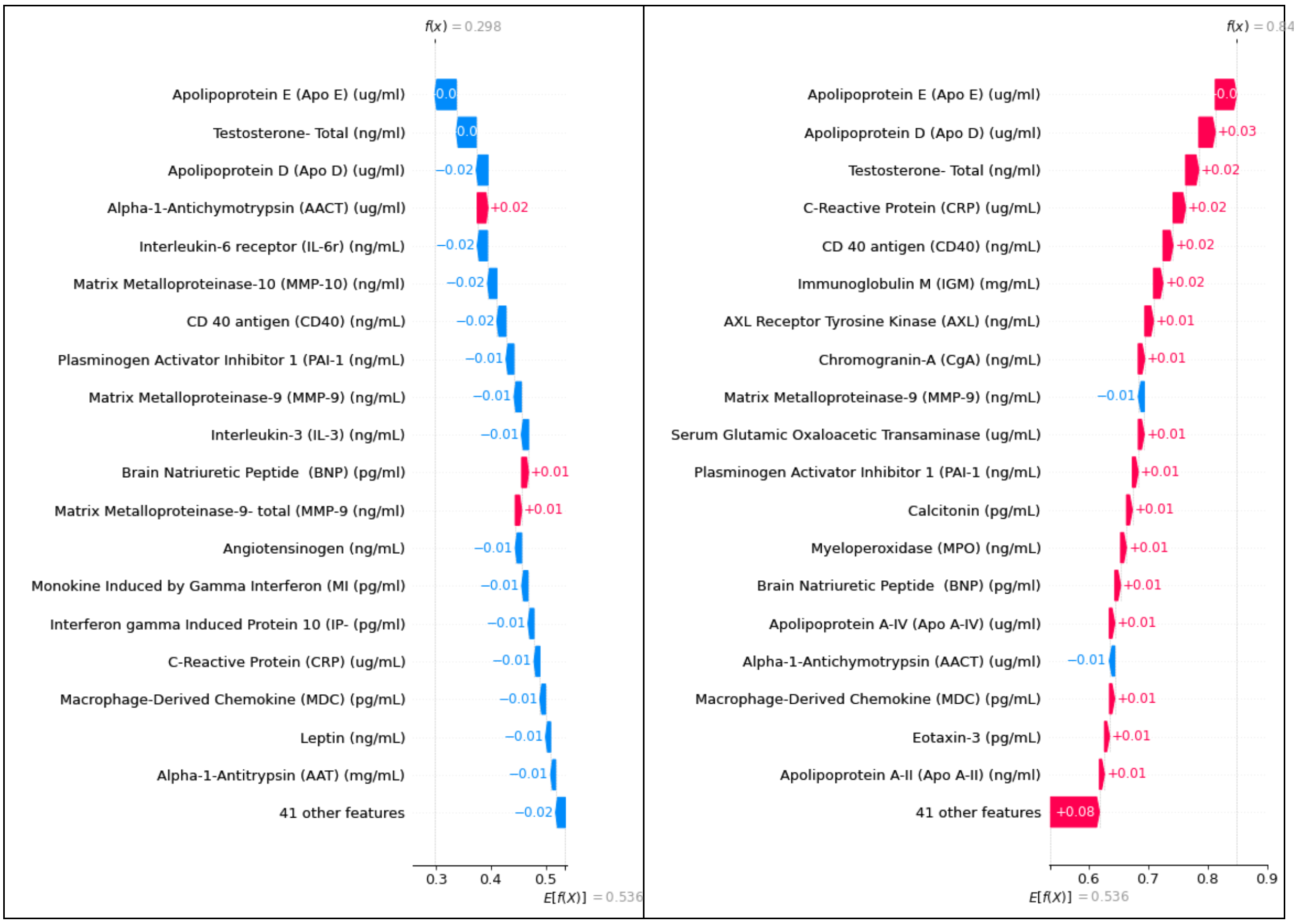

3A: Biodata and Proteomics data: All samples

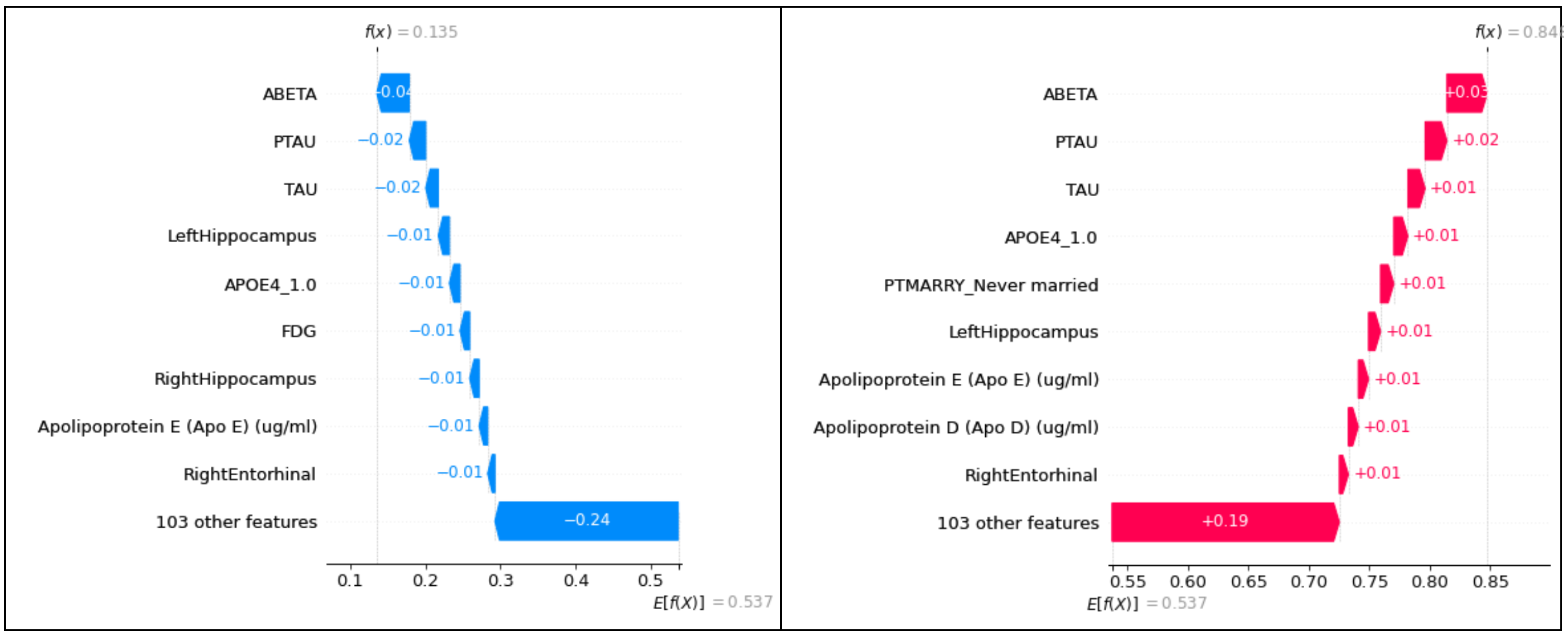

3B: Biodata and Proteomics data: APOE4_0_hipp_Q1Q2_CN and APOE4_1_hipp_Q3Q4_MCI

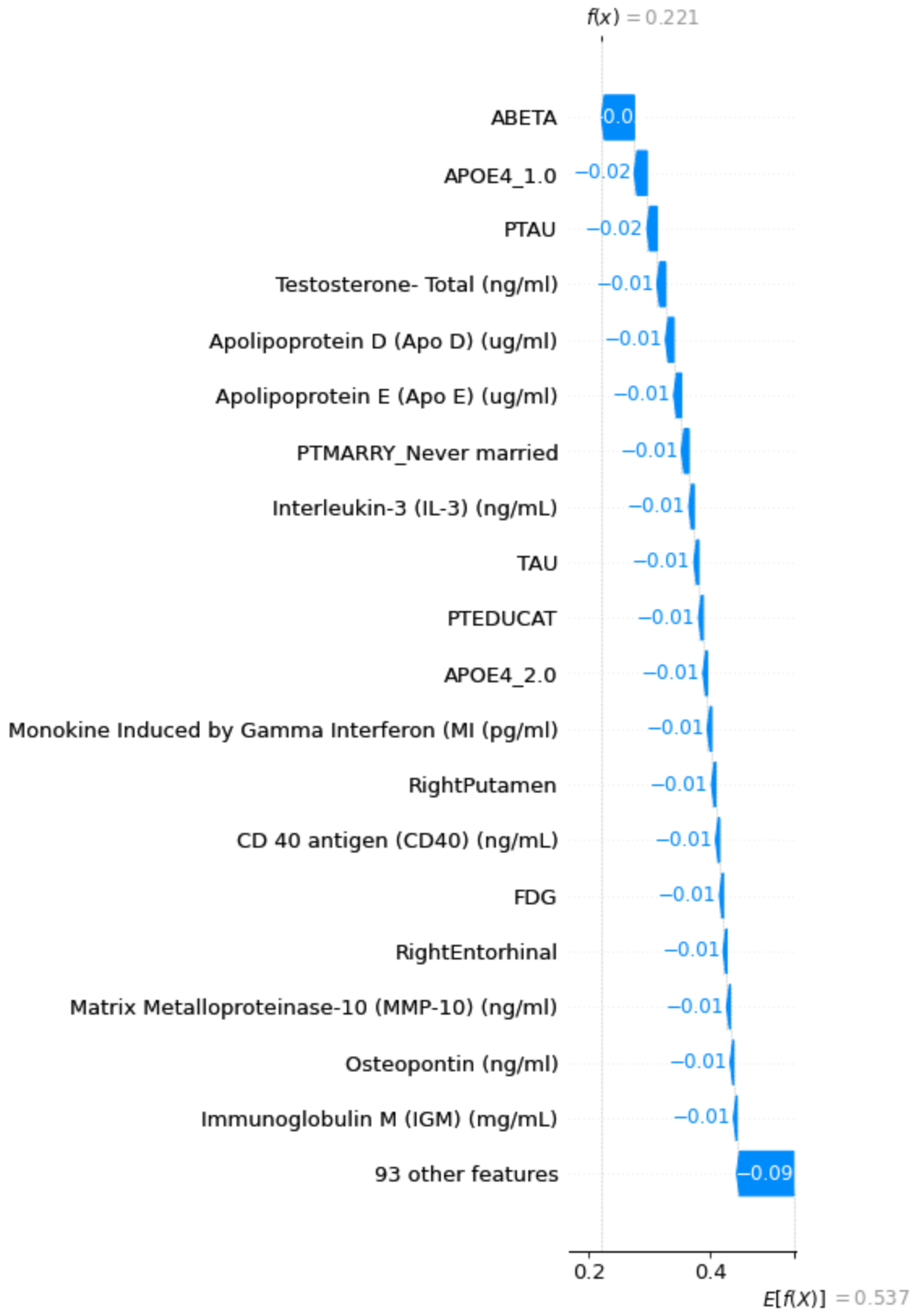

f(x) = 0.221
ABETA −0.0
APOE4_1.0 −0.02
PTAU −0.02
Testosterone- Total (ng/ml) −0.01
Apolipoprotein D (Apo D) (ug/ml) −0.01
Apolipoprotein E (Apo E) (ug/ml) −0.01
PTMARRY_Never married −0.01
Interleukin-3 (IL-3) (ng/mL) −0.01
TAU −0.01
PTEDUCAT −0.01
APOE4_2.0 −0.01
Monokine Induced by Gamma Interferon (MI (pg/ml) −0.01
RightPutamen −0.01
CD 40 antigen (CD40) (ng/mL) −0.01
FDG −0.01
RightEntorhinal −0.01
Matrix Metalloproteinase-10 (MMP-10) (ng/ml) −0.01
Osteopontin (ng/ml) −0.01
Immunoglobulin M (IGM) (mg/mL) −0.01
93 other features −0.09
0.2 0.4
E[f(X)] = 0.537

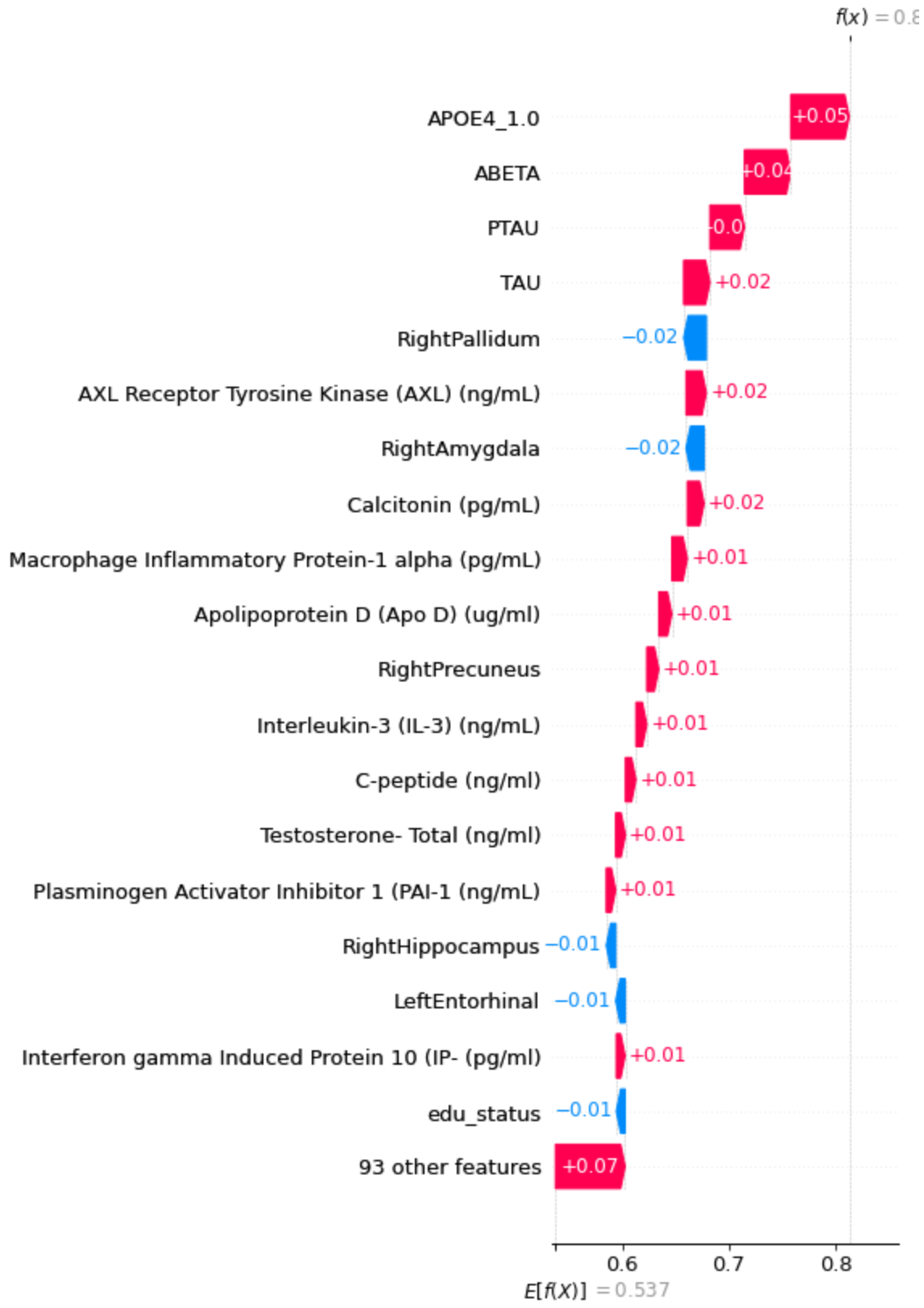

f(x) = 0.8
APOE4_1.0 +0.05
ABETA +0.04
PTAU +0.0
TAU +0.02
RightPallidum −0.02
AXL Receptor Tyrosine Kinase (AXL) (ng/mL) +0.02
RightAmygdala −0.02
Calcitonin (pg/mL) +0.02
Macrophage Inflammatory Protein-1 alpha (pg/mL) +0.01
Apolipoprotein D (Apo D) (ug/ml) +0.01
RightPrecuneus +0.01
Interleukin-3 (IL-3) (ng/mL) +0.01
C-peptide (ng/ml) +0.01
Testosterone- Total (ng/ml) +0.01
Plasminogen Activator Inhibitor 1 (PAI-1 (ng/mL) +0.01
RightHippocampus −0.01
LeftEntorhinal −0.01
Interferon gamma Induced Protein 10 (IP- (pg/ml) +0.01
edu_status −0.01
93 other features +0.07
0.6 0.7 0.8
E[f(X)] = 0.537

# Figure 8: Accuracy details for different model variants

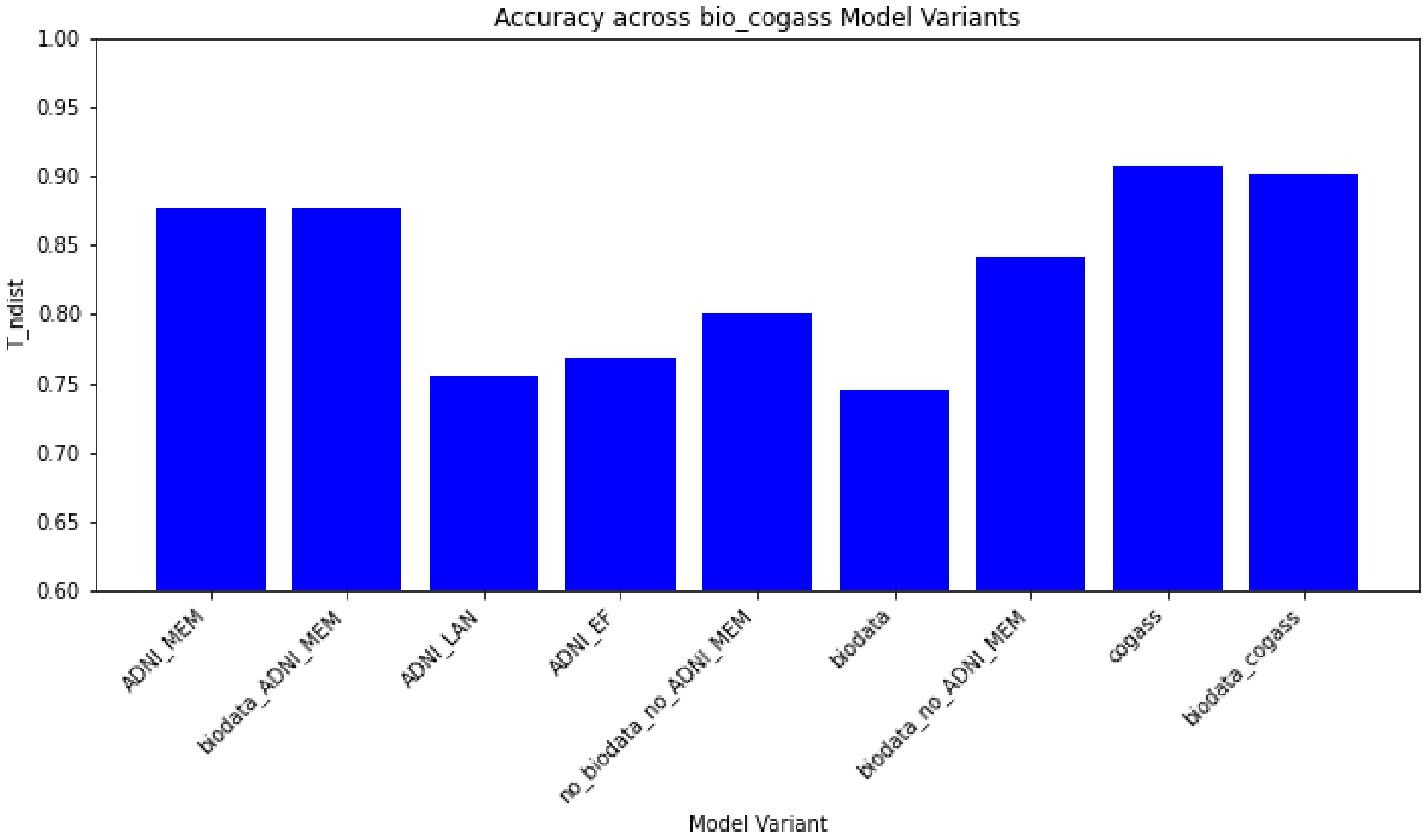

**Table 5**:

| Model Variant | accuracy_score |
| --- | --- |
| Model_ADNI_MEM | 0.877218935 |
| Model_biodata_ADNI_MEM | 0.876232742 |
| Model_ADNI_LAN | 0.754930966 |
| Model_ADNI_EF | 0.767915845 |
| Model_no_biodata_no_ADNI_MEM | 0.799967127 |
| Model_biodata | 0.745397765 |
| Model_biodata_no_ADNI_MEM | 0.840894149 |
| Model_cogass | 0.906969099 |
| Model_biodata_cogass | 0.901545036 |
| Model_biodata_cogass_RAVLT | 0.887410 |
| Model_cogass_RAVLT | 0.874096 |
| Model_RAVLT | 0.84 |

# Figure 9: Shap Analysis Waterfall plot for different model variants.

**Figure 9A: MCI**

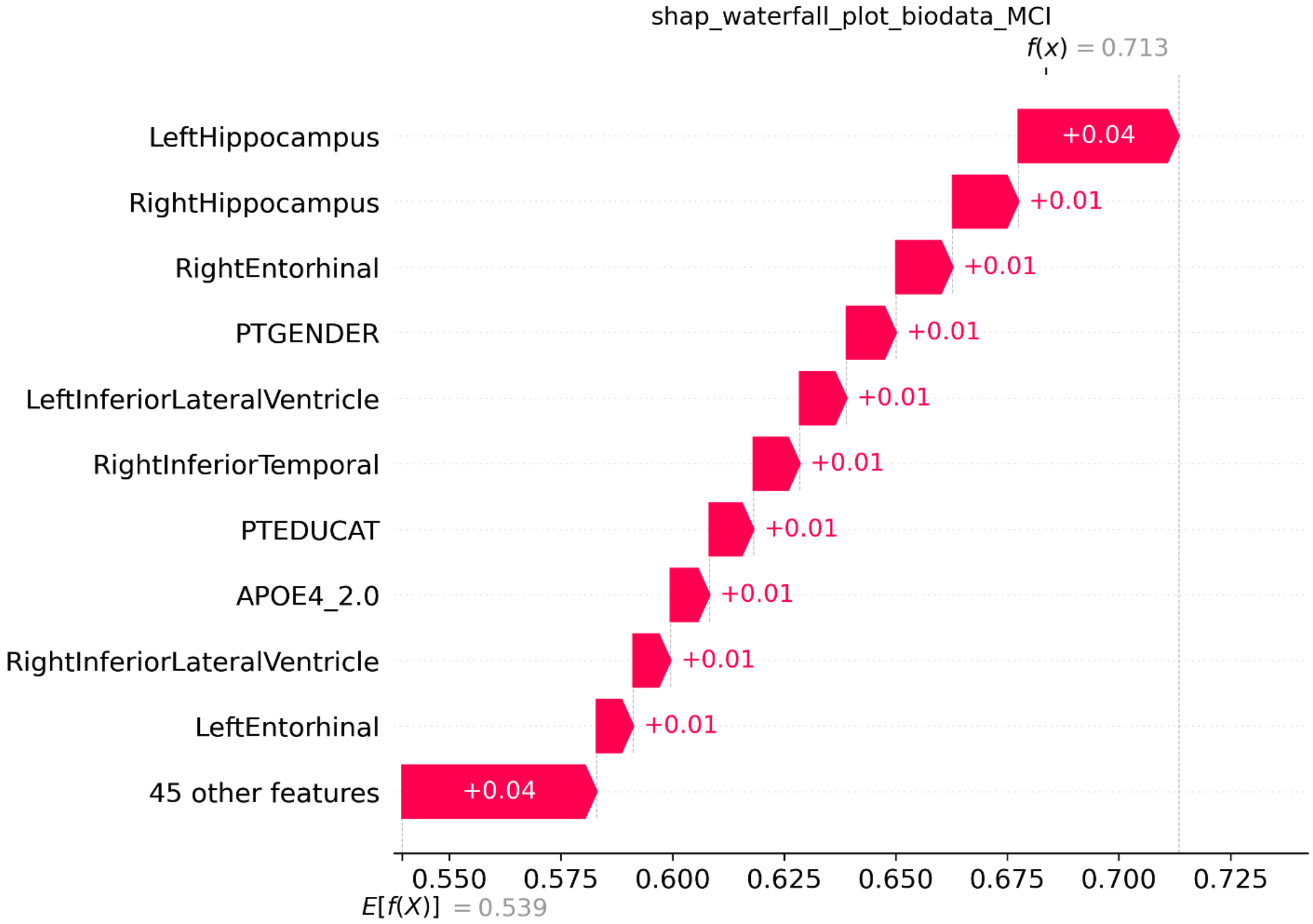

shap_waterfall_plot_biodata_MCI
$f(x) = 0.713$
LeftHippocampus +0.04
RightHippocampus +0.01
RightEntorhinal +0.01
PTGENDER +0.01
LeftInferiorLateralVentricle +0.01
RightInferiorTemporal +0.01
PTEDUCAT +0.01
APOE4_2.0 +0.01
RightInferiorLateralVentricle +0.01
LeftEntorhinal +0.01
45 other features +0.04
0.550 0.575 0.600 0.625 0.650 0.675 0.700 0.725
$E[f(X)] = 0.539$

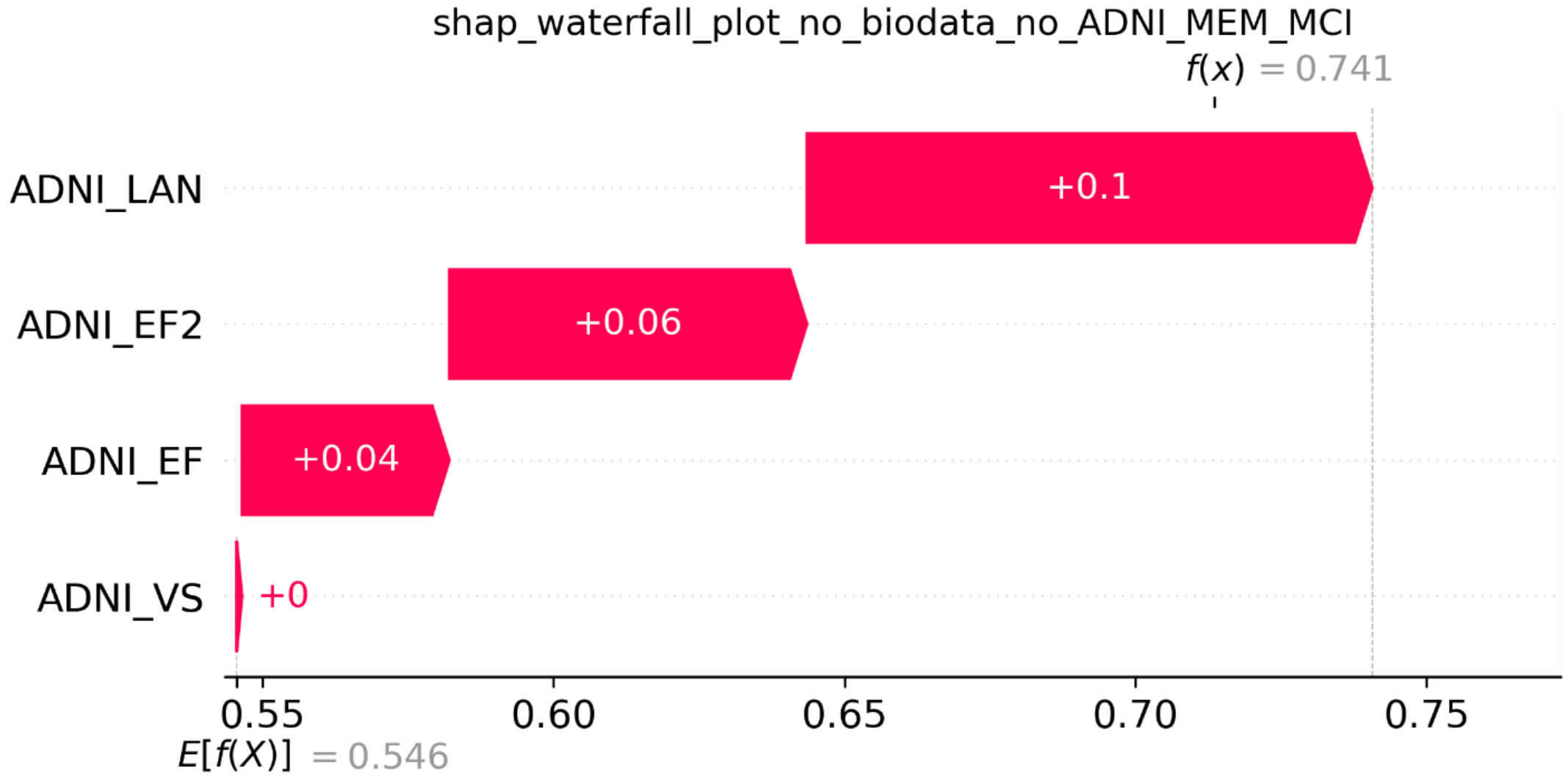

shap_waterfall_plot_no_biodata_no_ADNI_MEM_MCI
$f(x) = 0.741$
ADNI_LAN +0.1
ADNI_EF2 +0.06
ADNI_EF +0.04
ADNI_VS +0
0.55 0.60 0.65 0.70 0.75
$E[f(X)] = 0.546$

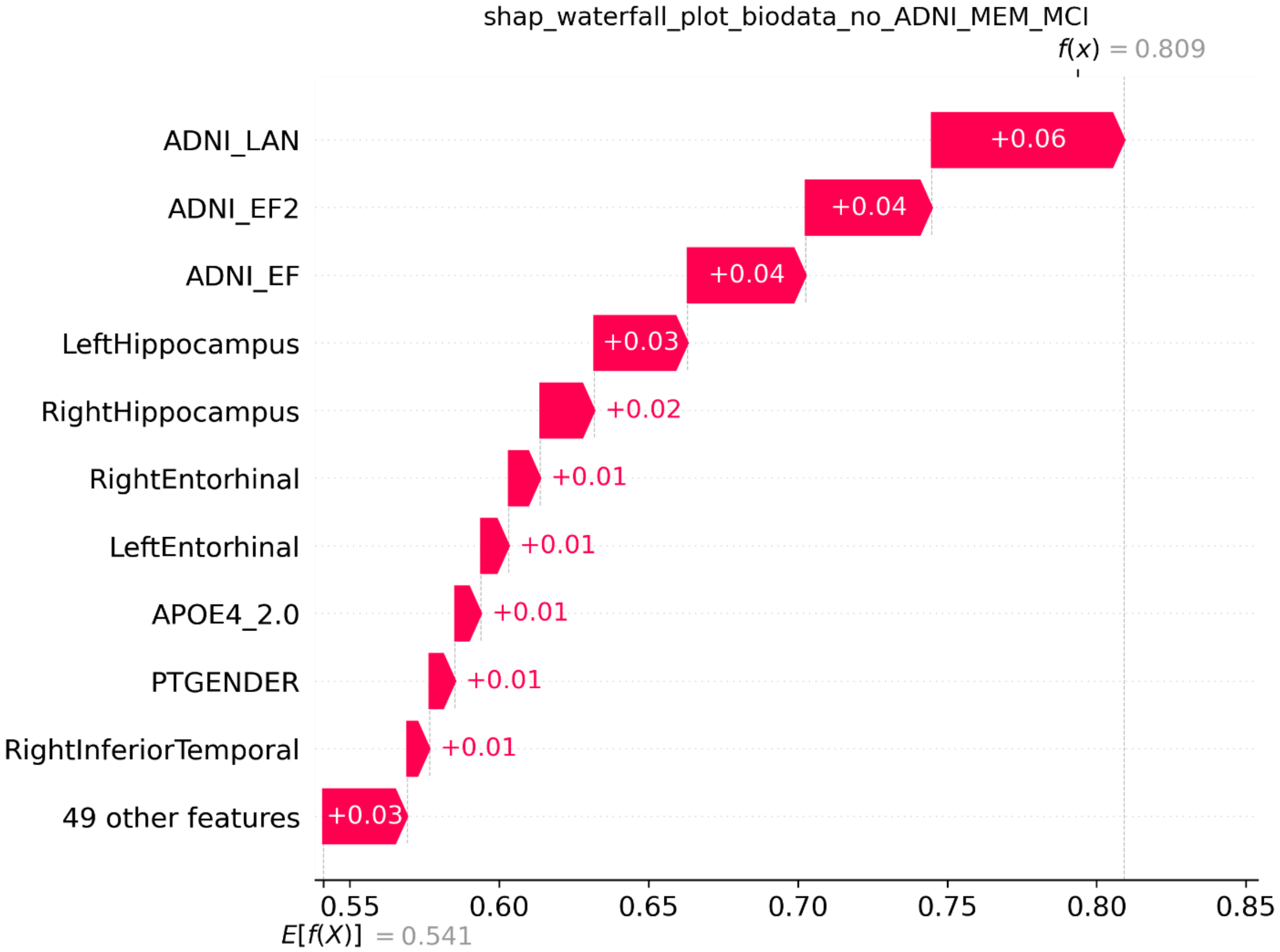

shap_waterfall_plot_biodata_no_ADNI_MEM_MCI
$f(x)$ = 0.809
ADNI_LAN +0.06
ADNI_EF2 +0.04
ADNI_EF +0.04
LeftHippocampus +0.03
RightHippocampus +0.02
RightEntorhinal +0.01
LeftEntorhinal +0.01
APOE4_2.0 +0.01
PTGENDER +0.01
RightInferiorTemporal +0.01
49 other features +0.03
0.55 0.60 0.65 0.70 0.75 0.80 0.85
$E[f(X)]$ = 0.541

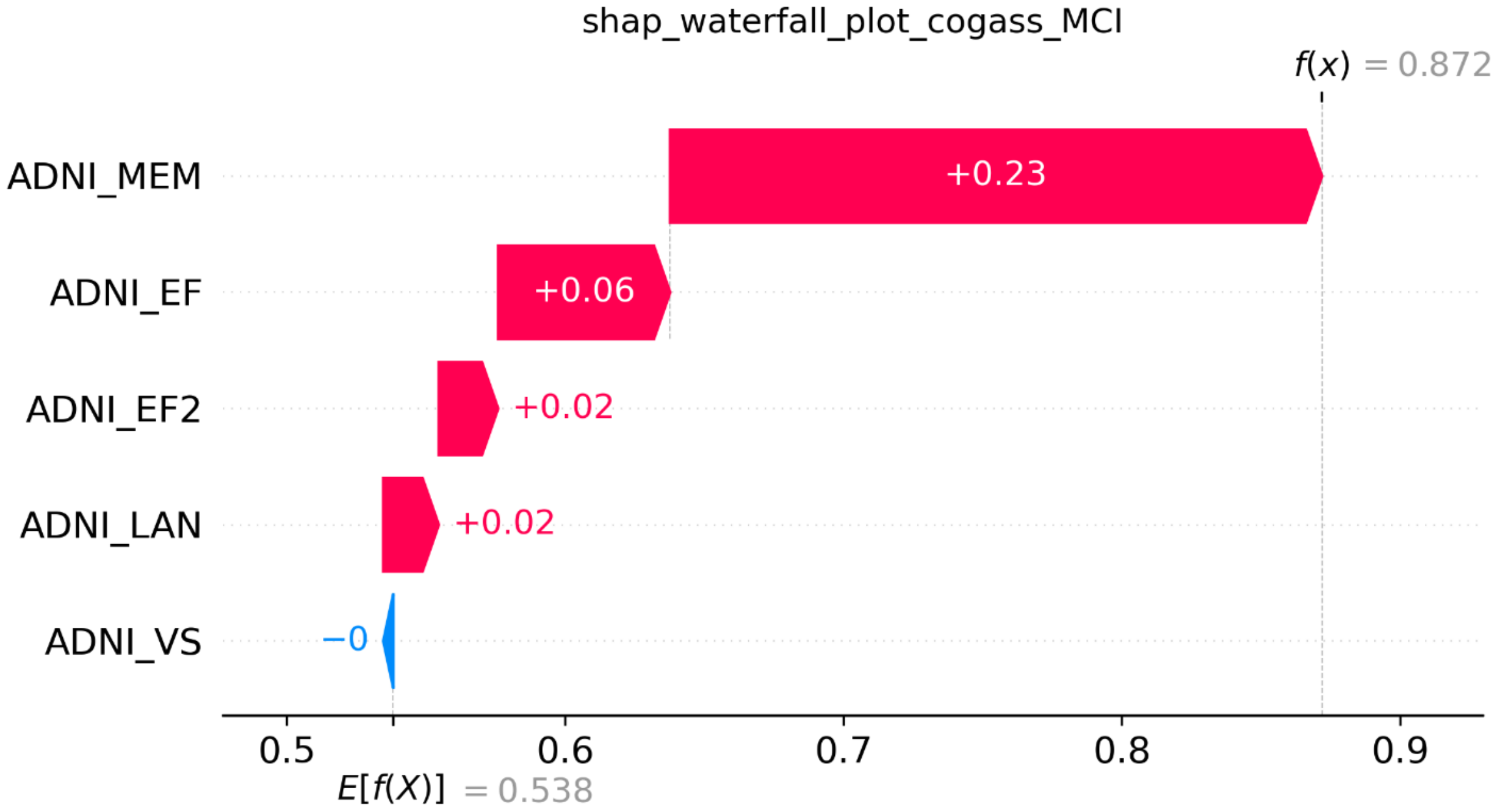

shap_waterfall_plot_cogass_MCI
$f(x)$ = 0.872
ADNI_MEM +0.23
ADNI_EF +0.06
ADNI_EF2 +0.02
ADNI_LAN +0.02
ADNI_VS −0
0.5 0.6 0.7 0.8 0.9
$E[f(X)]$ = 0.538

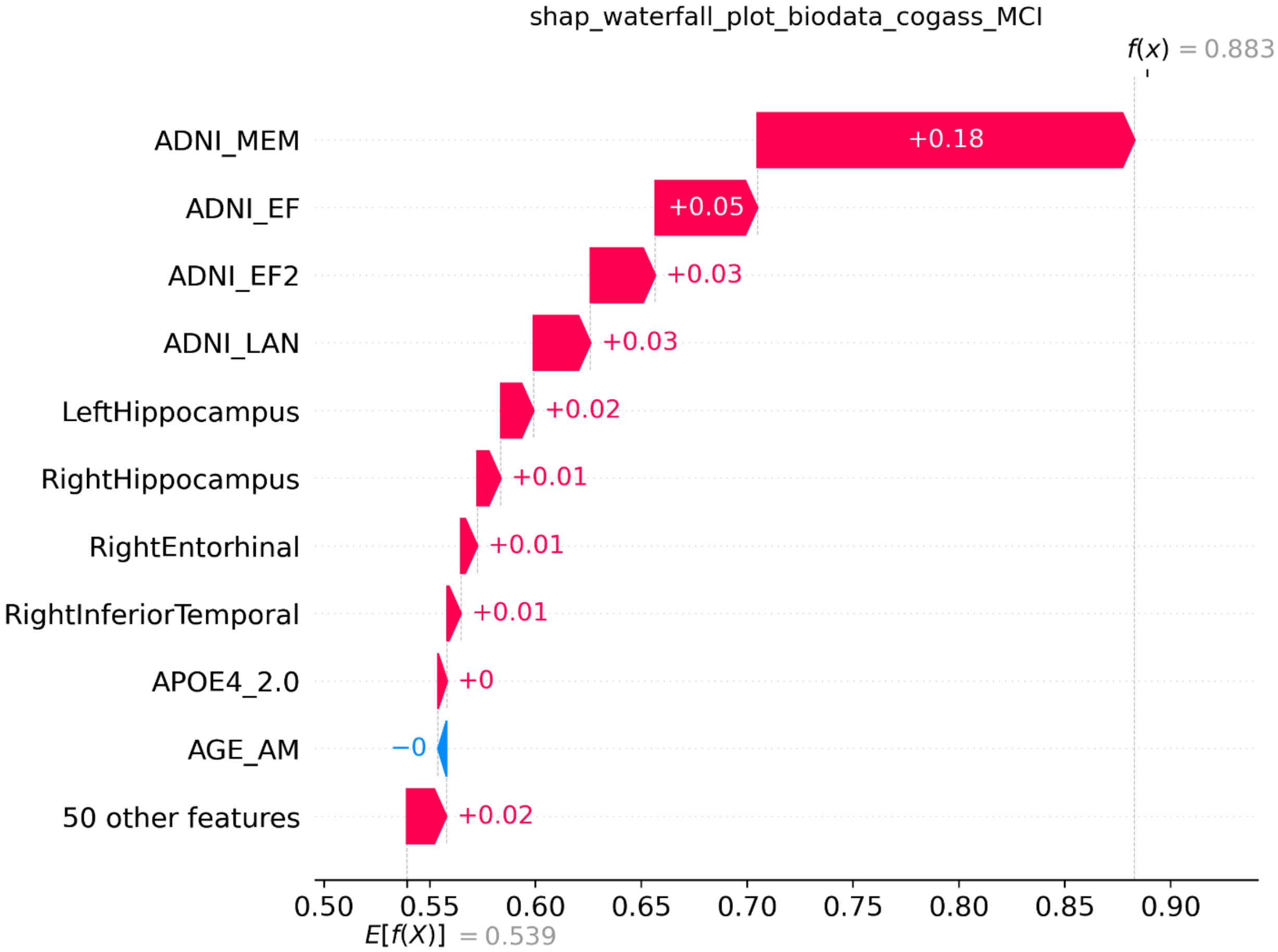

shap_waterfall_plot_biodata_cogass_MCI
$f(x)$ = 0.883
ADNI_MEM +0.18
ADNI_EF +0.05
ADNI_EF2 +0.03
ADNI_LAN +0.03
LeftHippocampus +0.02
RightHippocampus +0.01
RightEntorhinal +0.01
RightInferiorTemporal +0.01
APOE4_2.0 +0
AGE_AM −0
50 other features +0.02
0.50 0.55 0.60 0.65 0.70 0.75 0.80 0.85 0.90
$E[f(X)]$ = 0.539

**Figure 9B: CN**

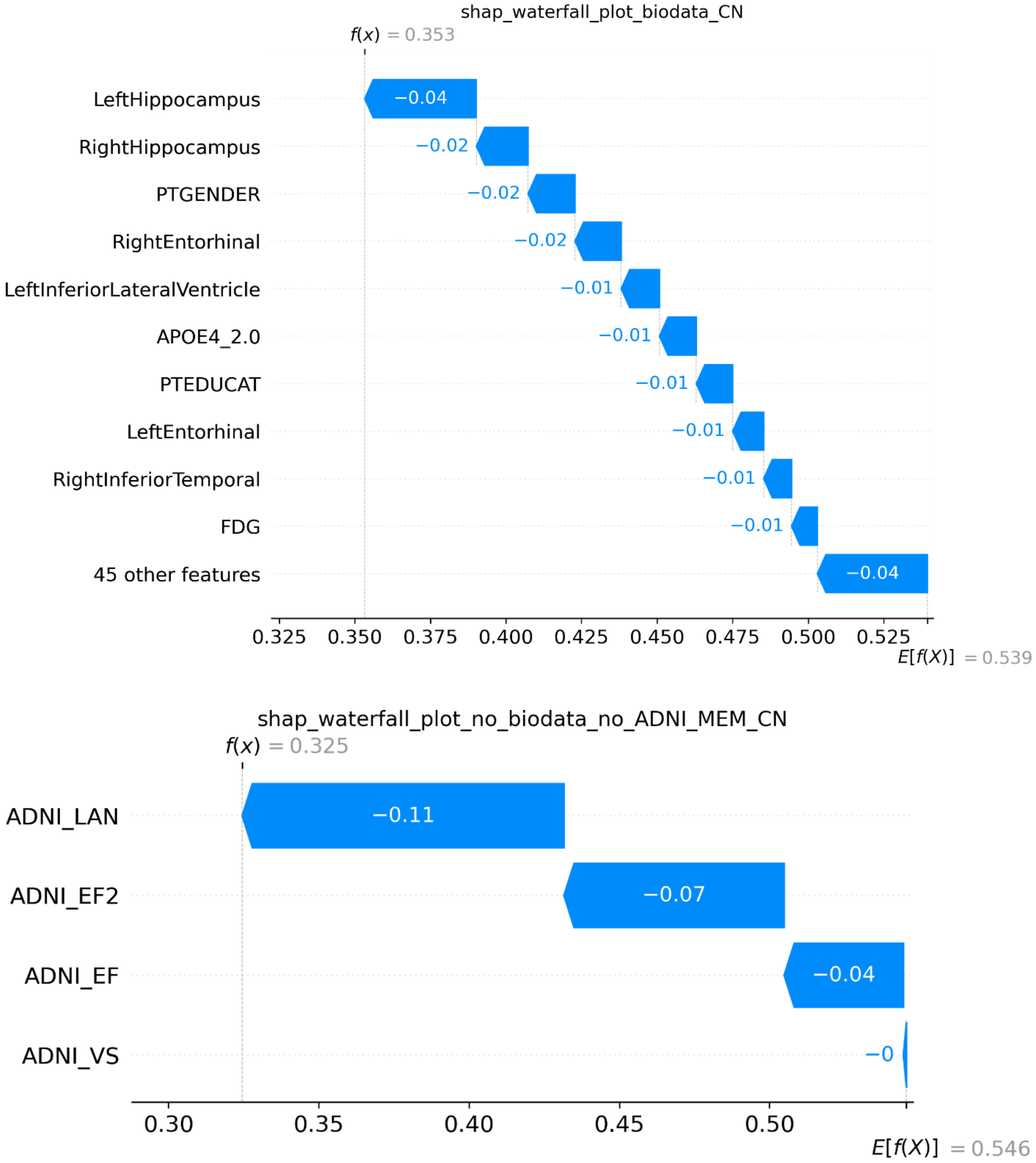

shap_waterfall_plot_biodata_CN
$f(x)$ = 0.353
LeftHippocampus −0.04
RightHippocampus −0.02
PTGENDER −0.02
RightEntorhinal −0.02
LeftInferiorLateralVentricle −0.01
APOE4_2.0 −0.01
PTEDUCAT −0.01
LeftEntorhinal −0.01
RightInferiorTemporal −0.01
FDG −0.01
45 other features −0.04
0.325 0.350 0.375 0.400 0.425 0.450 0.475 0.500 0.525
$E[f(X)]$ = 0.539
shap_waterfall_plot_no_biodata_no_ADNI_MEM_CN
$f(x)$ = 0.325
ADNI_LAN −0.11
ADNI_EF2 −0.07
ADNI_EF −0.04
ADNI_VS −0
0.30 0.35 0.40 0.45 0.50
$E[f(X)]$ = 0.546

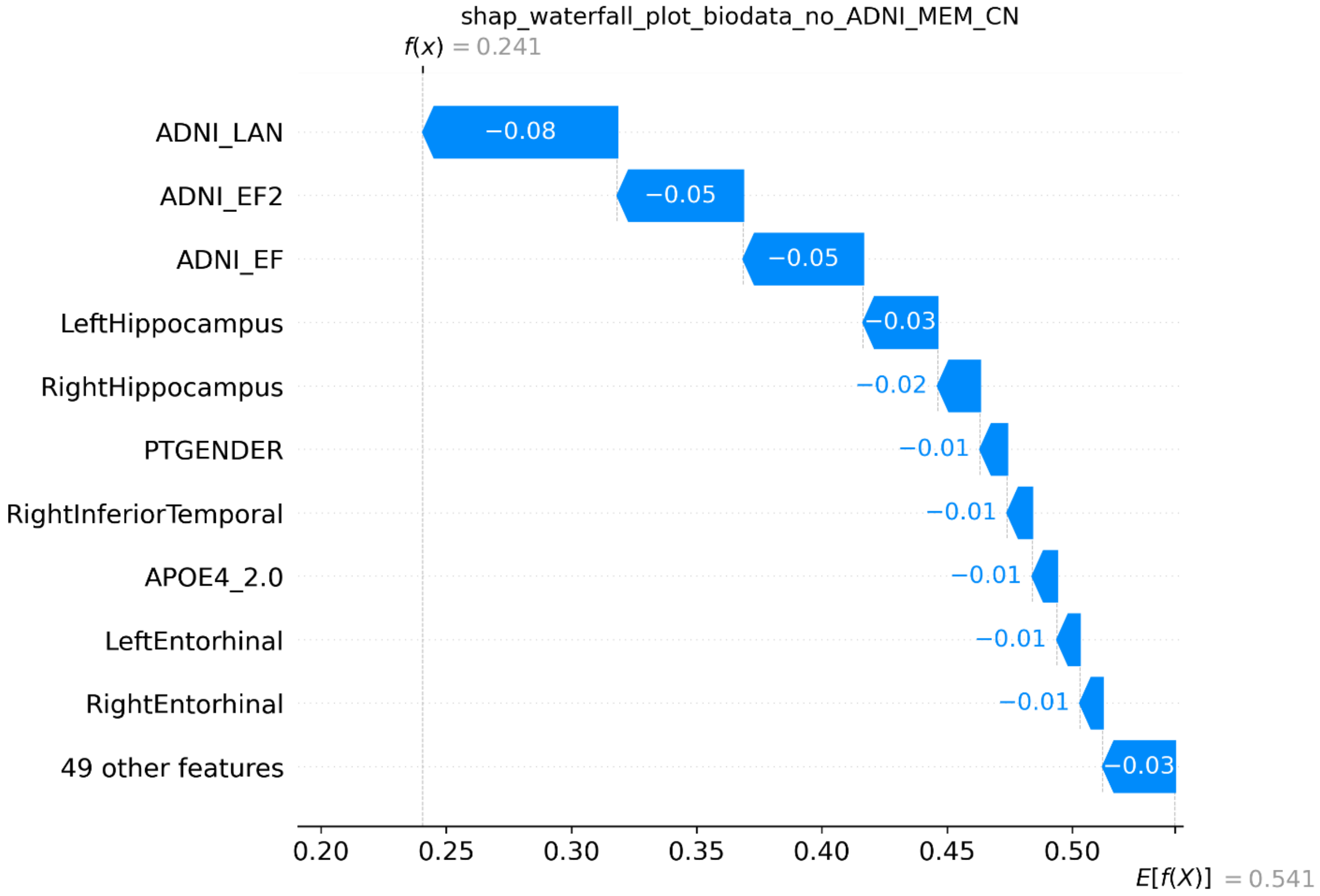

shap_waterfall_plot_biodata_no_ADNI_MEM_CN
$f(x)$ = 0.241
ADNI_LAN −0.08
ADNI_EF2 −0.05
ADNI_EF −0.05
LeftHippocampus −0.03
RightHippocampus −0.02
PTGENDER −0.01
RightInferiorTemporal −0.01
APOE4_2.0 −0.01
LeftEntorhinal −0.01
RightEntorhinal −0.01
49 other features −0.03
0.20 0.25 0.30 0.35 0.40 0.45 0.50
$E[f(X)]$ = 0.541

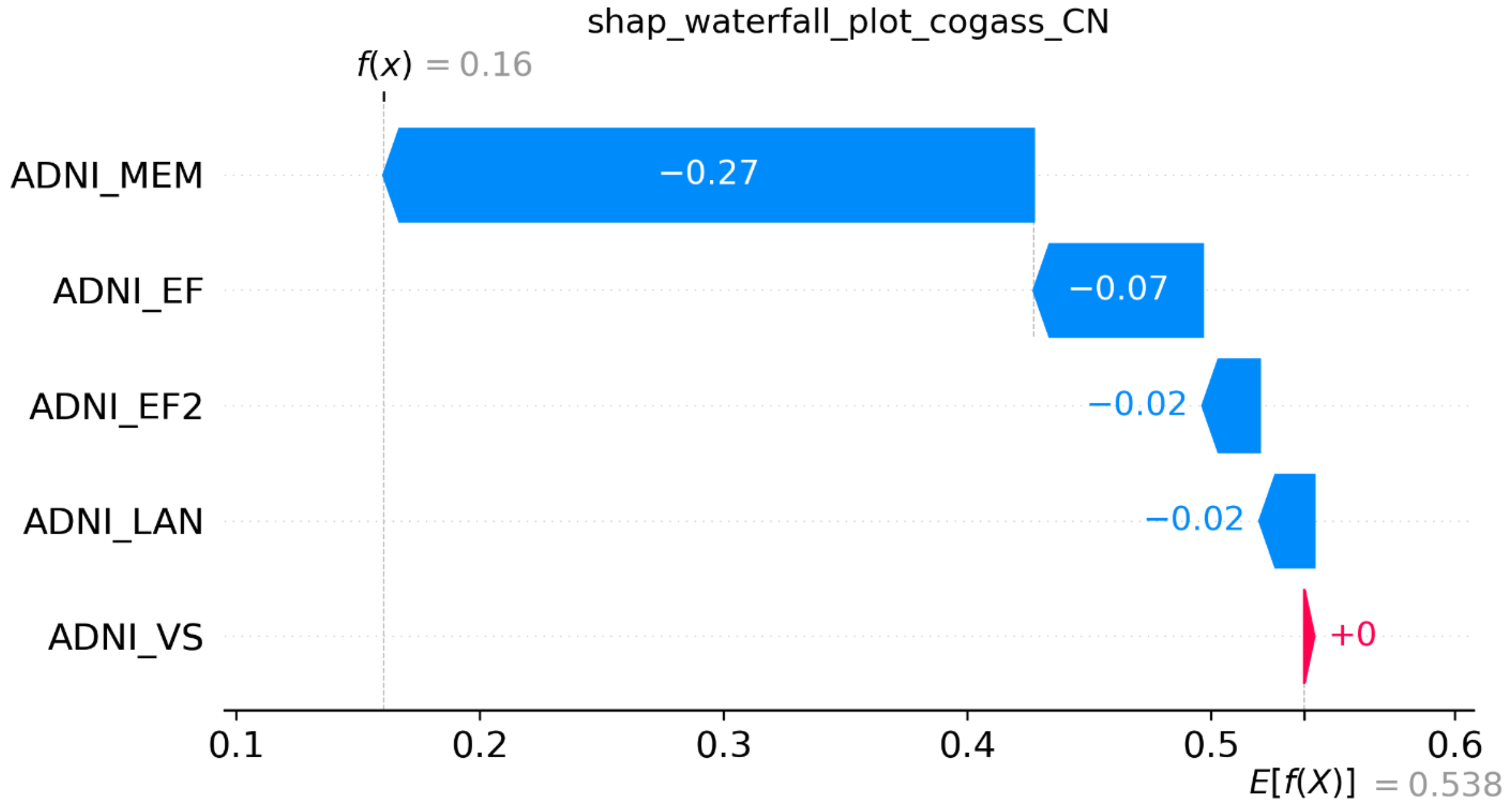

shap_waterfall_plot_cogass_CN
$f(x)$ = 0.16
ADNI_MEM −0.27
ADNI_EF −0.07
ADNI_EF2 −0.02
ADNI_LAN −0.02
ADNI_VS +0
0.1 0.2 0.3 0.4 0.5 0.6
$E[f(X)]$ = 0.538

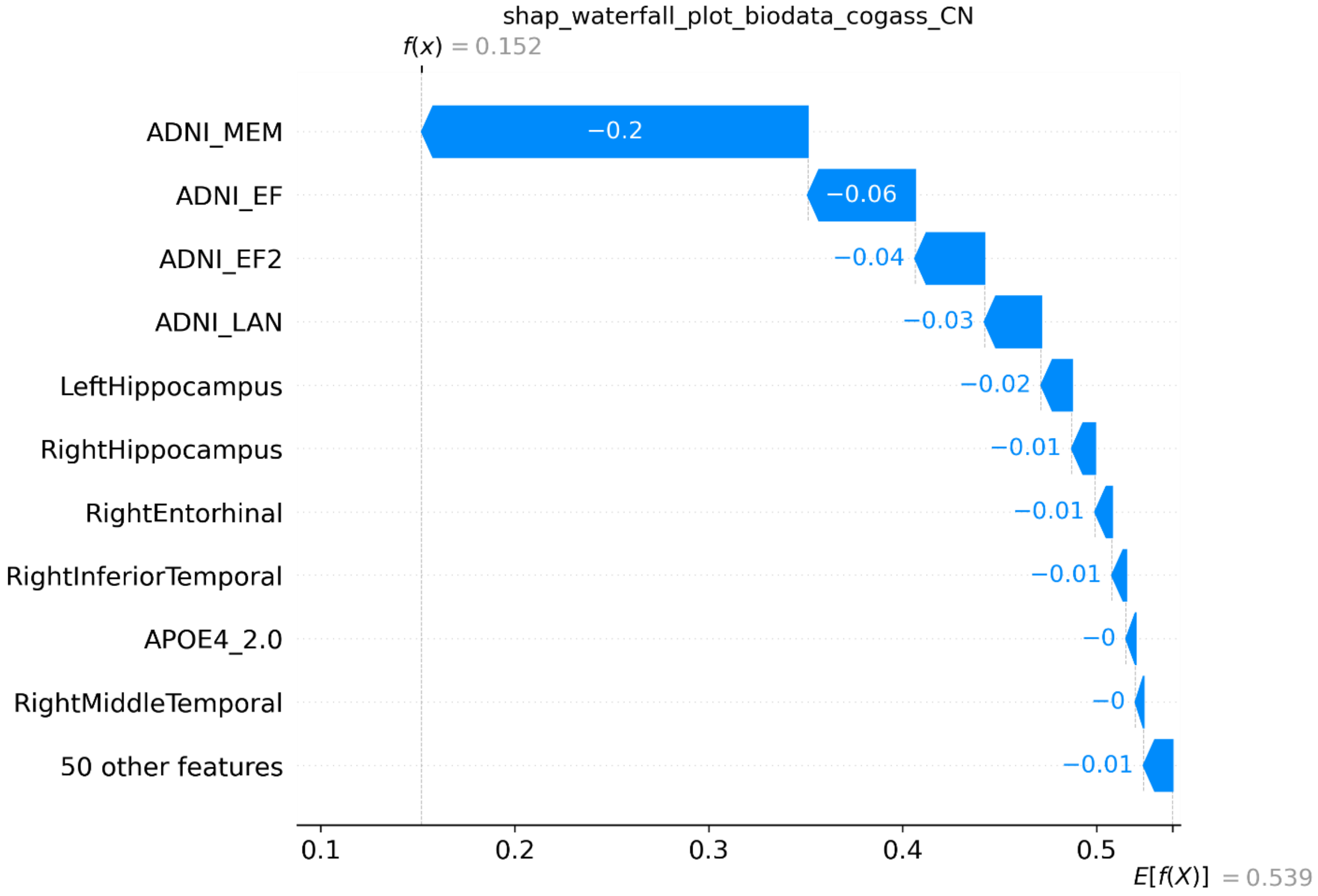

Figure 10: Models prediction show strong bias towards input feature used for training

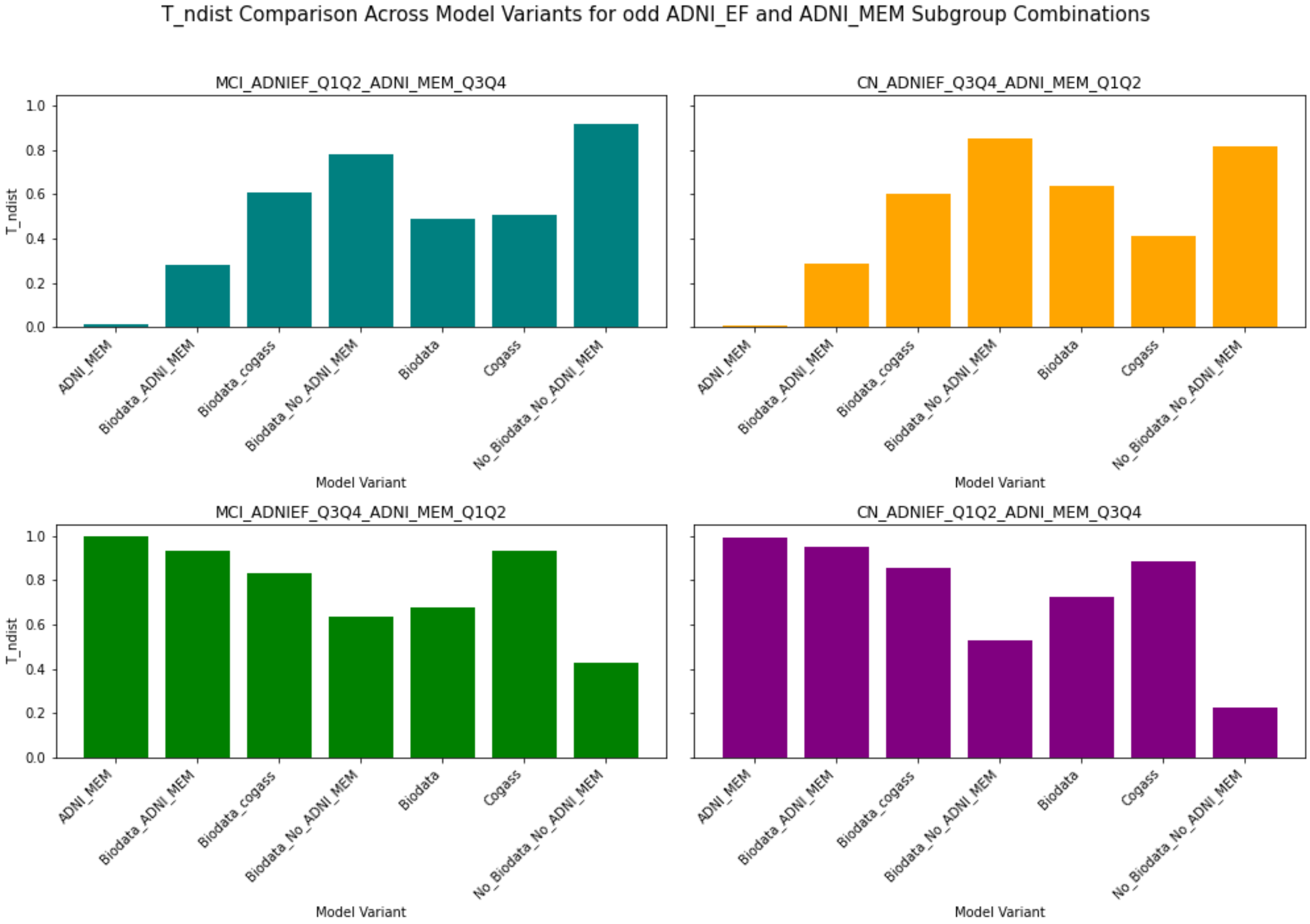

# Figure 11

**Figure 11A: Shap Waterfall plots for subgroups with Odd combinations in Cognitive Assessments**

11A-1: Cogass

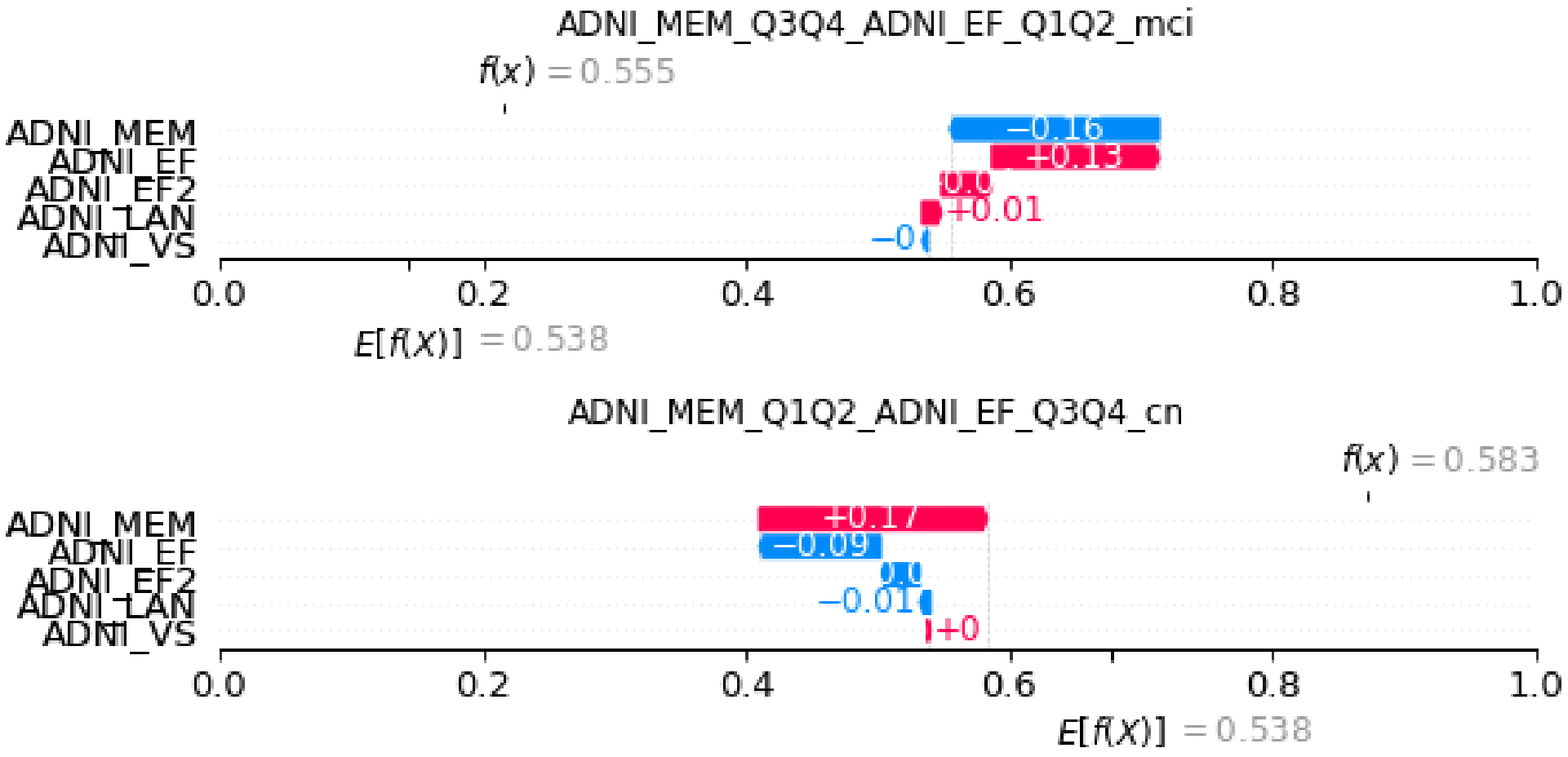

11A-2: Biodata

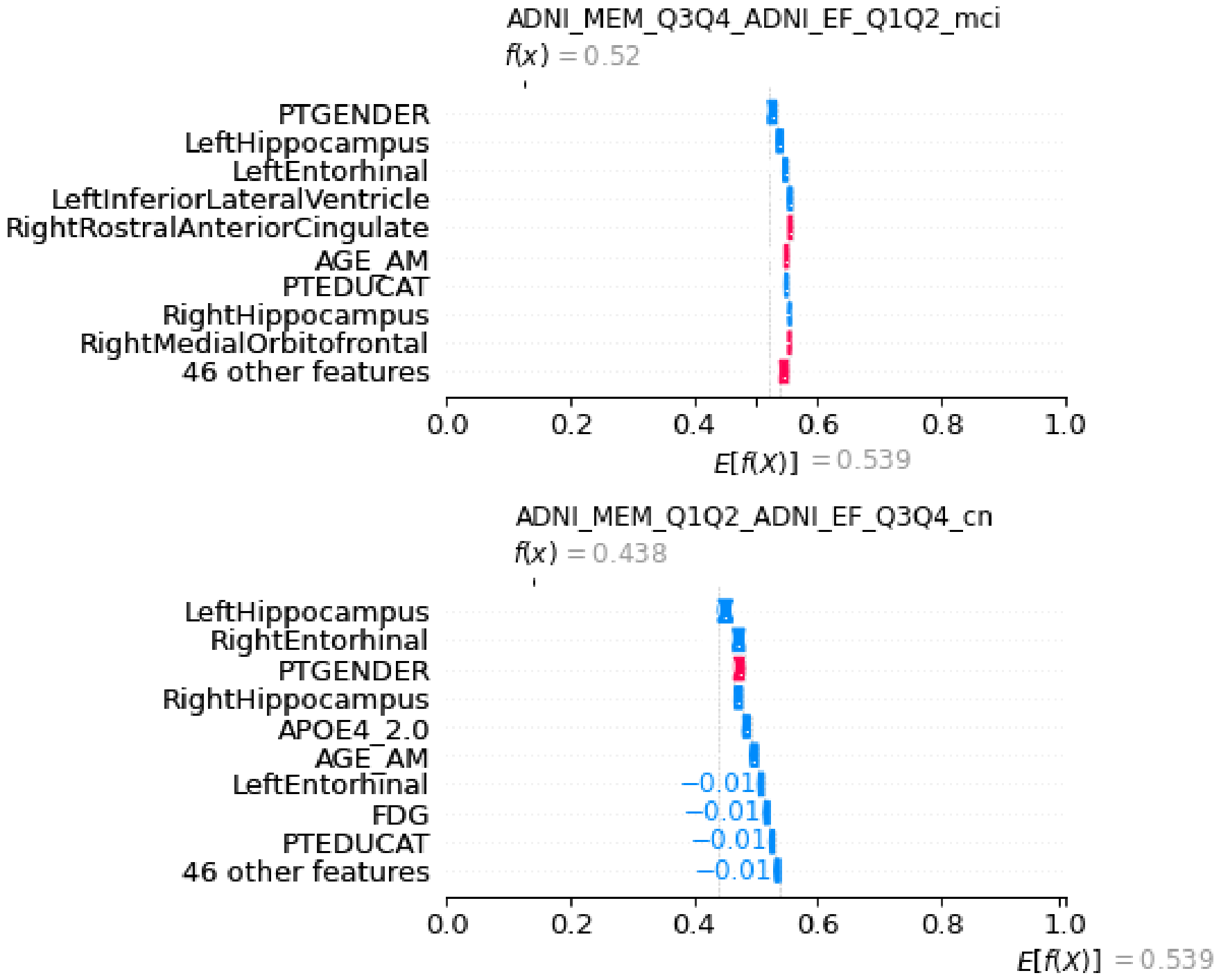

11A-3: Biodata_Cogass

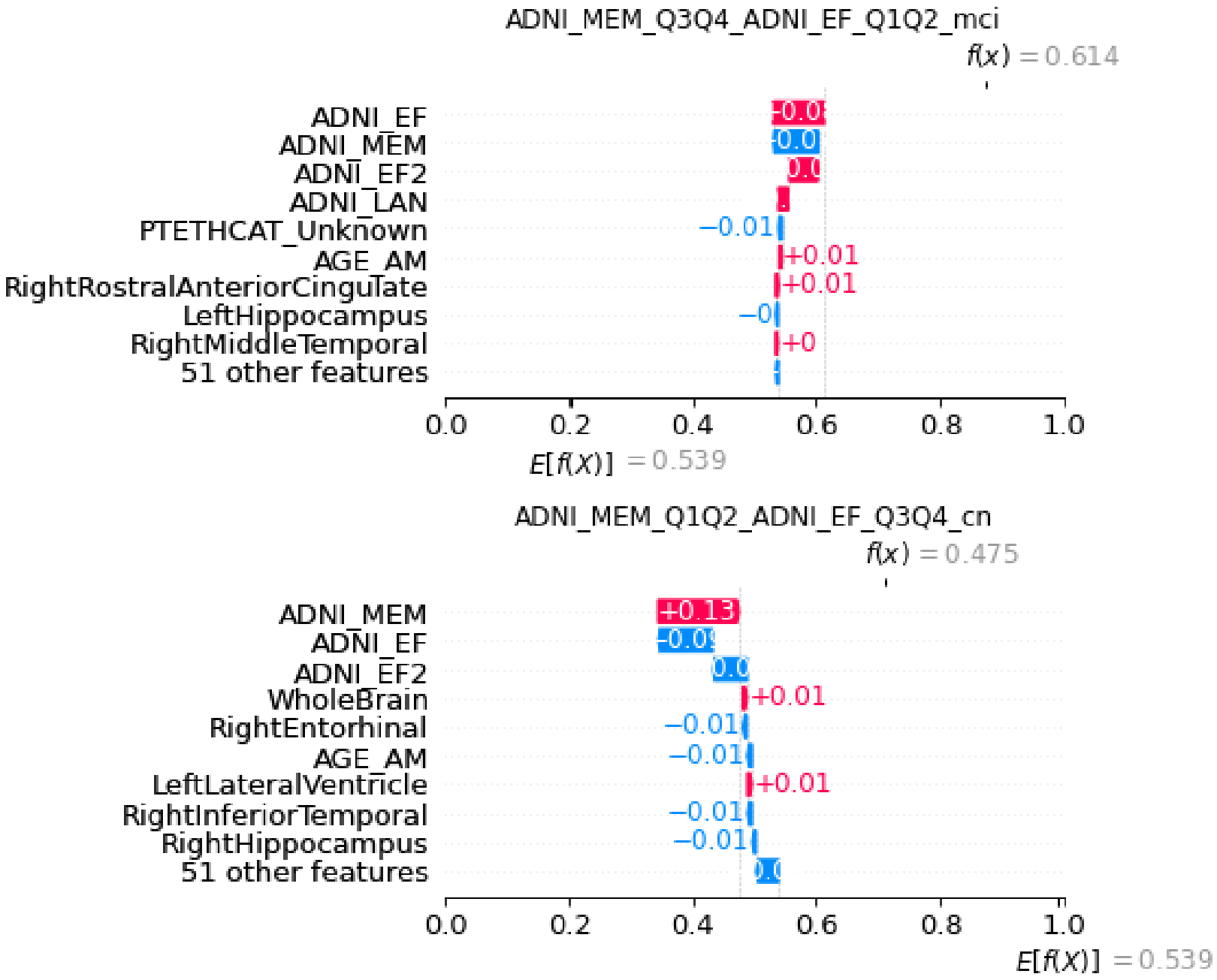

**Figure 11B: Shap Waterfall plots for subgroups with rare combinations in Cognitive Assessments and diagnosis**:

11B-1: Cogass

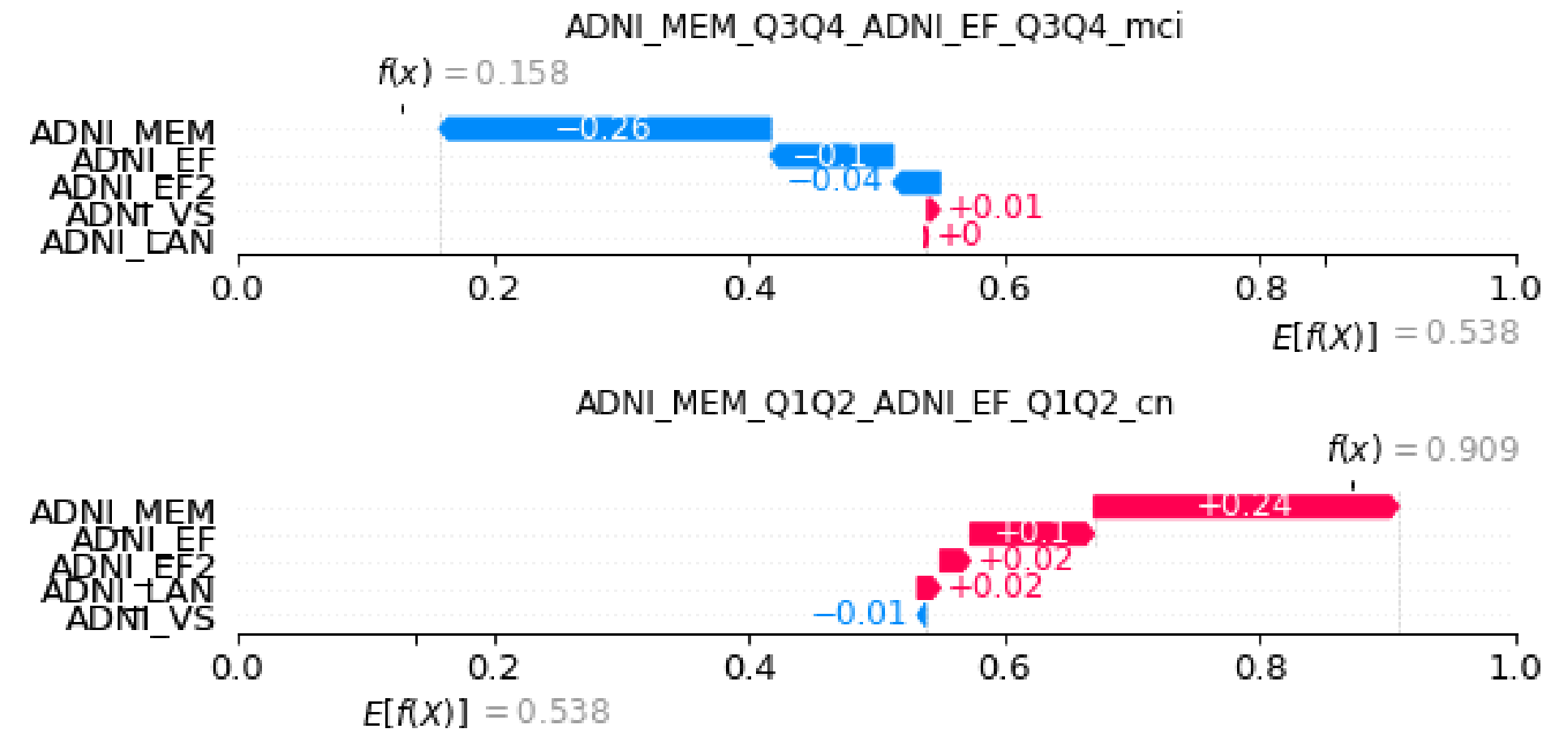

11B-2: Biodata_Cogass

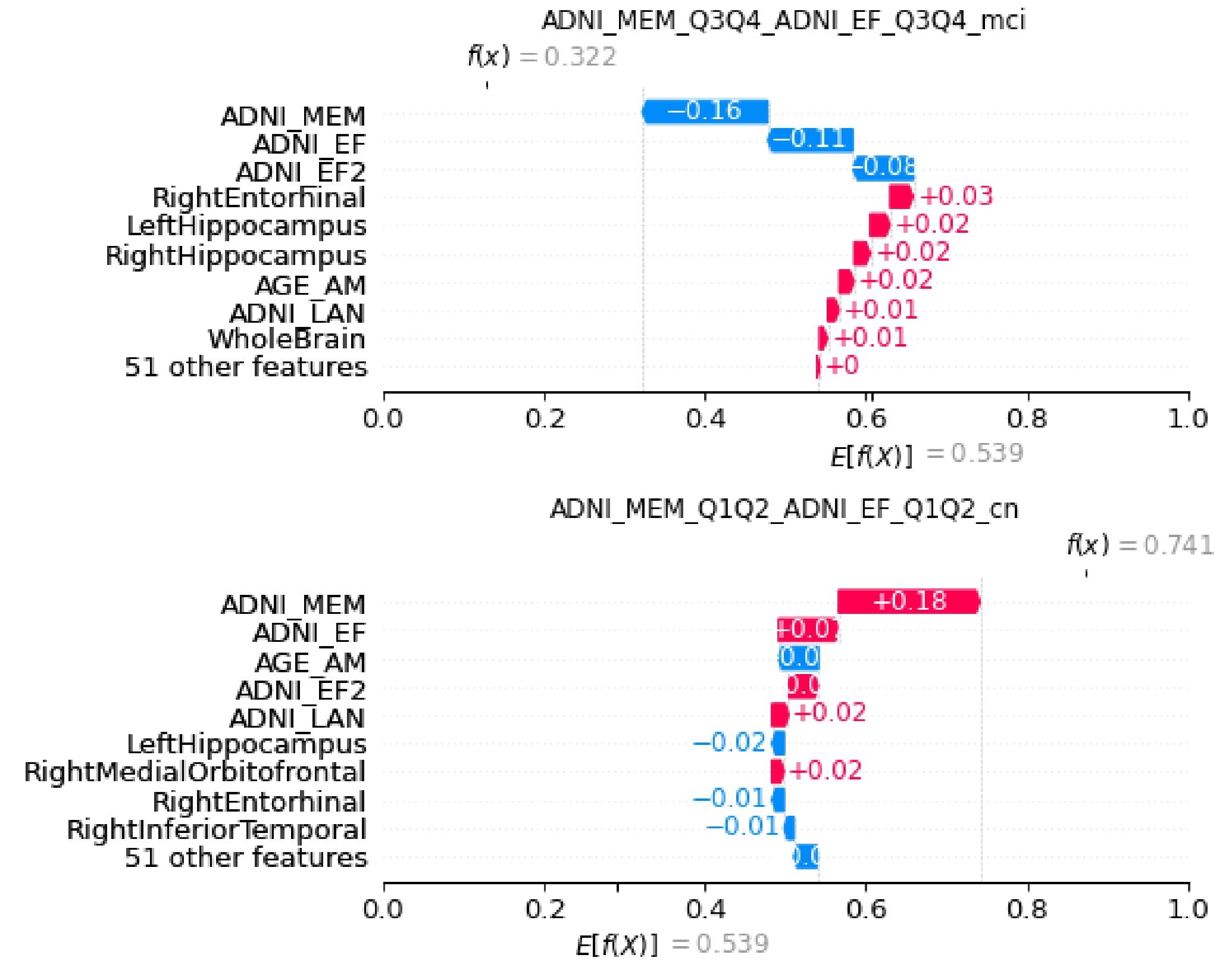

11B-3: Biodata

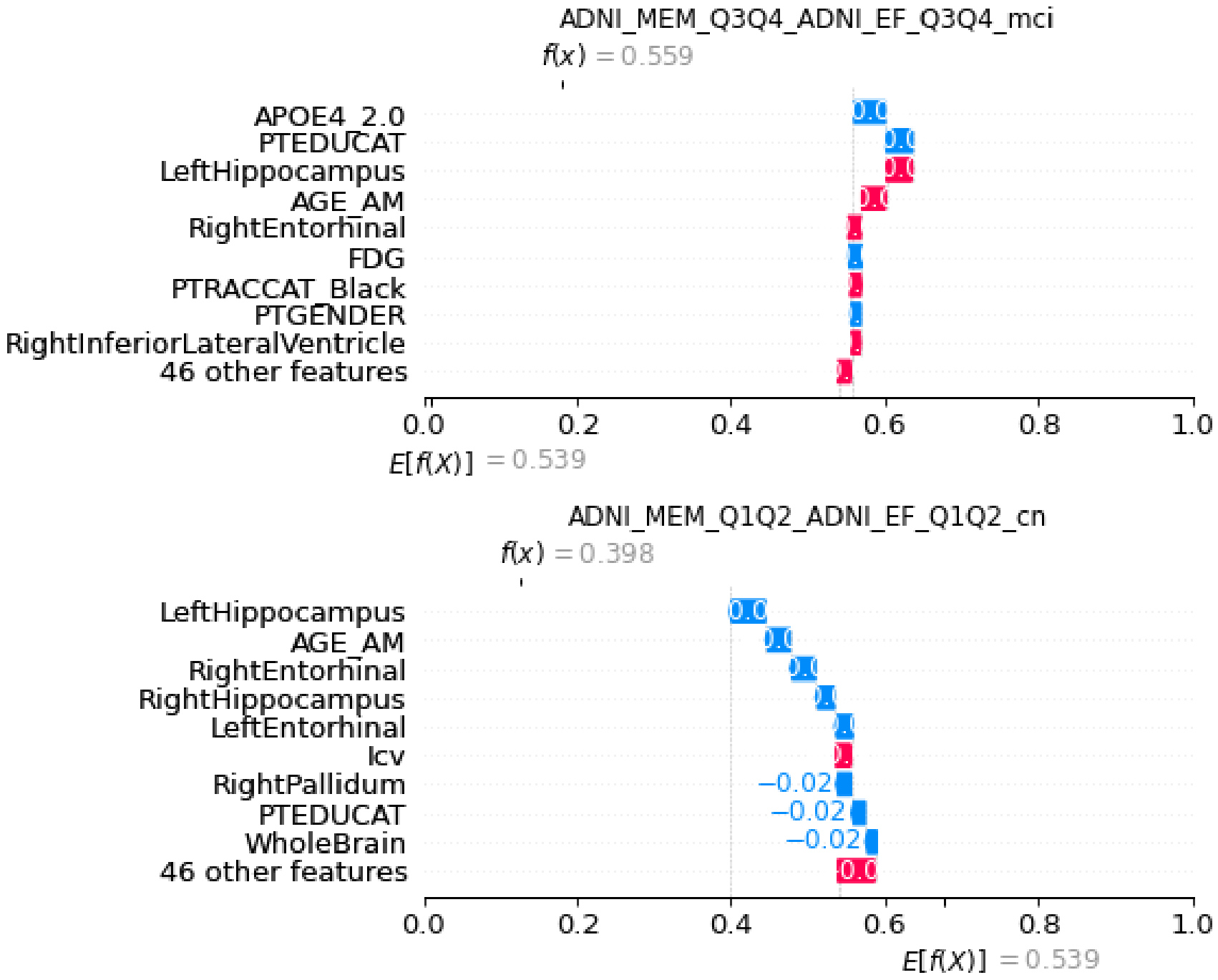

# Figure 12: Shap Waterfall plots for Models trained with Input features that excludes ADNI_MEM and includes RAVLT

## Figure 12A: Cognitive Assessments Only

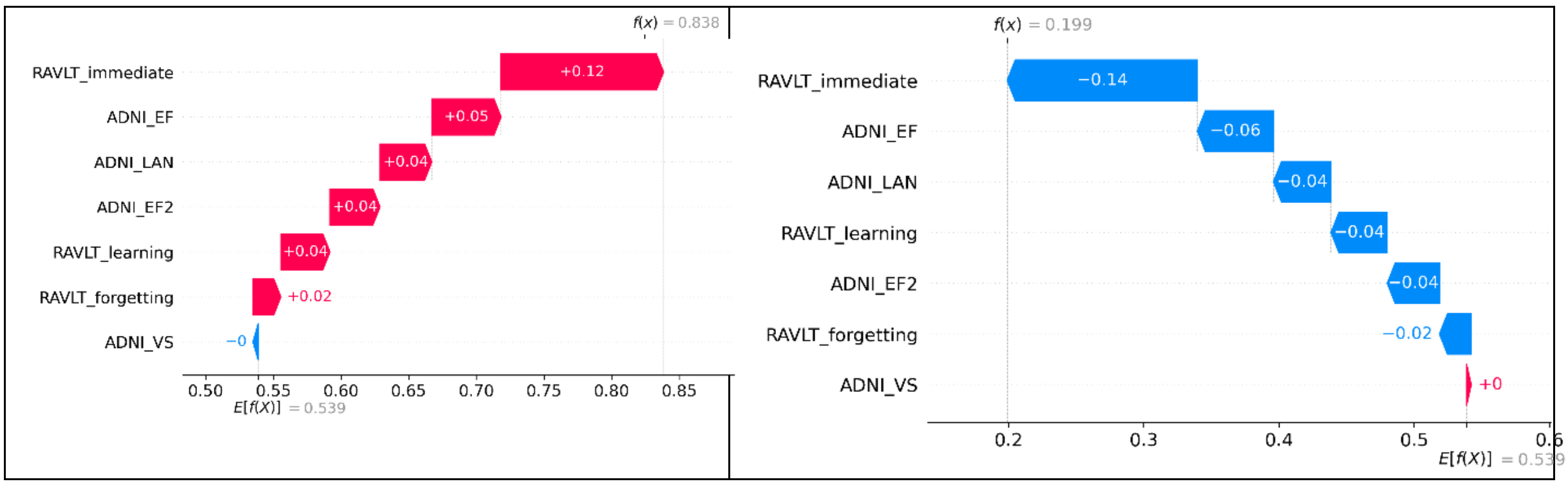

## Figure 12B: Biological data with Cognitive Assessments

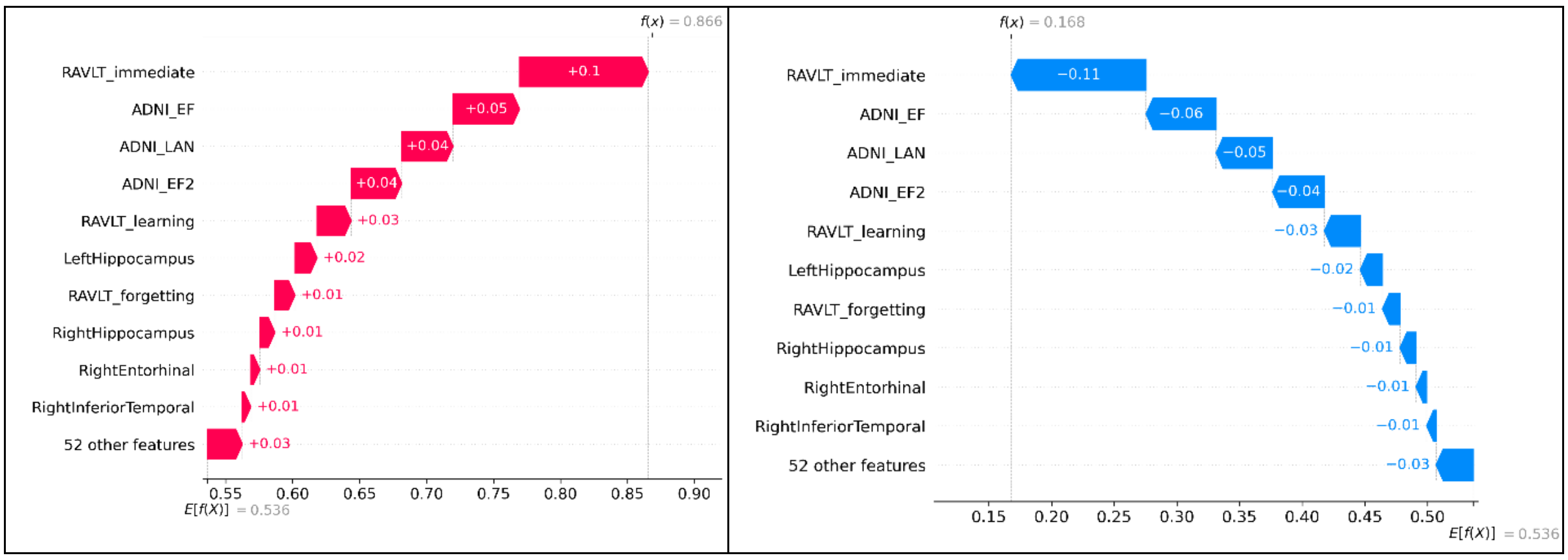

# Figure 13: Importance of Biological data over cognitive assessments.

## Figure 13 captions

Figure 13A: Model probability predictions alignment with true MCI prevalence with respect to Ravlt_immediate score distrbution

<table>
<tr><td>Model trained with biodata + cognitive data</td><td>Model trained with biodata</td></tr>
<tr><td>

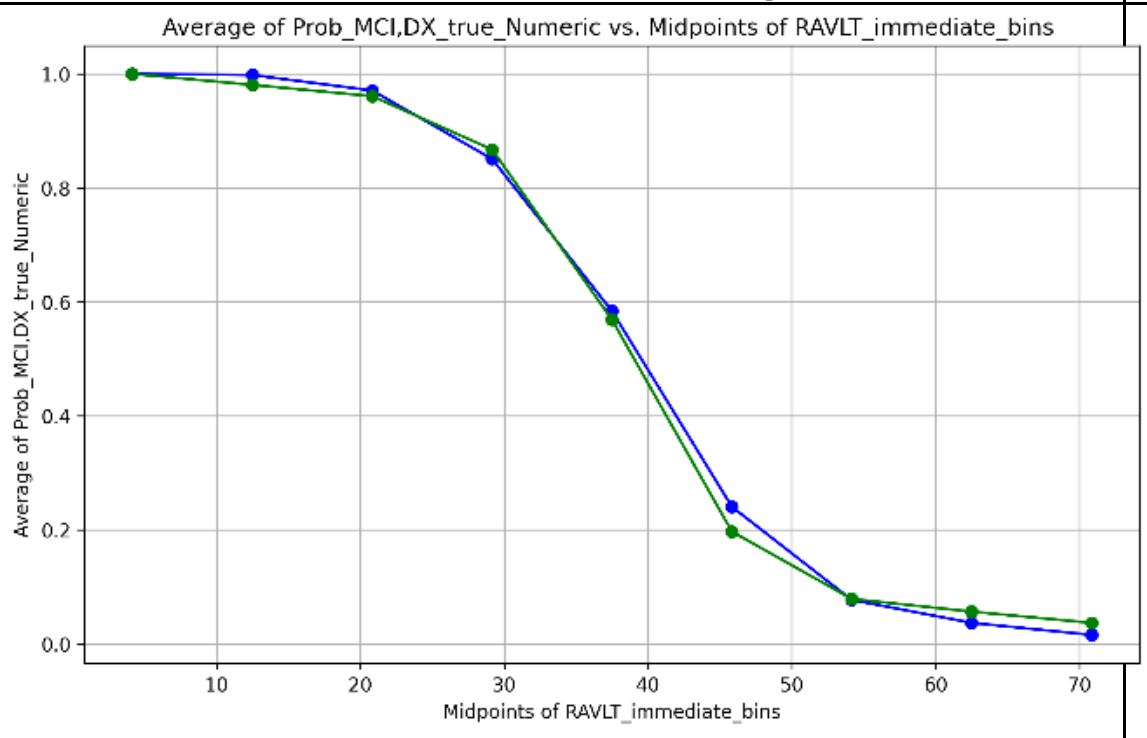

</td><td>

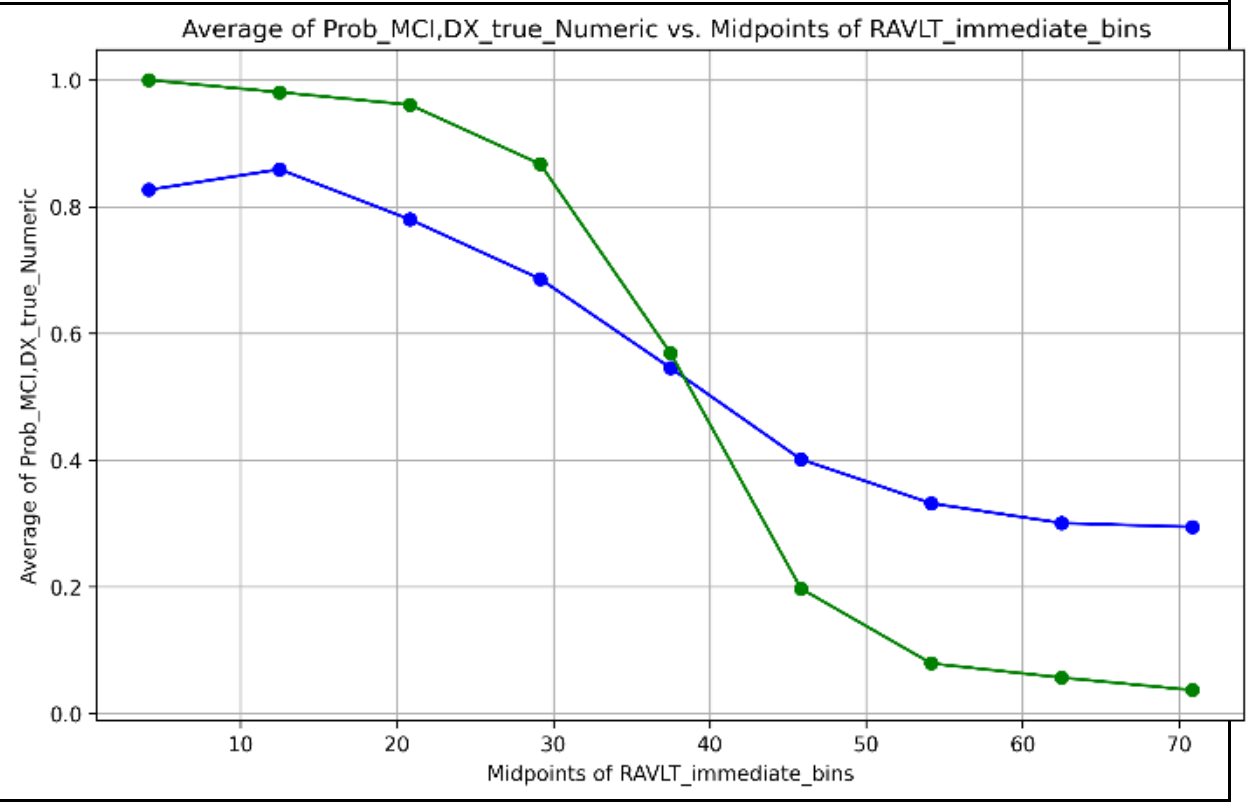

</td></tr>
</table>

Figure 13B: Shap Waterfall plots for models trained with biological data alone and samples that are within high intermediate (42 to 50) and low intermediate RAVLT_immediate_scores (25 to 32).

<table>
<tr><td>Average shap values of input feaures for Samples with RAVLT_immediate_score: 25 to 32</td><td>Average shap values of input feaures for Samples with RAVLT_immediate_score: 42 to 50</td></tr>
<tr><td>

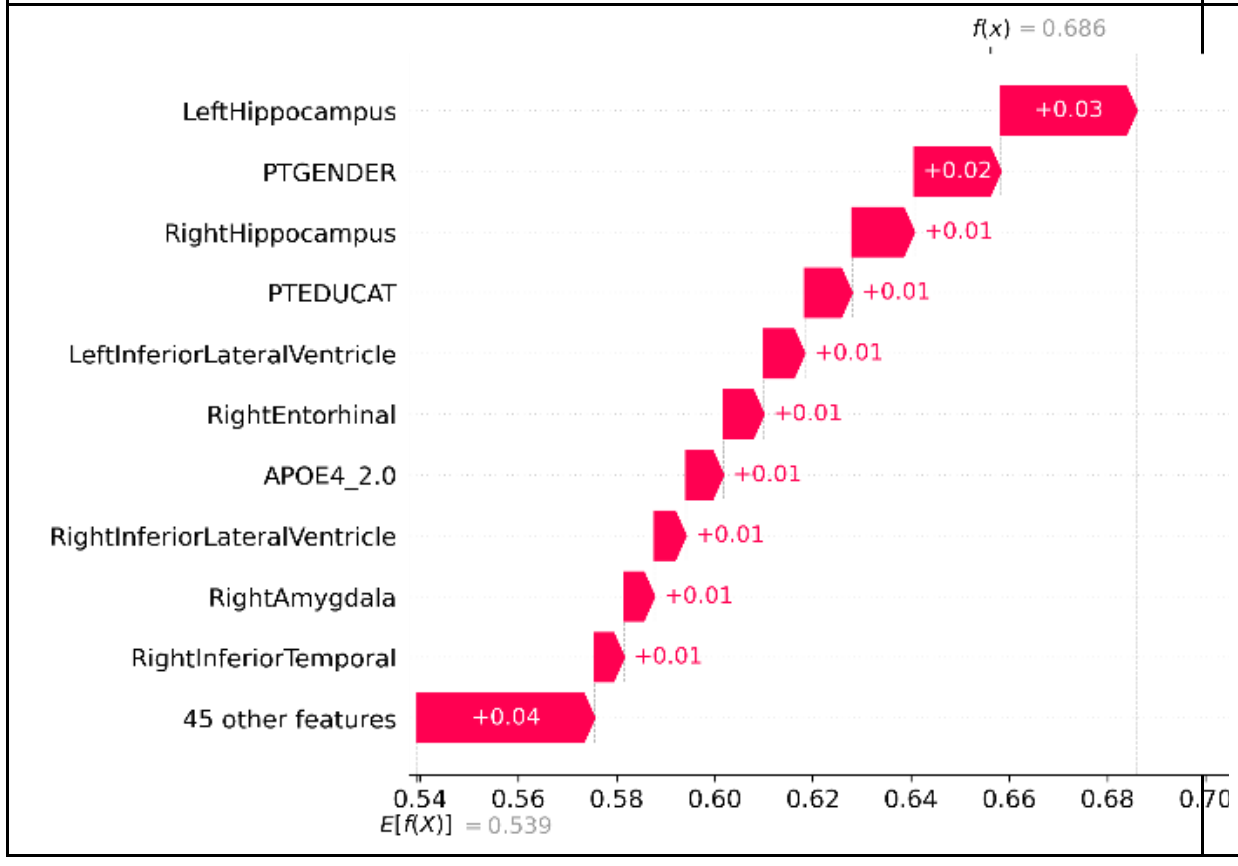

</td><td>

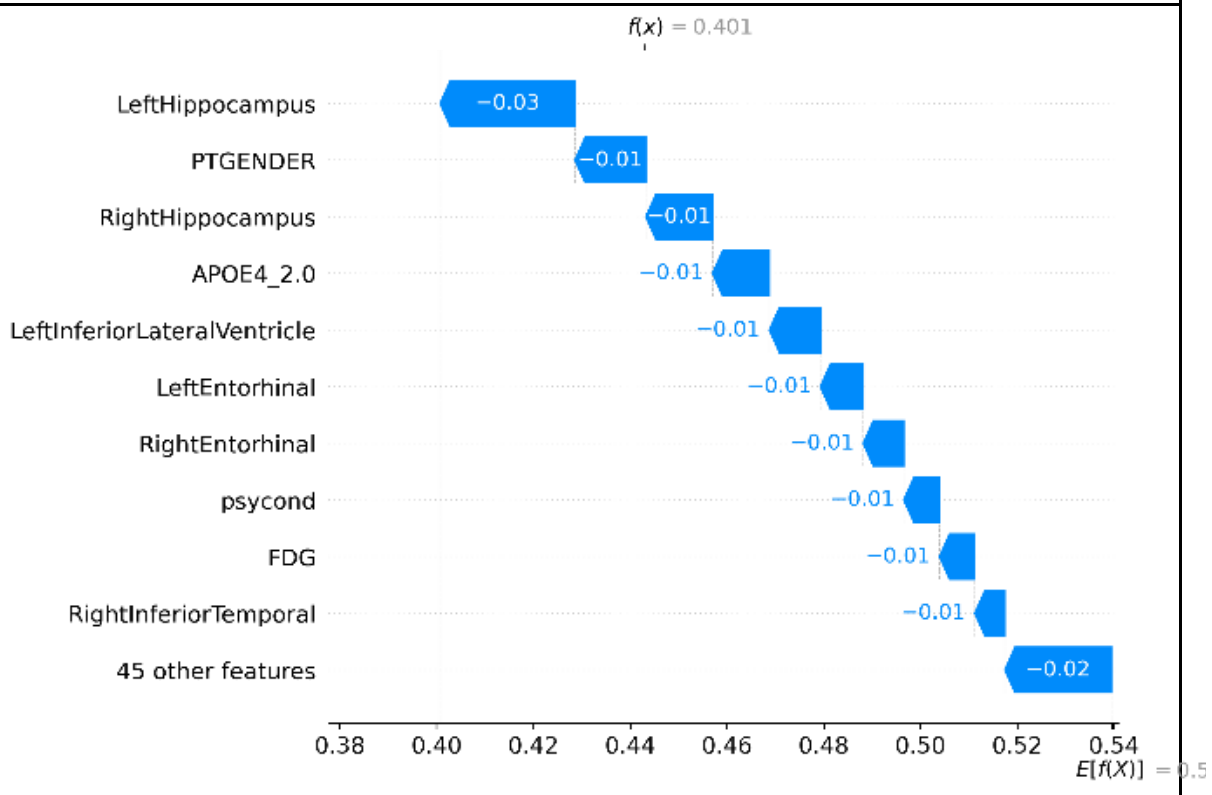

</td></tr>
</table>

Figure 13C: Biological and Executive Function score averages with respect to different Ravlt_immediate Score ranges.

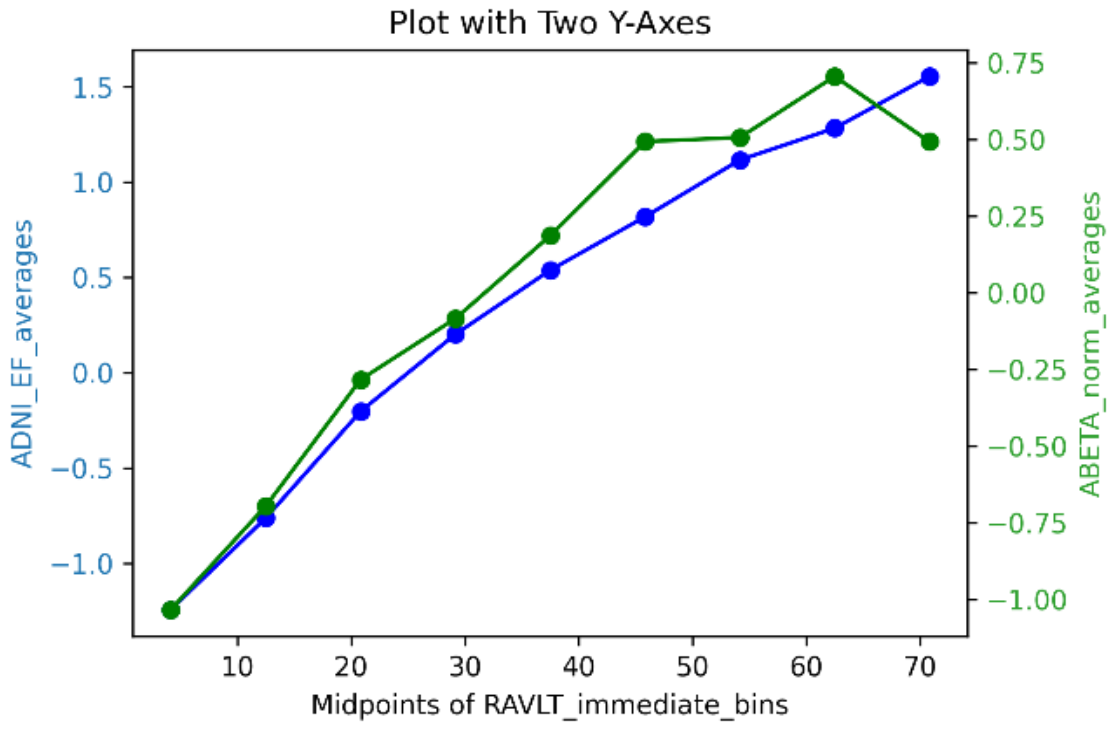

Plot with Two Y-Axes
ADNI_EF_averages
1.5
1.0
0.5
0.0
−0.5
−1.0
ABETA_norm_averages
0.75
0.50
0.25
0.00
−0.25
−0.50
−0.75
−1.00
10 20 30 40 50 60 70
Midpoints of RAVLT_immediate_bins

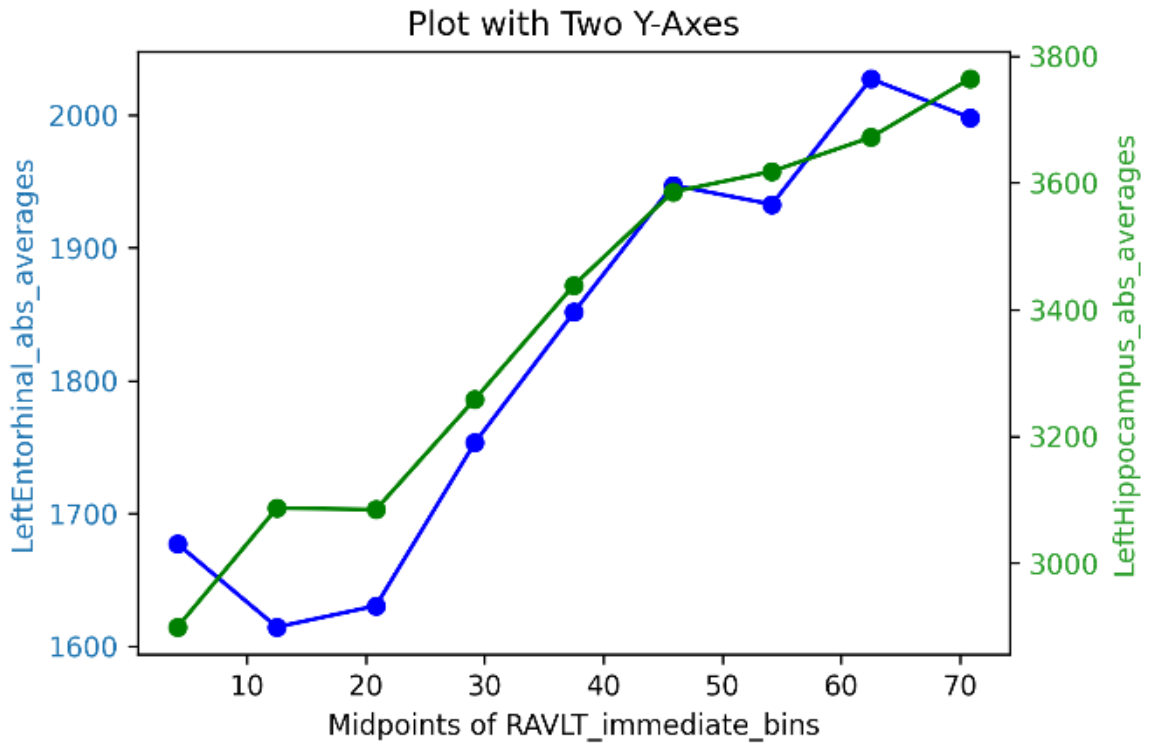

Plot with Two Y-Axes
LeftEntorhinal_abs_averages
2000
1900
1800
1700
1600
LeftHippocampus_abs_averages
3800
3600
3400
3200
3000
10 20 30 40 50 60 70
Midpoints of RAVLT_immediate_bins

# Supplementary Figures:

## Supplementary Figure-1: Overall sample count for various training modes

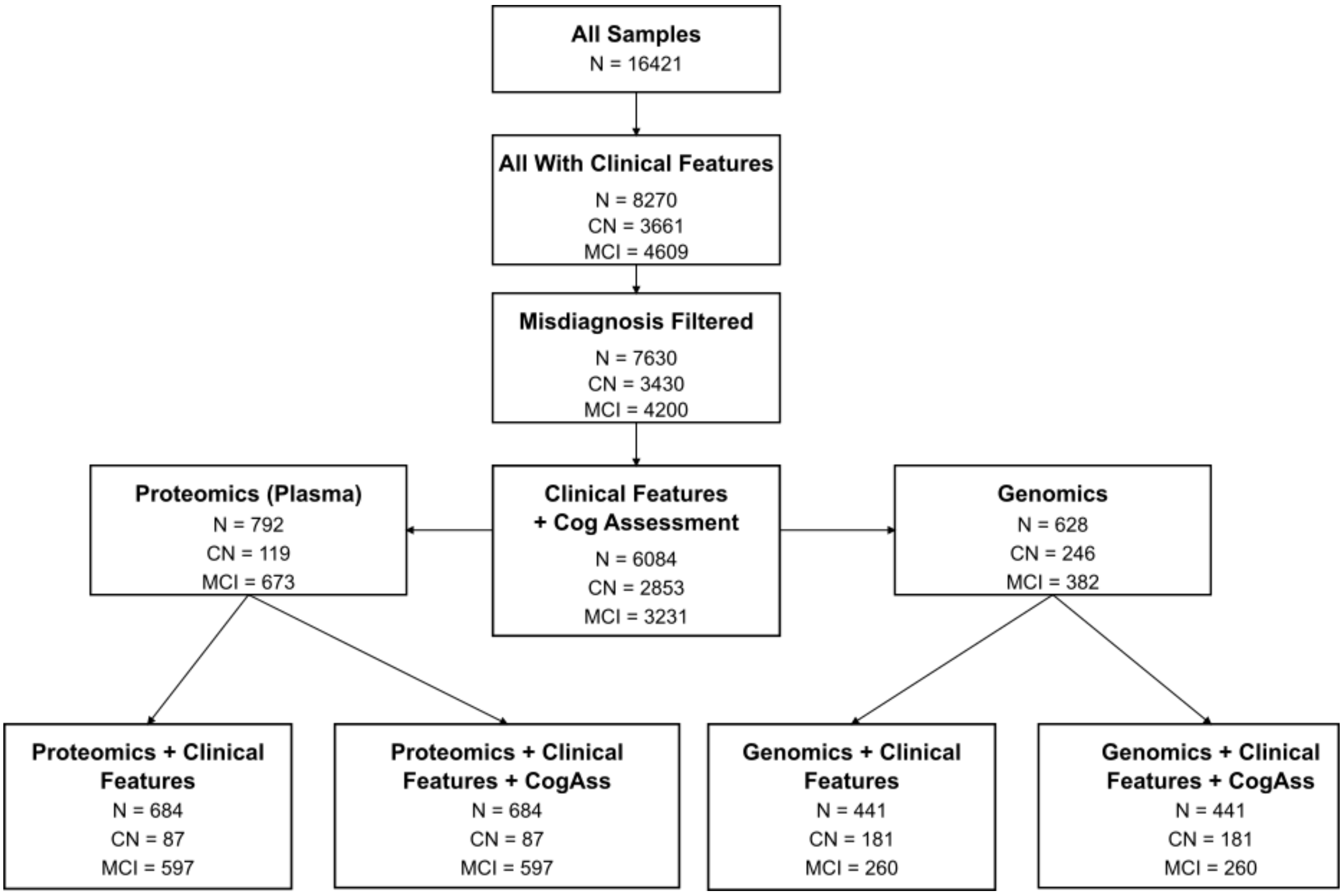

## Supplementary Figure-2: Sample count and accuracy for subgroups stratified by APOE4 and depression status

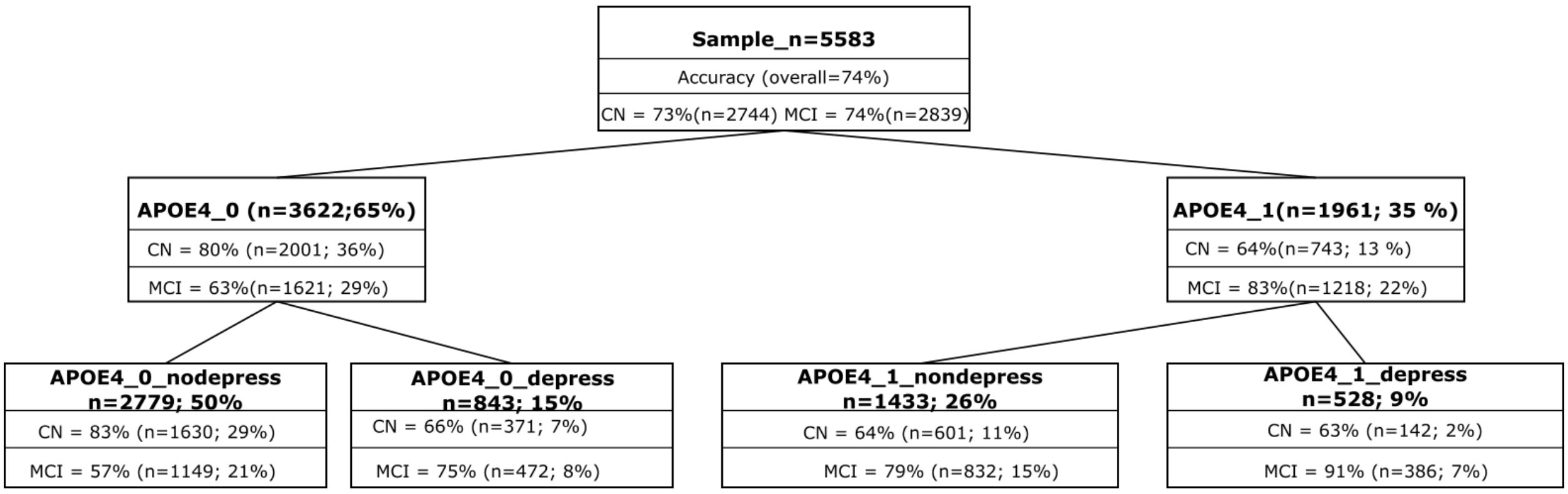

## Supplementary Figure-3: Sample count and accuracy for subgroups stratified by Hippocampus and APOE4 status

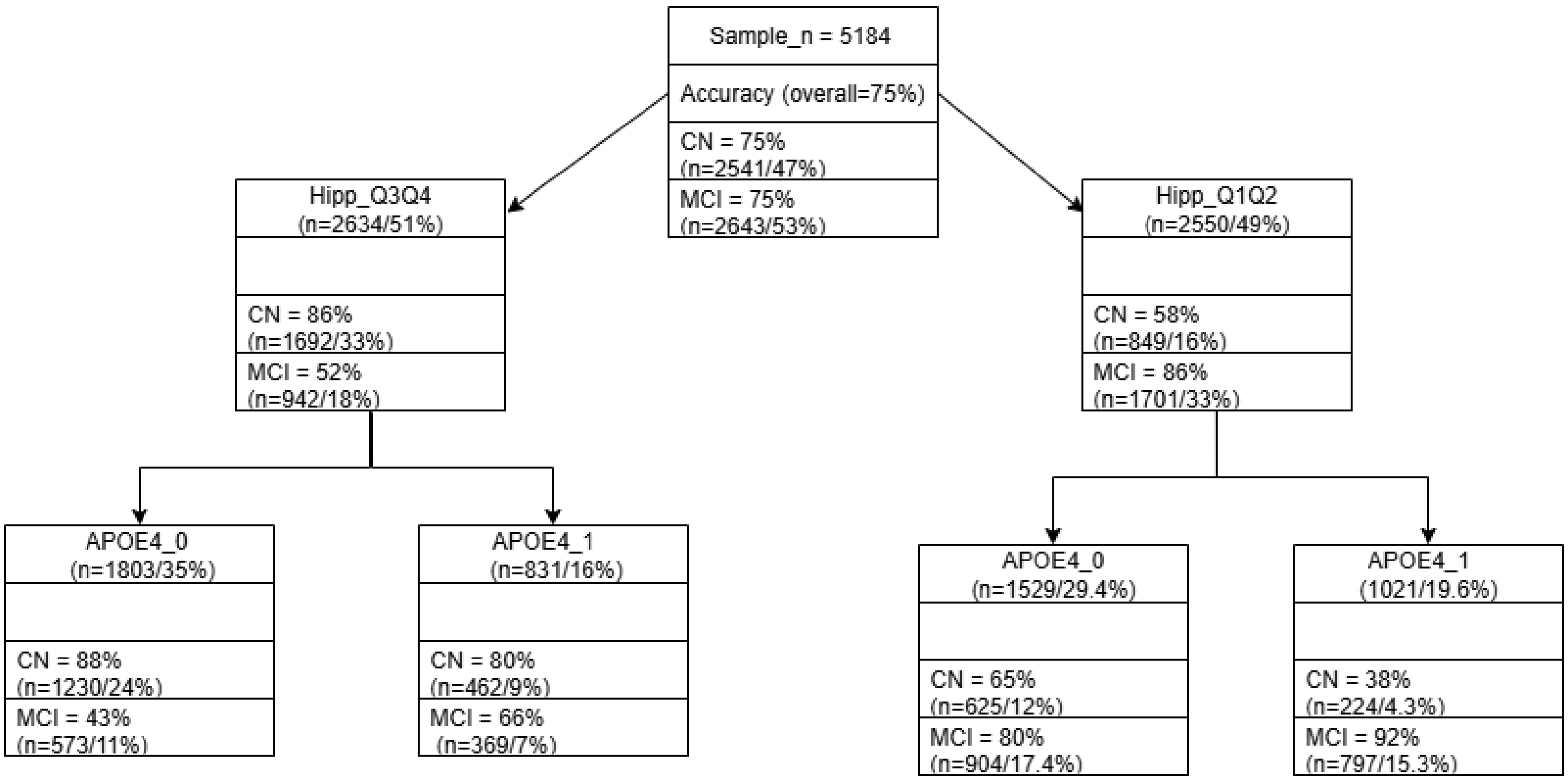

Sample_n = 5184
Accuracy (overall=75%)
CN = 75% (n=2541/47%)
MCI = 75% (n=2643/53%)
Hipp_Q3Q4 (n=2634/51%)
CN = 86% (n=1692/33%)
MCI = 52% (n=942/18%)
Hipp_Q1Q2 (n=2550/49%)
CN = 58% (n=849/16%)
MCI = 86% (n=1701/33%)
APOE4_0 (n=1803/35%)
CN = 88% (n=1230/24%)
MCI = 43% (n=573/11%)
APOE4_1 (n=831/16%)
CN = 80% (n=462/9%)
MCI = 66% (n=369/7%)
APOE4_0 (n=1529/29.4%)
CN = 65% (n=625/12%)
MCI = 80% (n=904/17.4%)
APOE4_1 (1021/19.6%)
CN = 38% (n=224/4.3%)
MCI = 92% (n=797/15.3%)